\documentclass{aa}
\usepackage{xcolor}
\usepackage{txfonts}
\usepackage[colorlinks, citecolor=blue]{hyperref}
\usepackage{mathtools}
\usepackage{ulem}
\usepackage{longtable} % for 'longtable' environment
\usepackage{lscape}
\usepackage{rotating}
\usepackage{multirow,multicol}
\usepackage{anyfontsize}
\usepackage{tablefootnote}
\usepackage{algorithm}
\usepackage{algpseudocode}
\usepackage{comment}
\providecommand{\red}{\textcolor{red}}

\newcommand\gdr[1]{\gaia~DR#1}

\newcommand{\gaia}{\textit{Gaia}\xspace}
\renewcommand*\vec[1]{\ensuremath{\boldsymbol{#1}}}
\newcommand{\matfont}[1]{\ensuremath{\boldsymbol{\mathsf{#1}}}}
\newcommand{\mat}[1]{\matfont{#1}}
\newcommand{\orcit}[1]{\protect\href{https://orcid.org/#1}{\protect\includegraphics[width=8pt]{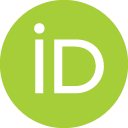}}}

\makeatletter
\DeclareRobustCommand*{\fieldName}[1]{%
  \begingroup\@fieldName\scantokens{\texttt{\small {#1}}\noexpand}\endgroup}
\begingroup\lccode`\~=`\_\relax
   \lowercase{\endgroup\def\@fieldName{\catcode`\_=\active \let~\_}}
\makeatother

\newcommand{\linktodoc}{https://gea.esac.esa.int/archive/documentation/GDR4}

\newcommand{\linktoonlinedoc}{\href{\linktodoc/}{online documentation}}

\newcommand{\linktotable}[2]{\href{\linktodoc/Gaia_archive/chap_datamodel/sec_dm_#1/ssec_dm_#2.html}{\fieldName{#2}\xspace}}
\newcommand{\linktoparam}[3]{\href{\linktodoc/Gaia_archive/chap_datamodel/sec_dm_#1/ssec_dm_#2.html\##2-#3}{\fieldName{#3}\xspace}}

\newcommand{\linktoEGtable}[1]{\linktotable{extra--galactic}{#1}}
\newcommand{\linktoEGparam}[2]{\linktoparam{extra--galactic}{#1}{#2}}

\algrenewcommand\algorithmicrequire{\textbf{Input:}}
\algrenewcommand\algorithmicensure{\textbf{Output:}}

\begin{document}
%%%%%%%%%%%%%%%%%%%%%%%%%%%%%%%%%%%%%%%%%%%%%%%%%%%%%%%%%%%%%%%%%%%%%%%%%%%%%%%%%%%%%%%%%%%%%%%%%%%%%%%%%%%%%%
\title{Gaia Data Release 4:}
\subtitle{A catalogue of sources around quasars to search for strongly lensed quasars 
\thanks{Full Tables \ref{tbl:quasar_identification}, \ref{tbl:lens_identification} and \ref{tbl:time_delays} are available at the CDS via anonymous ftp to cdsarc.cds.unistra.fr (130.79.128.5) or via https://cdsarc.cds.unistra.fr/viz-bin/cat/J/A+A/\red{???}/\red{???}}}
%%%%%%%%%%%%%%%%%%%%%%%%%%%%%%%%%%%%%%%%%%%%%%%%%%%%%%%%%%%%%%%%%%%%%%%%%%%%%%%%%%%%%%%%%%%%%%%%%%%%%%%%%%%%%%

\author{
L.    ~Galluccio                     \orcit{0000-0002-8541-0476}\inst{1,2} \corrauth{laurent.galluccio@oca.eu}
\and L.        ~Delchambre                    \orcit{0000-0003-2559-408X}\inst{3} \email{ldelchambre@uliege.be}
\and J.-F.     ~Le Campion                    \inst{4} \email{jf_le_campion@orange.fr}
\and C.        ~Ducourant                     \orcit{0000-0003-4843-8979}\inst{4} \email{christine.ducourant@u-bordeaux.fr}
\and J.        ~Braine                        \orcit{0000-0003-1740-1284}\inst{4} \email{jonathan.braine@u-bordeaux.fr}
\and T.        ~Pichard                       \inst{4} \email{thomas.pichard@etu.u-bordeaux.fr}
\and A.        ~Krone-Martins                 \orcit{0000-0002-2308-6623}\inst{5,6} \email{algolkm@gmail.com}
\and R.        ~Teixeira                      \orcit{0000-0002-6806-6626}\inst{7} \email{rama.teixeira@iag.usp.br}
\and I.        ~Oreshina-Slezak               \orcit{0009-0000-7874-8551}\inst{1} \email{inna.slezak@oca.eu}
\and A.        ~Barbier                       \inst{8} \email{Angelique.Barbier@cnes.fr}
\and W.        ~Roux                          \orcit{0000-0002-7816-1950}\inst{8} \email{Wilhem.Roux@cnes.fr}
\and D.        ~Mohamed                       \inst{9} \email{Djamil.Mohamed.external@cnes.fr}
\and E.        ~Slezak                        \inst{1} \email{Eric.Slezak@oca.eu}
\and F.        ~Mignard                       \inst{1} \email{francois.mignard@oca.eu}
\and G. Gracia-Abril\orcit{0009-0002-3537-2982}\inst{10,11} \email{Gonzalo.Gracia@ext.esa.int}
\and J. Portell\orcit{0000-0002-8886-8925}\inst{12} \email{jportell@fqa.ub.edu}
\and D. Teyssier\orcit{0000-0002-6261-5292}\inst{11,13,14} \email{David.Teyssier@esa.int}
}

\institute{
\inst{1} Universit\'{e} C\^{o}te d'Azur, Observatoire de la C\^{o}te d'Azur, CNRS, Laboratoire Lagrange, Bd de l'Observatoire, CS 34229, 06304 Nice Cedex 4, France\\   
\inst{2} INAF - Osservatorio Astronomico di Roma, via Frascati 33, I-00078 Monteporzio Catone (Roma), Italy\\
\inst{3} Institut d'Astrophysique et de G\'{e}ophysique, Universit\'{e} de Li\`{e}ge, 19c, All\'{e}e du 6 Ao\^{u}t, B-4000 Li\`{e}ge, Belgium\\   
\inst{4} Laboratoire d'astrophysique de Bordeaux, Univ. Bordeaux, CNRS, B18N, all{\'e}e Geoffroy Saint-Hilaire, 33615 Pessac, France\\                                                        \inst{5}     Donald Bren School of Information and Computer Sciences, University of California, Irvine, CA 92697, USA\\   \inst{6} CENTRA, Faculdade de Ci\^{e}ncias, Universidade de Lisboa, Edif. C8, Campo Grande, 1749-016 Lisboa, Portugal\\  
\inst{7} Instituto de Astronomia, Geof\`{i}sica e Ci\^{e}ncias Atmosf\'{e}ricas, Universidade de S\~{a}o Paulo, Rua do Mat\~{a}o, 1226, Cidade Universitaria, 05508-900 S\~{a}o Paulo, SP, Brazil\\                   \inst{8} CNES Centre Spatial de Toulouse, 18 avenue Edouard Belin, 31401 Toulouse Cedex 9, France\\     
\inst{9} ATOS for CNES Centre Spatial de Toulouse, 18 avenue Edouard Belin, 31401 Toulouse Cedex 9, France\\         
\inst{10} Astronomisches Rechen-Institut, Zentrum für Astronomie der Universität Heidelberg, Mönchhofstr. 12-14, 69120 Heidelberg, Germany\\
\inst{11}     Gaia DPAC Project Office, European Space Agency (ESA), European Space Astronomy Centre (ESAC), Camino bajo del Castillo, s/n, Urbanizacion Villafranca del Castillo, Villanueva de la Cañada, 28692 Madrid, Spain\\
\inst{12}     Institut de Ciències del Cosmos (ICCUB), Universitat de Barcelona
(IEEC-UB), Martí i Franquès 1, 08028 Barcelona, Spain.
\inst{13} European Space Agency (ESA), European Space Astronomy Centre (ESAC), Camino bajo del Castillo, s/n, 28692 Villanueva de la Ca\~nada, 28692 Madrid, Spain
\inst{14} Telespazio UK S.L. for European Space Agency (ESA), European Space Astronomy Centre (ESAC), Camino bajo del Castillo, s/n, 28692 Villanueva de la Ca\~nada, 28692 Madrid, Spain
}

%%%%%%%%%%%%%%%%%%%%%%%%%%%%%%%%%%%%%%%%%%%%%%%%%%%%%%%%%%%%%%%%%%%%%%%%%%%%%%%%%%%%%%%%%%%%%%%%%%%%%%%%%%%%%%

\date{Submitted to Astronomy \& Astrophysics}
%%%%%%%%%%%%%%%%%%%%%%%%%%%%%%%%%%%%%%%%%%%%%%%%%%%%%%%%%%%% Abstract
\abstract{Strongly lensed quasars provide unique constraints on galaxy mass distributions and cosmological parameters, but their identification remains challenging at small angular separations where standard source catalogues remain incomplete. We present the second generation of the GravLens catalogue, released as part of \gaia DR4, which exploits \gaia transit-level observations to recover close companions of quasars and identify new %JB strong not necessary
gravitational lens candidates. The catalogue is constructed from a dedicated clustering analysis of \gaia transit detections around 4.6 million quasars and quasar candidates, independently of the standard \gaia source cross-match. For each reconstructed component, we derive astrometric and photometric properties, mean BP/RP spectra, and spectral similarity indicators. For the first time, \gaia photometric time series are systematically analysed to search for correlated variability and estimate time delays between nearby components. Compared with the first GravLens release, the extended \gaia DR4 time baseline and the improved clustering strategy increase the completeness of the catalogue, recovering faint and blended components that are absent from the \gaia DR4 source catalogue. The combination of astrometric configuration, photometric properties, spectral similarity, and temporal behaviour provides a homogeneous set of diagnostics for identifying lensed quasars.
Based on these diagnostics, we identify \red{63} high-confidence strong lens candidates and provide estimates of 
their time delays for \red{27} of them. GravLens complements the \gaia DR4 source catalogue by extending \gaia capabilities to unresolved and blended systems through a dedicated transit-level analysis. It provides a valuable resource for the discovery and characterisation of lensed quasars and establishes a legacy dataset for future studies with Euclid and Vera C. Rubin Observatory/LSST.}
\keywords{gravitational lensing: strong, quasars: general, methods: data analysis, catalogues, surveys}

\titlerunning{A catalogue of sources around quasars to search for strongly lensed quasars}
\authorrunning{ et al.}
\maketitle
\nolinenumbers
%%%%%%%%%%%%%%%%%%%%%%%%%%%%%%%%%%%%%%%%%%%%%%%%%%%%%%%%%%%%%%%%%%%%%%%%%%%%%%%%%%%%%%%%%%%%%%%%%%%%%%%%%%%%%%

\section{Introduction}\label{intro}
%%%%%%%%%%%%%%%%%%%%%%%%%%%%%%%%%%%%%%%%%%%%%%%%%%%%%%%%%%%% Introduction
The discovery and characterisation of strongly lensed quasars has become a major objective of modern observational cosmology. These systems provide direct constraints on the Hubble constant through time-delay cosmography~\citep[e.g.][]{1964MNRAS.128..307R,2005IAUS..225..297C,2017MNRAS.468.2590S,2019MNRAS.490.1743C,2020A&A...640A.105M,2020MNRAS.498.1420W}, while simultaneously enabling detailed studies of galaxy mass distributions and dark matter substructures~\citep[e.g.][]{2017MNRAS.471.2224N,2017MNRAS.468.1426L,2018PhRvD..97b3001D,2020MNRAS.491.6077G,2020MNRAS.492L..12G,2020MNRAS.492.5314N,2021MNRAS.507.2432G,2021MNRAS.507.1202M}. Large and homogeneous samples of lensed quasars are also essential for statistical studies of lens populations and for constraining cosmological models and the dark energy equation of state~\citep[e.g.][]{2004PhRvD..70d3534L,2011PhRvD..84l3529L,2012AJ....143..120O,2017ApJ...834...75X,2019MNRAS.487.1980L,2022MNRAS.514.1433W}.

The \gaia mission of the European Space Agency (ESA) ~\citep{2016Prusti} has transformed this field by providing all-sky observations with sub-arcsecond angular resolution and repeated temporal sampling over many years. Although originally designed for Galactic astrometry, \gaia has proven to be uniquely suited for detecting compact multiply imaged quasars thanks to its angular resolution, homogeneous sky coverage, and repeated scanning law~\citep[e.g.,][]{2018A&A...616A..17A,2021A&A...649A...5F,2021Torra}. Since Data Release 2 (DR2), the astronomical community has used \gaia data extensively to identify and confirm new gravitationally lensed quasars~\citep[e.g.][]{2018Krone-Martins,2018Ducourant,2018MNRAS.479.4345A,2018MNRAS.479.5060L,2019A&A...622A.165D,2019arXiv191208977K,2019MNRAS.483.4242L,2021Stern,2022MNRAS.509..738D,2023MNRAS.520.3305L}.

In \citet{2024A&A...685A.130G}, we presented the first dedicated \gaia catalogue optimised for the search of gravitationally lensed quasars in the Focus Product Release (FPR). That work introduced the GravLens processing chain developed within the \gaia Data Processing and Analysis Consortium (DPAC), designed to analyse the environments of quasars and quasar candidates at the transit level. By clustering individual detections over the mission timeline, the pipeline produced a homogeneous catalogue of sources tailored for strong-lens searches. A machine learning approach that analyses the properties of the sources and the similarity of the low-resolution spectra measured from the blue photometer (BP) and red photometer (RP) for all combinations of nearby sources has enabled us to draw up a list of 49 high-confidence candidates for follow-up observations; from these, 28 could be observed, 12 validated as new lensed quasars or quasar pairs \citep{2026Scarano}, and the rest ended up with an undetermined status or were ruled out. The spectral similarity criterion used to spot these candidates, already demonstrated to be highly effective in the FPR, is retained in the present work and complemented for the first time by a systematic search for similarity in flux time series between neighbouring components by searching for time delays.

Since then, the amount of available \gaia data has increased substantially. The time baseline available for analysis has approximately doubled with respect to the data used in the first catalogue, leading not only to improved astrometric robustness and source completeness, but also to a dramatic increase in the temporal information available for each object. 

This temporal dimension is particularly relevant for lensed quasars because intrinsic quasar variability appears in each lensed image with characteristic delays induced by the lensing geometry and gravitational potential. Detecting correlated variability patterns, therefore, provides an additional, largely independent signature of strong lensing.

In this work, we present the second generation of the GravLens catalogue, built from the extended \gaia observational baseline and an upgraded processing pipeline. The new catalogue benefits from improved source clustering, better handling of close-separation systems, and significantly enhanced completeness at small angular separations where previous \gaia releases remained incomplete \citep{2018A&A...616A..17A, 2021A&A...649A...5F}. Most importantly, we introduce, for the first time within the GravLens framework, a systematic analysis of the \gaia time series associated with clustered sources. By exploiting the repeated photometric observations delivered by the mission, we search for correlated variability and measurable time delays between neighbouring components as a new criterion for identifying lensed quasar candidates. 
In genuine gravitationally lensed quasars, the intrinsic variability of the background source is reproduced in each image with a relative time delay and different magnifications. Measuring these time delays provides a direct probe of the lensing potential and offers an independent route to constrain cosmological parameters, most notably the Hubble-Lema\^itre constant H$_0$. 

Although \gaia was not specifically designed for time-domain studies of strongly lensed systems, its long observational baseline (five years in DR4 and ten years for the future DR5), high-precision photometry, and repeated all-sky scanning make it a unique facility for measuring gravitational lens time delays. 
\cite{2023A&A...674A..24C} have demonstrated that \gaia’s temporal sampling, combined with a sufficient time base, is well suited to measure time delays of known quasar lenses.
Using \gaia DR4 data, \citet{2026Raiteri} demonstrate that reliable time-delay measurements can be obtained, reporting delays for 45 known gravitationally lensed quasars, including 22 systems for which no previous time-delay measurement was available. In their work, the authors present a variety of methods developed to better assess the quality and reliability of the delays presented. 

%\cite{2023A&A...674A..24C, 2026Raiteri} have demonstrated that \gaia’s temporal sampling, combined with a sufficient time base, is well suited to measure time delays of known lenses.

The use of time series correlation (search for time-delay) information represents a major step forward in the search for gravitational lenses in \gaia data. Traditional searches primarily rely on astrometric configurations, colours, and photometric similarities between neighbouring sources. However, these observables can be mimicked by chance alignments, stellar contaminants, or compact galaxy associations. Temporal correlations offer a much more specific signature because lensed images originate from the same intrinsically variable source \citep{2005ApJ...626..649P, 2019arXiv191208977K, 2020A&A...640A..88C, 2021MNRAS.502.2912S, 2022ApJ...927..191B}. The extended mission duration now enables sensitivity to delays ranging from days to several months for a significant fraction of systems, opening the possibility of identifying candidate lensed quasars directly from their variability, prior to spectroscopic confirmation.

This new catalogue is published in the context of current and upcoming large-scale surveys. The ESA/NASA Euclid mission~\citep{EuclidM, ECSurveyI2022}, together with Vera C. Rubin Observatory/Legacy Survey of Space and Time (LSST) and other time-domain facilities, will provide deep imaging and densely sampled photometric monitoring over large fractions of the sky. The GravLens catalogue, therefore, constitutes both a complementary resource and a precursor dataset for future large statistical samples of strongly lensed quasars, combining astrometry, morphology, photometry, and temporal variability.

Beyond the discovery of new systems, the enlarged sample expected from this work will further strengthen some astrophysical applications. Time-delay measurements derived from \gaia photometry may contribute to independent determinations of $H_0$, while large homogeneous samples of lensed quasars will continue to improve studies of dark matter substructure, lens galaxy evolution, and extinction properties along different lines of sight. In particular, combining multi-epoch photometry with the precise astrometry delivered by \gaia offers new opportunities to investigate microlensing variability and differential extinction in lensing galaxies.

This paper is organised as follows. In Sect.~\ref{inputlist}, we describe the updated list of quasars and quasar candidates used as inputs to the GravLens pipeline. Sect.~\ref{environment} presents the improvements made to the clustering and source reconstruction algorithms and the properties of the resulting catalogue of sources. Sect.~\ref{spectra} presents the construction and comparison of mean BP and RP spectra. Sect.~\ref{timeseries} introduces the new time series methods developed to search for correlated variability and the estimation of candidate time delays between neighbouring sources. In Sect.~\ref{candidates}, we present the updated lens-scoring procedure and the resulting list of high-priority candidates together with their time delay estimates. Finally, our conclusions are summarised in Sect.~\ref{conclusion}.

\section{The list of quasars}\label{inputlist}
%%%%%%%%%%%%%%%%%%%%%%%%%%%%%%%%%%%%%%%%%%%%%%%%%%%%%%%%%%%% Input List
% ADQL query for estimating the fraction of sources with a neighbour
% -----------------------------------------------------------------
% SELECT 1e-6 * COUNT(DISTINCT g1.source_id)
% FROM (
%     SELECT source_id, ra, dec
%     FROM user_dr4rc3.all_source_astrometry 
%     WHERE random_index_as < 1000000
% ) AS g1
% INNER JOIN user_dr4rc3.all_source_astrometry AS g2 
% ON g1.source_id<>g2.source_id AND 1=CONTAINS(POINT(g1.ra, g1.dec), CIRCLE(g2.ra, g2.dec, 7.0/3600))
%
% Result: 0.766919

To construct the input list of the GravLens pipeline, we merged several published catalogues of quasars and quasar candidates: AllWISE C75 and R90 catalogues \citep{2018Assef}, the Dark Energy Spectroscopic Instrument (DESI) Early Data Release (EDR) \citep{2023ApJ...944..107C,2023RNAAS...7..190W}, the active galactic nucleus (AGN) catalogue derived from the Gaia–unWISE cross-match \citep{2019MNRAS.489.4741S}, successive releases of Milliquas from version 6.4 to 8.0 \citep{2019Flesch,2021Flesch}, the Quaia catalogue \citep{2024ApJ...964...69S}, and the VLT Survey Telescope (VST) ATLAS quasar survey \citep{2024MNRAS.535.2092E}. We further supplemented this list with Quasi-Stellar Objects (QSO) candidates drawn from the positional cross-match between \gaia DR3 and the 18 external catalogues used in the construction of \gaia celestial reference frame (CRF) Gaia-CRF3 \citep{2022A&A...667A.148G}, before any filtering.
We also added to the input list 256 published lensed quasars (component A) extracted from \cite{2018Ducourant} having a match in \gaia DR4, as well as a list of 2035 central stars of planetary nebulae identified in \gdr{3} by \cite{2021A&A...656A..51G}, included for diagnostic purposes. Since the construction of this list, several new lensed quasars have been discovered, and the most recent list of known lensed quasars contains 364 lensed quasars \citep{2026Ducourant}. Nevertheless, due to the timing of the project, these new lenses could not be included in the present input list. 
The resulting merged catalogue contains 4.6 million sources.

The table \linktoEGtable{grav\_lens\_input\_list} indicates the origin catalogue of each source. Some sources had a match in more than one catalogue; in such cases, only the name of one of the matching catalogues is recorded in the table \linktoEGtable{grav\_lens\_input\_list}.

\section{A catalogue of sources around the quasars}\label{environment}
%%%%%%%%%%%%%%%%%%%%%%%%%%%%%%%%%%%%%%%%%%%%%%%%%%%%%%%%%%%% environment
 
\subsection{\gaia data}\label{gaiadata}
%-----------------------------------------------------------properties 
The input data used by GravLens span over five years, doubling the time coverage of the \gaia FPR, and are described in detail in \citet{2024A&A...685A.130G}. GravLens operates on the image parameter determination (IPD) outputs \citep{Fabricius2016A&A...595A...3F}, that is, on individual \gaia detections prior to the standard source cross-matching process.

The processing uses these epoch equatorial positions and flux measurements available (in the G band), together with the low quality on-board estimate of the $G$ magnitude done by the video processing unit (VPU). Unlike the standard \gaia processing chains, GravLens does not rely on the \gaia cross-match and gathers independently all detections located within 7\arcsec\ of each targeted quasar. 

\subsection{The clustering algorithm}\label{clustering}
%-------------------------------------------------------\subsection{GravLens clustering}
The GravLens clustering procedure, including the distance metric, and the
processing chain, for \gaia DR4 remains unchanged from that used for the \gaia FPR, as detailed in \citet{2024A&A...685A.130G}. The method applied the Density-Based Spatial Clustering of Applications with Noise (DBSCAN) clustering algorithm \citep{1996Ester} to individual \gaia detections within small fields around the
quasars. Its primary goal is to identify faint components, absent from the main \gaia source catalogue, that may represent gravitationally lensed images.

The only updates for \gaia DR4 involve the tuning parameters governing cluster formation, which were adjusted to enhance sensitivity to faint and sparsely sampled sources. 
The DBSCAN algorithm constructs a neighbourhood graph by linking individual detections (in right ascension and declination) if their mutual distance is less than a specified threshold $\epsilon$. The other parameter $minPts$ (set empirically to three) corresponds to the minimum number of detections required within the $\epsilon$-neighborhood to form a dense region (including the detection itself). Observations that do not satisfy these criteria are classified as outliers. For \gaia DR4, $\epsilon$ was empirically chosen equal to $65$ mas to optimise the detection of compact, small-separation gravitational lens systems while minimising contamination from blended or unrelated sources.

However, a known limitation of this choice occurs with extended galaxies or unresolved sources. Because extended objects cause \gaia's centroiding measurements to fluctuate across a wider spatial area, this threshold can exceed the local transit scatter. This forces the algorithm to artificially decompose a single, extended celestial object into several distinct, false sources. 
These effects, already discussed in \citet{2024A&A...685A.130G},  are well understood and represent the expected trade-off between completeness and purity. Given the scientific objective of identifying rare gravitational lens candidates, priority was given to completeness, while the known clustering artefacts can be addressed during the subsequent candidate validation stages. 

Nevertheless, fields in which more than 32 components are identified as clear outliers. In these cases, all individual observations are assigned to the outliers table, and no components are retained in the catalogue. These fields typically correspond to extended galaxies or planetary nebulae. Theses observations are stored in the table \linktoEGtable{grav\_lens\_outlier}.

\subsection{Flags}\label{postproc}
%----------------------------------------------------------- 
Once the clustering is done, a post-processing step has been added to mitigate known clustering artefacts, identify problematic configurations, and provide quality indicators to assist users in the interpretation of the catalogue. It is based on the framework described in \citet{2024A&A...685A.130G} where a dedicated correction was applied to merge nearby components likely produced by the clustering algorithm's over-decomposition of single sources. For \gaia DR4, this merging step was intentionally omitted to maximise completeness and preserve all potentially detectable faint components. 
As a consequence, the GravLens DR4 catalogue may contain more close pairs and spurious components associated with bright or spatially extended sources than the FPR. This behaviour is consistent with the more aggressive clustering parametrisation adopted for DR4, whose primary objective is to reveal the faintest possible sources in the vicinity of quasars.

Two quality flags are assigned during the post-processing stage and stored in the table \linktoEGtable{grav\_lens\_component}: a multiplet-level flag, \linktoEGparam{grav_lens_component}{flag}, and a component-level flag, \linktoEGparam{grav_lens_component}{component\_flag}. Both are encoded with two bits and therefore take values between 0 and 3. All components belonging to the same multiplet share the same \linktoEGparam{grav_lens_component}{flag}.

The multiplet \linktoEGparam{grav_lens_component}{flag} is defined as follows: a value of 0 indicates that no criterion is met; 1 indicates that the magnitude difference between the brightest and faintest component exceeds five mag; 2 indicates that the number of outlier observations exceeds the number of valid observations; and 3 indicates that both conditions are fulfilled. This flag is intended to identify multiplets that are unlikely to correspond to gravitational lenses. Overall, 94\% of the catalogue sources have \linktoEGparam{grav_lens_component}{flag} = 0, the remaining 6\% of components are unlikely to be part of a strong lens system.

The \linktoEGparam{grav_lens_component}{component\_flag} is defined analogously. A value of 0 indicates that no criterion is met; 1 indicates that the standard deviation in right ascension or declination exceeds 100 mas; 2 indicates that the standard deviation in the G-band magnitude exceeds 0.4 mag; and 3 indicates that both conditions are satisfied. Approximately 99\% of the catalogue sources have \linktoEGparam{grav_lens_component}{component\_flag} = 0. Components with a non-zero \linktoEGparam{grav_lens_component}{component\_flag} are more likely to be spurious detections produced by the decomposition of extended or very bright sources.

During the post-processing, a boolean value \linktoEGparam{grav_lens_component}{is_quasar} is produced that identifies the target quasar within the multiplet in the table \linktoEGtable{grav\_lens\_component}. 
Since the GravLens pipeline also produces sources which are not referenced in the \gdr{4} main catalogue, we introduced a specifically internal GravLens source identifier, \linktoEGparam{grav_lens_component}{source_id}, which is computed from the \gdr{4} source identifier of the target quasar of the field, \linktoEGparam{grav_lens_component}{lens_source_id}, and from the component identifier, \linktoEGparam{grav_lens_component}{component_id}, numbering the components in the multiplet from 1 to 32, as: 
\begin{equation}
\linktoEGparam{grav_lens_component}{source_id} = \linktoEGparam{grav_lens_component}{lens_source_id} + 2 \times \linktoEGparam{grav_lens_component}{component_id} + 63.
\end{equation}
This internal GravLens identifier always takes odd values, whereas \gdr{4} source identifiers are always even. The \gdr{4} identifiers of components also present in the main catalogue are given in the field \linktoEGparam{grav_lens_component}{matched_source_id} also present in the table \linktoEGtable{grav\_lens\_component}.

\subsection{The catalogue of sources around quasars}\label{catalogue}
%----------------------------------------------------------- Catalogue
GravLens analysed all the transits collected over the \gaia DR4 observing period within a circle of 6" in the field of the 4\,550\,480 quasars from the input list and identified a total of 7\,286\,992 sources. It assigned 329\,166\,843 transits to individual components and rejected 35\,712\,643 as outliers. 

The GravLens catalogue results, present in the \linktoEGtable{grav_lens_component}, table contain the results of the clustering, including the number of components found around each quasar and the position of the components along with their photometry: both calibrated and uncalibrated G fluxes/magnitudes and BP/RP fluxes/magnitudes. 
The GravLens catalogue data model is presented in the \linktoonlinedoc.
Individual observations assigned to each component and the rejected observations are available in the \linktoEGtable{grav\_lens\_observation} and \linktoEGtable{grav\_lens\_outlier} tables. Both tables contain positions and photometry measures. 

Typical ADQL queries of the \linktoEGtable{grav_lens_component} table can be found in Appendix~\ref{ssec:adql_sources}.

\subsection{Distribution of sources}
%-----------------------------------------------------------properties
The distribution of the number of sources detected in the vicinity of the quasars is summarised in Table~\ref{nombre} and the distribution of the number of components in the multiplets is presented in Figure \ref{comp_nobs} (left panel).

\begin{table}[t!]
\centering
\caption{\label{nombre} Source counts in the \linktoEGtable{grav_lens_component} table, identifying the number of fields explored and the number of sources produced by the clustering, along with the number of sources found in the multiplet.}
\begin{tabular}{lrrrr}
\hline
Selection       & Nb of quasars      & Nb of components    \\
\hline
All             & 4\,550\,480  (100\%)& 7\,286\,992 (100\%) \\
1 component     & 3\,186\,249   (70\%)& 3\,186\,249 ( 44\%) \\
2 components    &    902\,268   (20\%)& 1\,804\,536 ( 25\%) \\
3--10 components&    427\,707    (9\%)& 1\,707\,551 ( 23\%) \\
11+ components  &     34\,256    (1\%)&    588\,656 (  8\%) \\
\hline
\end{tabular}
\end{table}

As expected, most (70\%) of the fields analysed contain a unique source, the targeted quasar. Then 20\% of the fields contain a pair of sources, and the remaining 10\% contain three or more sources. 
A much smaller number (1\%) of fields contain more than ten components; these generally correspond to extended galaxies that are decomposed into multiple detections, as discussed in Sect.~\ref{postproc}.

\subsection{Astrometry and photometry}
\begin{figure*}
\centering
\includegraphics[width=0.99\textwidth]{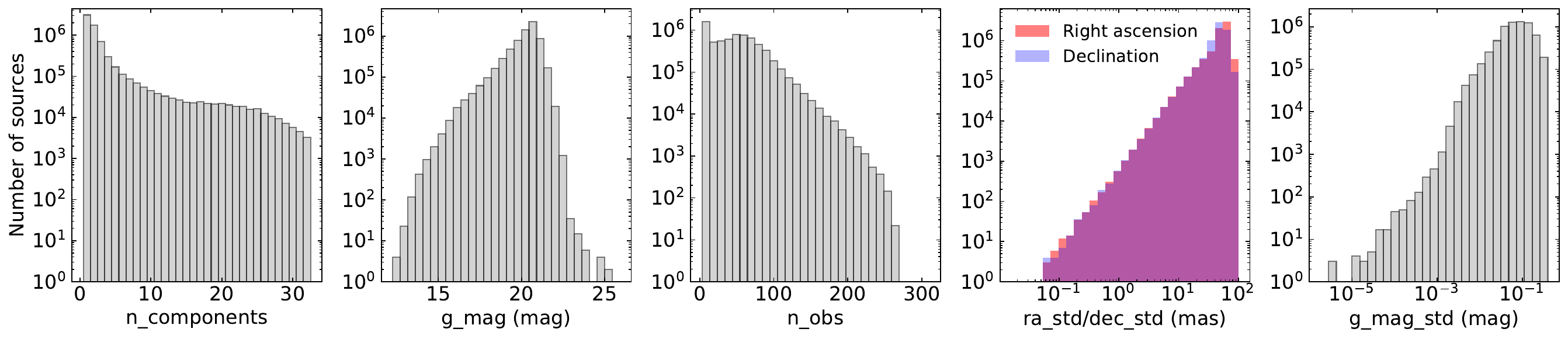}
\caption{Distributions of the main properties of the components in the \linktoEGtable{grav_lens_component} table under the conditions that the multiplet \linktoEGparam{grav_lens_component}{flag} equals 0. (a) Number of components identified in each field. (b) Mean $G$ magnitude of the detected components. (c) Number of observations assigned to each component. (d) Standard deviation of the mean coordinates (\linktoEGparam{grav_lens_component}{ra\_std}, \linktoEGparam{grav_lens_component}{dec\_std}). (e) Standard deviation of the mean $G$ magnitude.}
\label{comp_nobs}
\end{figure*}

%-----------------------------------------------------------astrometry
GravLens pipeline identifies the sources (components) and provides their mean astrometry and photometry derived from the clustered measurements. The distribution of the main properties of these components, published in the \linktoEGtable{grav_lens_component} table, is shown in Figure~\ref{comp_nobs}. 

The distribution of the calibrated G-magnitude of the components has a peak value of 20.7 mag, corresponding to the bulk of targeted quasars. The distribution extends towards bright sources, even brighter than G=12 mag for a small number of sources corresponding to stars detected in the vicinity of quasars. A few thousand sources have \linktoEGparam{grav_lens_component}{g_mag} magnitudes greater than 23 mag, up to 35 mag (not visible on the plot because only values with \linktoEGparam{grav_lens_component}{flag} equals 0 were plotted). These magnitudes are obviously wrong and result from a calibration problem related to peculiarities in their XP spectra. In this regard, the \linktoEGparam{grav_lens_component}{raw_g_mag} issued from uncalibrated VPU measurements are more reliable.

Components have a median of 44 observations, ranging from 3 to 461 observations. Those with only a few observations (<5) should be interpreted with caution, as they generally correspond to the faintest detections and, for a large part, are most probably spurious sources issued from the decomposition of large galaxies or bright stars. The mean uncertainties of all components are $\sim$50 mas in right ascension and declination, and 0.1 mag in $G$ magnitude. For many components that are absent from \gaia DR4, the measurements are naturally less precise because these sources are generally faint. 

Globally, the astrometry from GravLens components agrees well with that of DR4, with a mean distance to their associated \gdr{4} sources of $24.138 \pm 20.39$ mas, a mean difference of $-0.426 \pm 23.753$ mas in right ascension, $-4.35 \pm 20.374$ mas in declination, and a $G$ magnitude difference of $4.255 \pm 73.965$ mmag. 

For sources with magnitude brighter than 20 mag, the mean distances are about 10 mas; over 20 mag the discrepancies between GravLens and \gaia DR4 astrometry increase up to 50 mas for the faintest. There is also a relation to the number of valid observations that drops below 40 for the faintest sources.

\begin{comment}
\begin{figure}
    \includegraphics[width=0.35\textwidth]{Figures/dpos_G.pdf}\\
\caption{ Absolute difference of positions between GravLens and DR4 as a function of the magnitude. Yellow surfaces correspond to the quantiles around the median.}
\label{compareDR4}
\end{figure}
\end{comment}

The GravLens astrometry and photometry are primarily intended to characterise the individual components identified by the clustering algorithm. Whenever a component is also available in the \gaia DR4 source catalogue, users requiring the highest astrometric or photometric precision should preferentially rely on the \gaia DR4 measurements.

\subsection{New sources not present in \gaia DR4}\label{new_sources_not_in_dr4}
%-----------------------------------------------------------
GravLens astrometry and photometry complement the \gaia DR4 source catalogue by providing measurements for individual components identified in blended systems, including sources not present in the \gaia DR4 catalogue. GravLens identifies 1\,153\,211 sources that are absent from the \gaia DR4 catalogue, which represents 16\% of the GravLens catalogue (\linktoEGtable{grav_lens_component} table). 

\begin{figure}
\includegraphics[width=0.49\textwidth]{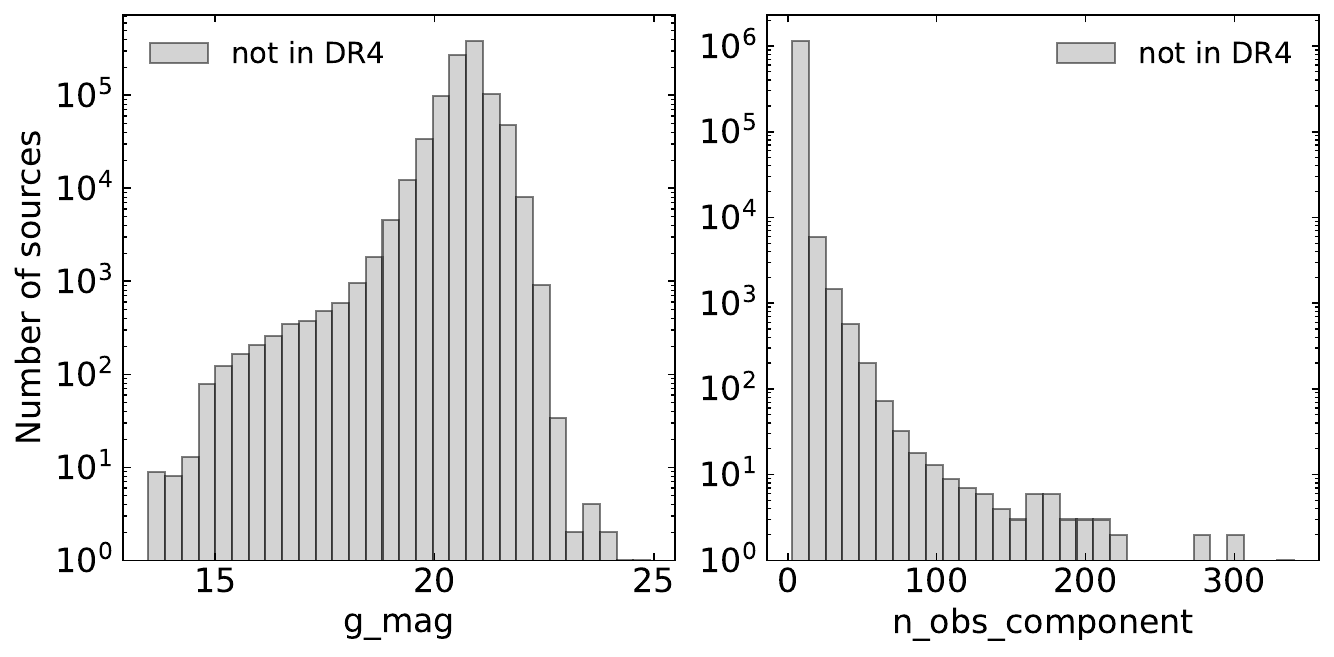}
\caption{ Distribution of G-magnitude (left) and number of observations (right) of GravLens components that are not present in \gaia DR4.}\label{new}
\end{figure}

As one can notice in Figure \ref{new}, most of them rely on a very small number of detection, fewer than five. Some are very faint with a very low number of observations and usually correspond to the decomposition of extended fuzzy galaxies. Conversely, some of the new sources are very bright and result from the decomposition of bright sources into spurious ones. 

\subsection{Known lenses}\label{known_lenses_dr4}
%-----------------------------------------------------------
To assess the performance of the GravLens processing, we rely on the compilation of known gravitationally lensed quasars presented by \citet{2026Ducourant}. This database provides an essential benchmark for testing the lens detection algorithm developed for \gaia data in this work and presented in Section \ref{candidates}. 

As an external validation of the catalogue of sources, we compare the GravLens detections of the known lensed quasars with the DR4 main catalogue. The GravLens catalogue comprises 689 components associated with 305 known gravitational lenses. This sample includes 60 quadruply or triply imaged systems, the remainder being doubles. These lenses are partially or completely recovered by GravLens together with 37 deflecting galaxies. Most importantly, for 22 systems, GravLens detects one or more lensed images that are absent from the \gaia DR4 source catalogue, including the well-known Einstein Cross (G2237+0305).

This result highlights the primary objective of the GravLens processing. Rather than reproducing the \gaia DR4 source catalogue, the dedicated transit-level reconstruction is specifically designed to recover close or faint components that cannot be resolved by the standard \gaia source cross-match. The comparison with known lenses demonstrates that this strategy effectively increases the completeness of the detected lensed images by revealing components that are blended or remain below the detection threshold of the nominal catalogue.

Assuming that known gravitational lenses constitute a representative subset of the overall lens population, a similar fraction of missing components is expected among yet undiscovered systems. Consequently, the capability of GravLens to recover images absent from \gaia DR4 is not only a validation of the processing on known lenses, but also a strong indication that the catalogue provides access to a significant population of previously undetectable gravitational lens candidates. This improved completeness is one of the main added values of the GravLens catalogue and substantially enhances its potential for the discovery of new lensed quasars.

\section{Comparison of BP/RP mean spectra}\label{spectra}
%%%%%%%%%%%%%%%%%%%%%%%%%%%%%%%%%%%%%%%%%%%%%%%%%%%%%%%%%%%% Spectra

\begin{figure*}
    \centering
    \includegraphics[width=\textwidth]{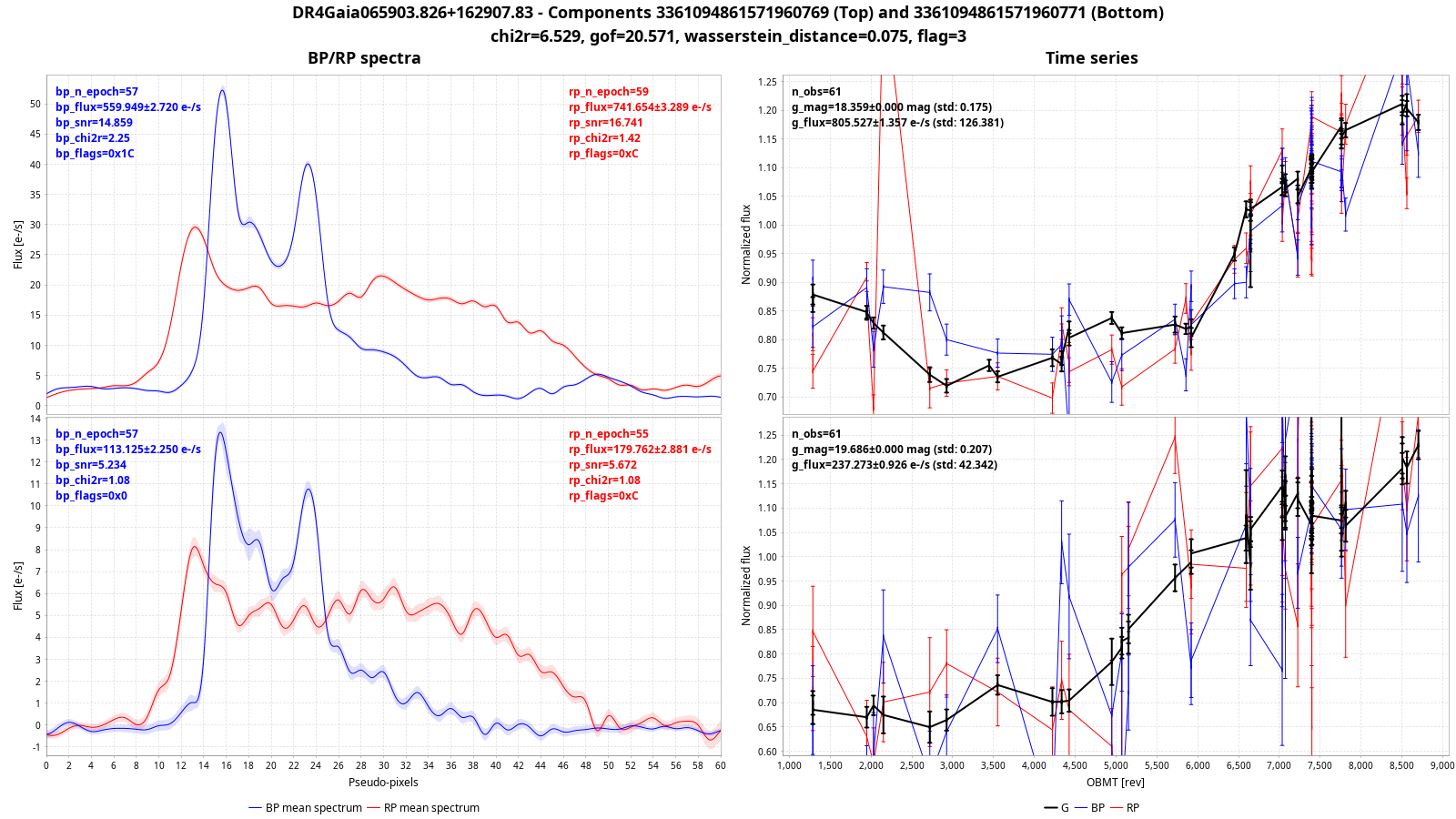}
    \caption{(Left) Internally-calibrated spectra of components with \fieldName{source_id} = 3361094861571960769 (Top panels) and 3361094861571960771 (Bottom panels). (Right) Relative epoch fluxes in the $G$, BP, and RP bands. Internally-calibrated BP/RP spectra and relative fluxes are computed from Equation \ref{eq:spectra_objective} while the relative $G$-band fluxes are taken from the \fieldName{grav_lens_observation} table.}
    \label{fig:LensObjectPlotter_3361094861571960769_3361094861571960771}
\end{figure*}

Since the gravitational lensing phenomenon is achromatic, we expect all of the lensed images of a background quasar to have similar spectral energy distributions (SEDs), although with some contamination by intervening gas, absorption by the lensing galaxy and time delays. The comparison of spectra hence remains one of the most secure ways of confirming the lensing nature of such systems. In the context of the GravLens chain, mean BP/RP spectra \citep{DR4-DPACP-288} can not be used, owing to the dedicated clustering we use (see Sect. \ref{clustering}). Instead, we use partially-calibrated BP/RP spectra associated with the transits of each component \citep{DR4-DPACP-282}. These epoch spectra are pre-processed, background-mitigated, and geometrically calibrated but have no differential flux and line spread function (LSF) calibration. To compute the basis function coefficients, $\vec{c}$, of an internally-calibrated, mean spectrum from a set of $N$ partially-calibrated epoch spectra (BP or RP), $\vec{f}_i$, we minimize the objective function
\begin{equation}
\min_{\vec{c}, \; \vec{F}} \chi^2 = \sum_{i=1}^N \left\| \; \mat{W}_i \; \left( \vec{f}_i - \mat{A}_i \; \mat{B}_i \; \vec{c} \; F_i \right) \; \right\|^2 \hspace{0.2cm} \text{s.t.} \hspace{0.2cm} \sum_{i=1}^N F_i = N
\label{eq:spectra_objective}
\end{equation}
where $\vec{F} = \lbrace F_1, \dots, F_N\rbrace$ is the vector of relative fluxes; $\mat{W}_i$ contains the inverse uncertainties on $\vec{f}_i$ in its diagonal; and $\mat{A}_i$, $\mat{B}_i$ are respectively the flux and LSF calibration matrix and the matrix of basis functions associated with the $i$-th epoch spectrum (see the \href{\linktodoc/Data_analysis/chap_cu4eoenv/sec_cu4eoenv_spec_analysis/sec_cu4eoenv_meanspec.html}{online documentation} for details on the implementation and solution to Equation \ref{eq:spectra_objective}). Figure \ref{fig:LensObjectPlotter_3361094861571960769_3361094861571960771} illustrates the internally-calibrated BP/RP spectra and relative fluxes for the case of the known lens GRALJ065903.9+162908 \citep{2021Stern}. We note that the relative BP/RP fluxes, $\vec{F}$, are in good agreement with the epoch $G$ flux, although with larger uncertainties.

The GravLens mean BP/RP spectra and their derived quantities (e.g. \linktoEGparam{grav_lens_xp_mean_spectrum}{bp_snr} and \linktoEGparam{grav_lens_xp_mean_spectrum}{rp_snr} used later) can be downloaded either as Datalink products from the {\it Gaia} archive\footnote{\url{https://gea.esac.esa.int/archive/}}, or through the \fieldName{GaiaGravLensXPy} tool
\footnote{\url{https://www.cosmos.esa.int/web/gaia/dr4-gravlens-xp-spectra-tool}}, which also implements spectral sampling, plotting and field extraction capabilities.

\begin{figure}
% SELECT DISTINCT lens_source_id, combination.chi2r, combination.wasserstein_distance
% FROM user_dr4rc3.grav_lens_combination AS combination
% INNER JOIN user_dr4rc3.grav_lens_component AS component USING(lens_source_id)
% WHERE component.n_components=2 AND combination.chi2r IS NOT NULL
%   AND combination.wasserstein_distance IS NOT NULL
    \centering
    \includegraphics[width=\linewidth]{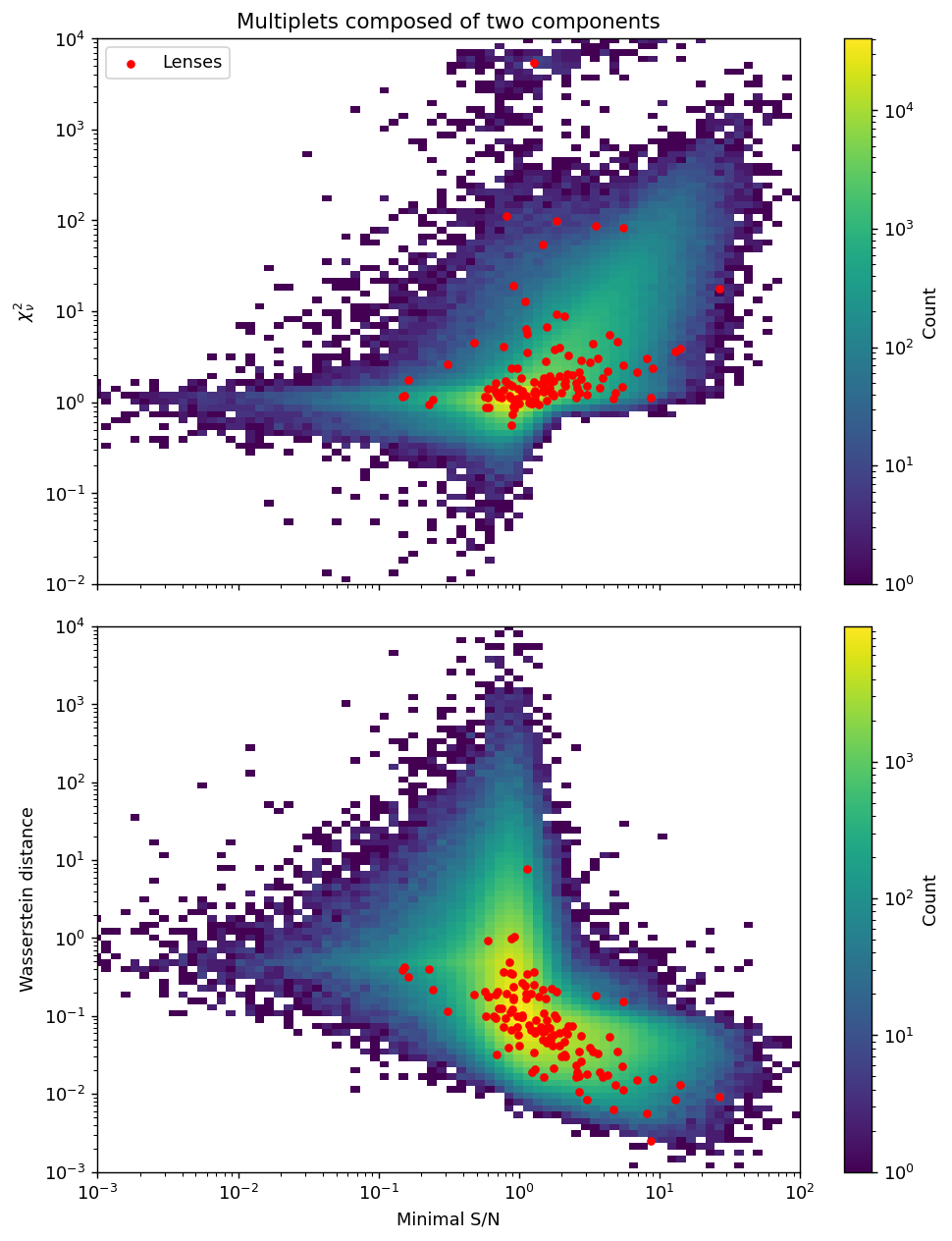}
    \caption{Comparison of the reduce chi-square, $\chi_\nu^2$ (Top), and Wasserstein distance (Bottom) with respect to the minimal S/N of the multiplets composed of two components. The minimal S/N is here taken as the minimal value of \linktoEGparam{grav_lens_xp_mean_spectrum}{bp_snr} and \linktoEGparam{grav_lens_xp_mean_spectrum}{rp_snr} amongst the two components in the multiplet. Red points are known lenses from \cite{2026Ducourant}.}
    \label{fig:minSnr_chi2_wasserstein}
\end{figure}

For multiplets composed of $1 < K < 7$ components, we then compare the spectral coefficients of all the combinations of $2, \dots, K$ components using two complementary methods: the $\chi^2$ approach and the Wasserstein distance. Given $\vec{c}_{\rm xp}^{(i)}$, the spectral coefficients associated with the $i$-th component, and its covariance matrix, $\mat{\Sigma}_{\rm xp}^{(i)}$, where ${\rm xp}$ stands for BP or RP, the $\chi^2$ approach aims to find a mean vector, $\vec{m}_{\rm xp}$, and scaling coefficients, $s_{\rm xp}^{\;(i)}$, that together minimize
\begin{equation}
    \chi_{\rm xp}^2 = \sum_{i=1} \left\| \; \mat{W}_{\rm xp}^{\;(i)} \left( \vec{c}_{\rm xp}^{\;(i)} - \vec{m}_{\rm xp} \; s_{\rm xp}^{\;(i)} \right) \; \right\|^2 \hspace{0.2cm} \text{s.t.} \hspace{0.2cm} \left\| \vec{m}_{\rm xp} \right\|^2 = 1
    \label{eq:spectra_chi2xp}
\end{equation}
where $\mat{W}_{\rm xp}^{\;(i)}$ is the inverse of the Cholesky decomposition of $\mat{\Sigma}_{\rm xp}^{(i)}$. Both the BP and RP $\chi_{\rm xp}^2$ are then combined into a single reduced chi-square,
\begin{equation}
\chi_{\nu}^2 = \frac{\chi_{\rm BP}^2 + \chi_{\rm RP}^2}{ \nu_{\rm BP} + \nu_{\rm RP} }
\label{eq:spectra_chi2}
\end{equation}
where $\nu_{\rm xp}$ is the degree of freedom associated with $\chi_{\rm xp}^2$. The $\chi_{\nu}^2$ value is reported in the \linktoEGparam{grav_lens_combination}{chi2r} field of the \linktoEGtable{grav_lens_combination} table, along with its cubic root transform, \linktoEGparam{grav_lens_combination}{gof}, that approximately follows a Gaussian distribution if $\chi_{\nu}^2$ follows a reduced $\chi^2$ distribution \citep{1931Wilson}. Consequently, if all the BP/RP coefficients of a multiplet are compatible within their uncertainties, then $\chi_{\nu}^2 \approx 1$ and $\linktoEGparam{grav_lens_combination}{gof} \approx 0$. This approach, however has the drawback that the comparison of low S/N spectra systematically leads to $\chi_{\nu}^2$ values close to one, whereas small discrepancies in high S/N spectra are strongly penalised through very large $\chi_{\nu}^2$ values (see Figure \ref{fig:minSnr_chi2_wasserstein} for examples). To compensate for this, an alternative method was developed that does not rely on the coefficient uncertainties. For this purpose, we consider the linear interpolation of the $N_c$ spectral coefficients, $\vec{c}_{\rm xp}^{\;(i)}$, over the uniform grid $\vec{x} = \frac{1}{N_c-1} \left( 0, \dots, N_c-1\right)$ as $f_{\rm xp}^{\;(i)}(x)$. The Wasserstein distance between the $i$-th and $j$-th components is then given by \cite{Kantorovich1942,Kantorovich2006OnTT} as
\begin{equation}
    d_{\rm xp}^{\;(i,j)} = \int_0^1 \left| \frac{ F_{\rm xp}^{\;(i)}(z) }{F_{\rm xp}^{\;(i)}(1)} - \frac{ F_{\rm xp}^{\;(j)}(z) }{F_{\rm xp}^{\;(j)}(1)} \right| dz
    \label{eq:spectra_wasserstein}
\end{equation}
where $F_{\rm xp}^{\;(i)}(z) = \int_0^z  f_{\rm xp}^{\;(i)}(x) dx$. Two similar sets of spectral coefficients then have $d_{\rm xp}^{\;(i,j)} \ll 1$, while discrepant or noisy spectral coefficients have larger values of the Wasserstein distance. For a given combination of $K$ components, the maximal value of $d_{\rm xp}^{\;(i,j)}$ over all components $i, j$ for ${\rm xp} = \lbrace {\rm bp}, {\rm rp} \rbrace$ is reported in \linktoEGparam{grav_lens_combination}{wasserstein_distance}. We should also note here that some stellar spectra may have similar spectral coefficients once their uncertainties are ignored, leading to low values of \linktoEGparam{grav_lens_combination}{wasserstein_distance}, even at high S/N, as depicted in Figure \ref{fig:minSnr_chi2_wasserstein}. In the same figure, we can see that the comparison of sources with minimal S/N higher than one generally have larger $\chi_{\nu}^2$ values and Wasserstein distances compared to the set of known lensed quasars of \cite{2026Ducourant}.

\section{Time delay estimations}\label{timeseries}
%%%%%%%%%%%%%%%%%%%%%%%%%%%%%%%%%%%%%%%%%%%%%%%%%%%%%%%%%%%% timeseries

Our objective is to compare the photometric $G$-band time series of components within each multiplet. The resulting similarity metric provides an indicator of the likelihood that the multiplet corresponds to a gravitational lens, allowing the detection of new lensed quasars. The by-product of this analysis is the estimation of the time delay that corresponds to the maximum similarity. It should be noted that the aim of this work is not to develop sophisticated methods for measuring time delays, but to assess the probability of a couple of components to be lensed images.

Unlike most previous studies \citep[e.g.][]{2023ApJ...950...37M,2025A&A...694A..31S}, our analysis is performed in flux rather than magnitude, since the original \gaia photometric measurements and their associated uncertainties are naturally expressed in flux units. \gaia's scanning law may produce several observations of the same source within a short time interval. Owing to the satellite's six-hour rotation period, up to four measurements can be obtained within a single day and over two consecutive days. To prevent these densely sampled groups of observations from dominating the analysis, the measurements are combined into two-day time bins before constructing the light curves. Outliers exceeding 4.25 sigma, where sigma denotes the dispersion of the light curve, are discarded. Only sources retaining at least 20 binned measurements after outlier rejection are considered for further analysis. The resulting light curves are then normalised to have a mean of zero and a unit variance.
%LD: "to remove differences in absolute flux" -> removed because the normalisation doesn't remove the difference in absolute flux
In total, 2\,604\,456 pairs of components distributed across 354\,596 GravLens fields are analysed in search of correlated photometric variability.

For each pair of components, we applied two different methods to search for a time delay. The first method is based on the minimisation of the $\chi^2$ between the two light curves after introducing a relative time shift. To allow a comparison at arbitrary time lags, the observed light curves are first interpolated using Hermite splines. One light curve is then shifted with respect to the other in the [-700, +700] days interval by steps of one day, and the $\chi^2$ is computed for the 1\,401 trial delays. The time delay is finally estimated as the shift corresponding to the minimum $\chi^2$, \texttt{chi2\_min}. The second method is based on the correlation of the two light curves, and the time delay is determined from the delay that maximises the correlation, \texttt{corr\_max}, between the two time series.
We report the time delays of the 2.6 million pairs of components we analysed in Table \ref{tbl:time_delays}, although we expect at most a few thousand lensed quasars in the \gaia data \citep{2016A&A...590A..42F}. So, the vast majority of these pairs are not lenses, and for them, the time delays evaluated by our methods are obviously not significant. 
 
To identify reasonable candidates, we set up several criteria based on the behaviour of known lensed quasars measured by \gaia. The most important ones are the global optimal values of the $\chi^2$ and correlation curves computed over all time shifts we tested, \texttt{chi2\_min} and \texttt{corr\_max}, respectively. Some other discriminative criteria are based on the normalised standard deviation of the epoch flux, $\frac{\sigma_i}{\bar{f}_i}$, where $\bar{f}_i$ and $\sigma_i$ are respectively the mean flux and standard deviation associated with the $i$-th component. For well-behaved components 1 and 2 of a lens, we indeed expect that $\frac{\sigma_1}{\bar{f}_1} \approx \frac{\sigma_2}{\bar{f}_2}$ as both time series are replicates of one another, but one is magnified and shifted in time, such that for lensed quasars, we expect that
\begin{equation}
\fieldName{dlogvar} = \left| \log_{10} \frac{\sigma_1}{\bar{f}_1} - \log_{10} \frac{\sigma_2}{\bar{f}_2} \right| \lesssim 0.5.
\end{equation}
Similarly, we expect that the time series of quasars have significant variance, or equivalently, for a pair of lensed images, that
\begin{equation}
\fieldName{minvar} = \operatorname{min}\left( \frac{\sigma_1}{\bar{f}_1}, \frac{\sigma_2}{\bar{f}_2} \right) \gtrsim 0.05 .
\end{equation}
If the time series of lensed components have a sufficiently high S/N, we also expect that their time delay can be identified without much ambiguity, meaning that the number of optima in the $\chi^2$ curve and correlation function, \fieldName{chi2_nopt} and \fieldName{corr_nopt} fields from Table \ref{tbl:time_delays}, respectively, are low.
 
We shortlisted 168\,786 potentially interesting pairs based on the criteria described above, supplemented by additional empirical criteria, such as the consistency of the parallaxes of the two sources and the exclusion of sources located in the Galactic plane or bulge. When a pair meets these criteria, all the sources of the multiplet are retained for analysis.
For these 168\,786 candidates, 80 Monte Carlo resamplings of the fluxes within their error bars are performed, and both methods of searching for delays are applied. From these results, we derive the mean values of the time delays, \fieldName{td_chi2_mc} and \fieldName{td_corr_mc}, along with their standard deviations, after 3-$\sigma$ clipping.

\begin{figure}
\centering
\includegraphics[width=0.9\linewidth]{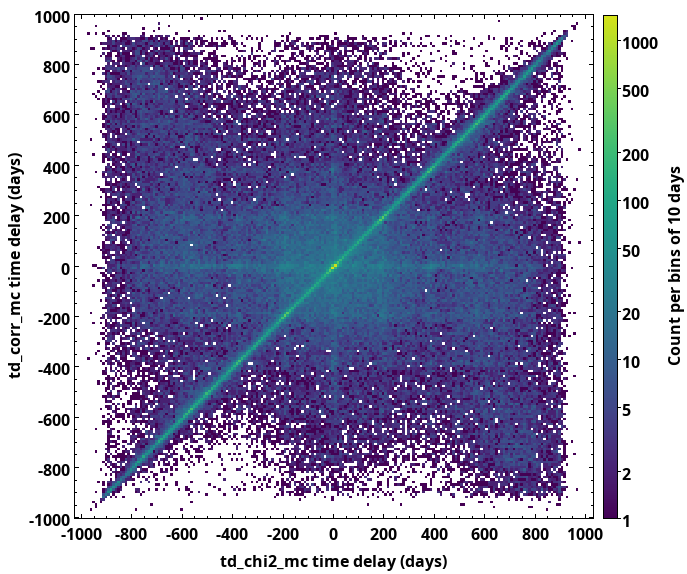}
\caption{Comparison of time delay estimates derived using $\chi^2$ statistic and correlation method for all the 168\,786 couples with 80 Monte Carlo resamplings. In this 2D histogram, time delays are binned in 10 days intervals.}
\label{td_all}
\end{figure}

We present in Figure \ref{td_all} the comparison of the mean time delay estimates resulting from the 80 Monte Carlo resamplings of the flux for the 168\,786 couples analysed with the two methods. 

\begin{figure}
    \includegraphics[width=0.45\textwidth]{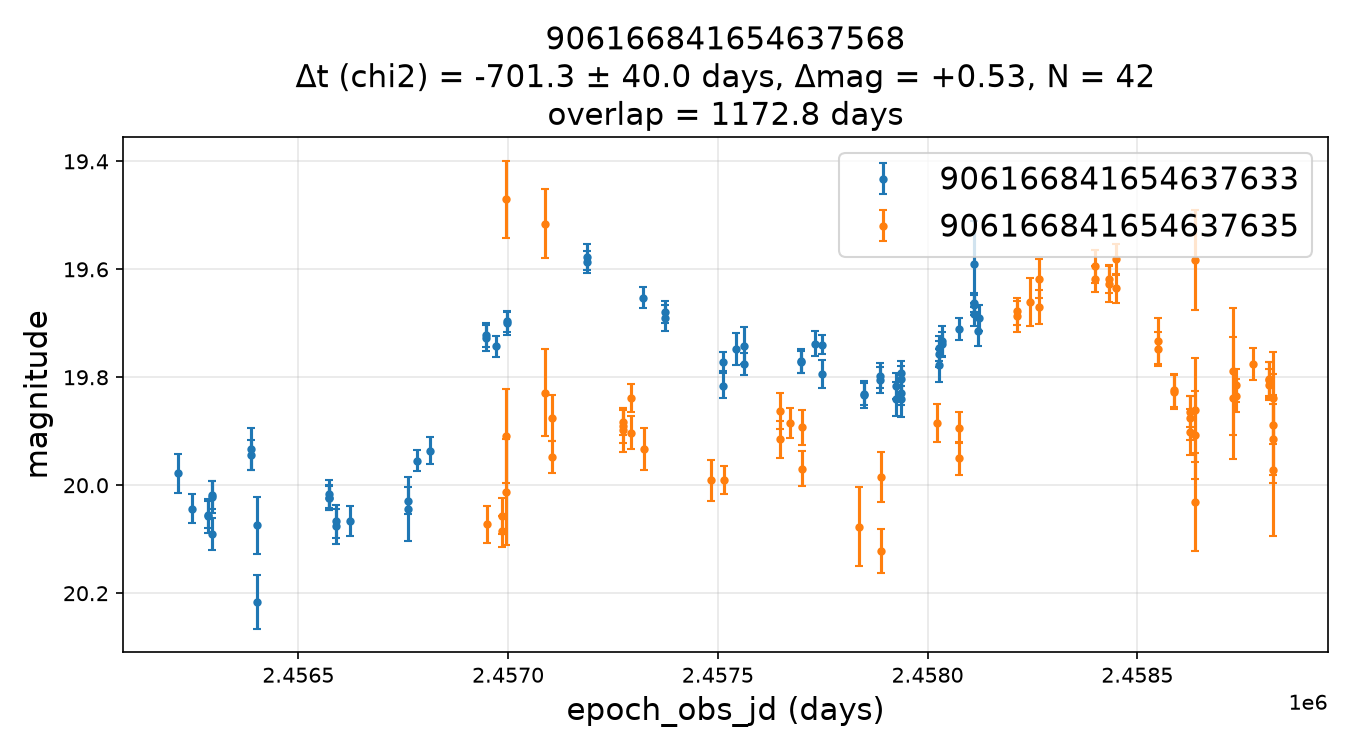}\\
    \includegraphics[width=0.45\textwidth]{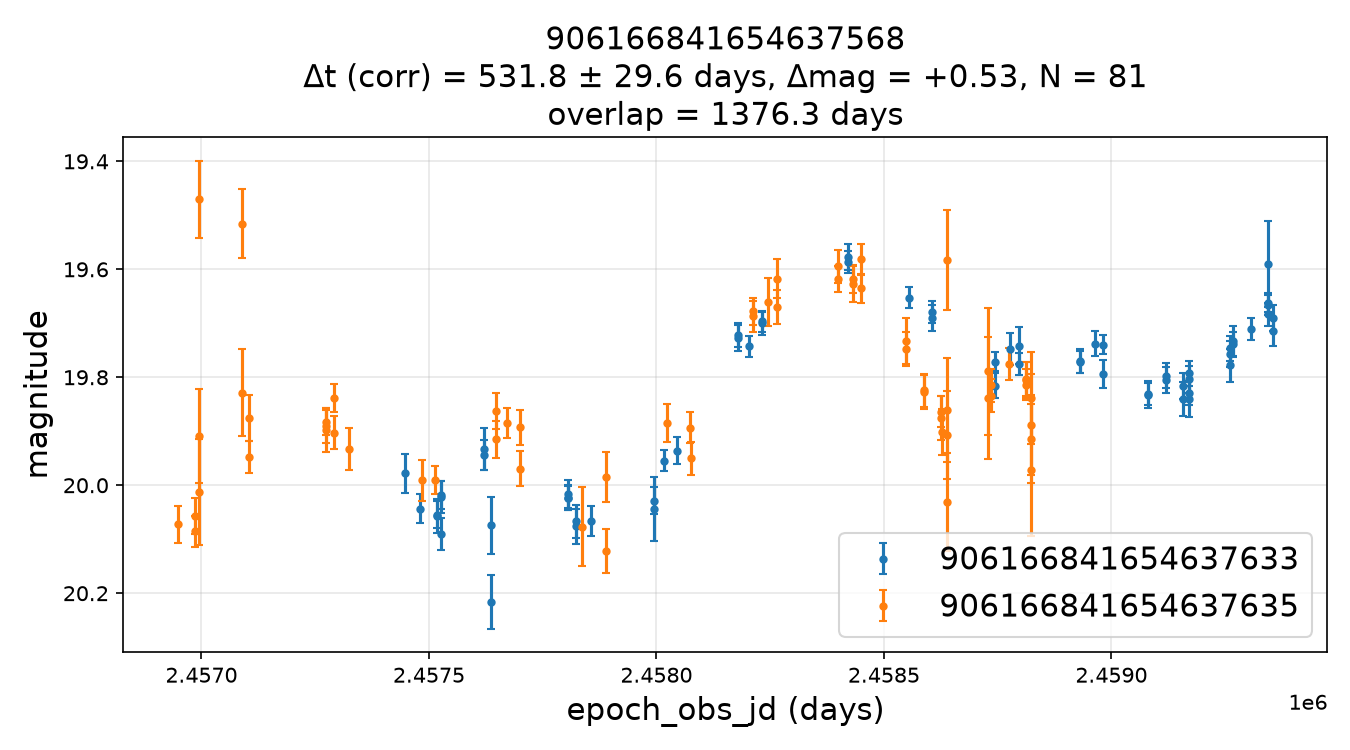}\\
\caption{G-band time series of \gaia source\_id=906166841654637568 shifted in time and in magnitude ($\Delta$mag reported in the label) with results found by $\chi^2$ (top) and by the correlation methods (bottom). The correlation delay maximises the similarity of the curves and the $\chi^2$ method has clearly found a secondary optimum.}
\label{fig:delay_notwork}
\end{figure}

More than 22\% of the sources show consistent time-delay estimates with a relative error that is less than 10\% between the two methods, as indicated by the overdensity along the main diagonal. The known lensed quasars generally lie on the diagonal of this figure, but not all sources on the diagonal are genuine lensed quasars: the two methods just led to the same optimum. The couples with discrepant delays may result from poorly sampled light curves, which can produce degenerate solutions even for genuine gravitational lensed quasars, but more probably, they arise from pairs of sources with intrinsically uncorrelated variability. As an illustration, in Figure \ref{fig:delay_notwork} we present a promising gravitational lensing candidate for which the $\chi^2$ method converges towards a secondary minimum, with a wrong delay estimate of -701 days whereas the correlation method finds a delay of +531 days. The visual inspection tends to confirm the correlation delay.

\section{Selection of lens candidates}\label{candidates}
%%%%%%%%%%%%%%%%%%%%%%%%%%%%%%%%%%%%%%%%%%%%%%%%%%%%%%%%%%%% candidates

To identify strongly lensed quasars out of the \linktoEGtable{grav_lens_combination} table, we used a variation of the transductive Positive-Unlabelled (PU) machine learning algorithm of \cite{2010arXiv1010.0772M} described in Section \ref{sec:pu_learning}. The goal of the algorithm is twofold: (i) identify quasars contained in the \linktoEGtable{grav_lens_component} table and subsequently (ii) identify pairs of lensed quasars from the \linktoEGtable{grav_lens_combination} table. This semi-supervised learning method only requires a small set of positive instances (here quasars or lensed quasars) and a larger set of unlabelled instances (either positive or negative) in order to extract the positive instances from the full dataset. It hence does not require any explicit classification of the negative instances (contaminants). Pairs of components with the highest lensing scores are then visually inspected in order to provide the final list of candidates.

\subsection{Quasar identification}
\label{ssec:qso_identification}

\begin{figure}
    \centering
    \includegraphics[width=\linewidth]{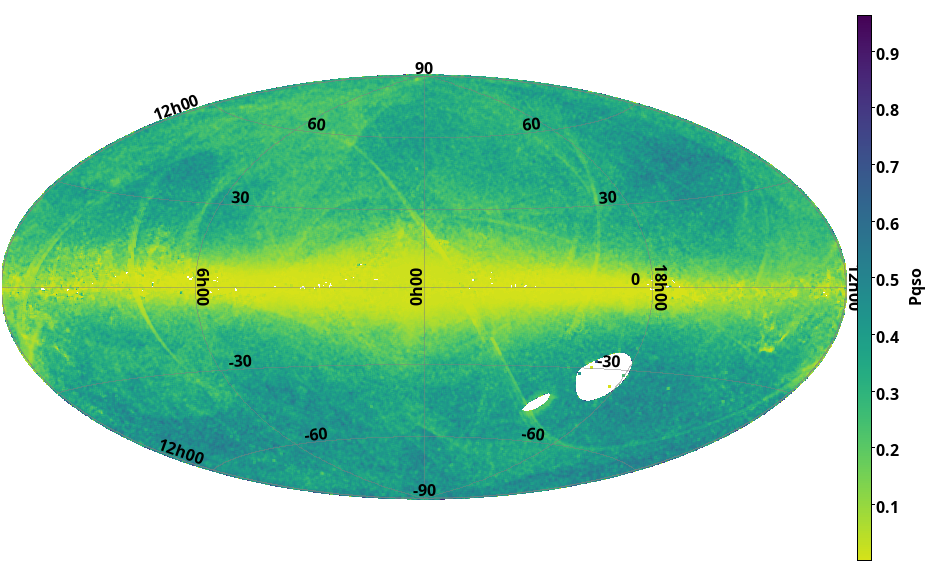}
    \includegraphics[width=\linewidth]{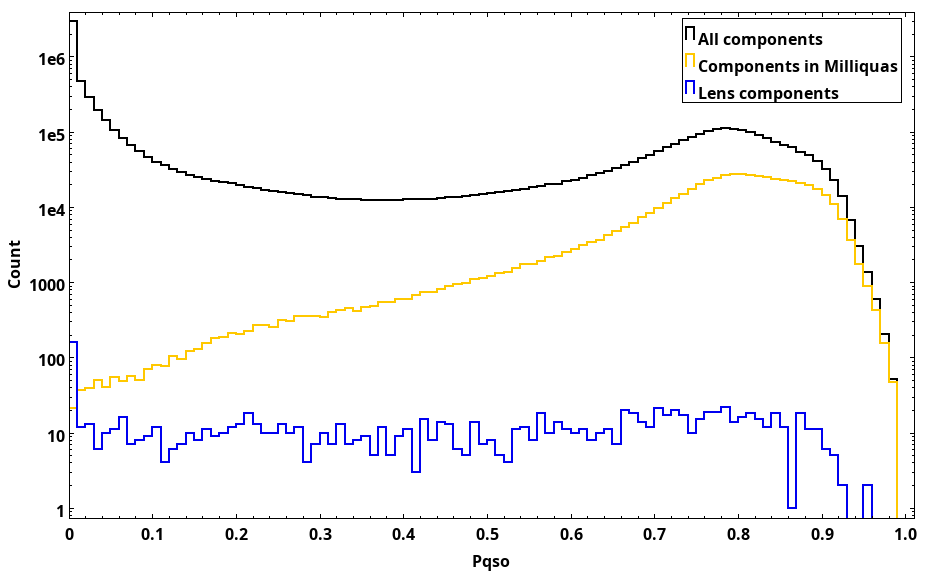}
    \caption{(Top) Sky distribution of the QSO scores, \fieldName{Pqso}, in galactic coordinates. (Bottom) Distribution of the QSO scores for all components contained in the \linktoEGtable{grav_lens_component} table (black); for those contained in the Milliquas quasar catalogue of \cite{2023OJAp....6E..49F} (orange) and for lens components found in \cite{2026Ducourant} (blue) using a bin width of $\Delta \fieldName{Pqso} = 0.01$.}
    \label{fig:Pqso}
\end{figure}

The identification of quasars is an important step of our methodology as it allows us to discard most of the contaminants on a per-source basis. The PU model is trained on positive instances (quasars) found in the Milliquas quasar catalogue of \cite{2023OJAp....6E..49F} using a search radius of $1\arcsec$ and is applied to all components contained in the \linktoEGtable{grav_lens_component} table. To build the model, we used $N=100$ iterations with $K=100$ bootstrap resamplings and took as inputs the source parallax; proper motions; G, BP and RP photometry and redshift information, as described in Section \ref{ssec:adql_qso_identification}. The sky distribution of the resulting QSO scores, \fieldName{Pqso}, is shown in Figure \ref{fig:Pqso}. As expected, most of the sources in the galactic plane have low QSO scores. Some lines, associated with lower scores, can also be seen crossing the galactic plane. These lines can be matched to contaminants contained in our input quasar list (see Section \ref{inputlist}), where most of them have \linktoEGparam{grav_lens_input_list}{catalogue_id}$=16$\footnote{Note that a low purity of one of the \linktoEGparam{grav_lens_input_list}{catalogue_id} does not imply that the input catalogue is itself impure owing to the incremental way of building the \linktoEGtable{grav_lens_input_list} where most of the genuine quasars it contains may be assigned to a previous \linktoEGparam{grav_lens_input_list}{catalogue_id}.} (Sergei Klioner, private communication, 2022). Looking at the distribution of \fieldName{Pqso} in Figure \ref{fig:Pqso} (Bottom), we see that 30.1\% of all components have $\fieldName{Pqso} > 0.5$, amongst which $99.3\%$ have the \linktoEGparam{grav_lens_component}{is_quasar} flag set. Conversely, only 47.8\% of the sources having \linktoEGparam{grav_lens_component}{is_quasar}={\tt true} have $\fieldName{Pqso} > 0.5$, which is explained by the moderate purity (but high completeness) of our input quasar list. This cut concurrently retains 96.7\% of the Milliquas components. Lensed quasars from \cite{2026Ducourant} however, have a much flatter distribution, with 46.3\% of the components that have $\fieldName{Pqso} \geq 0.5$.

This lower identification performance can mainly be explained by the presence of the lensing galaxy and of other lensed images in the vicinity of each component, as for example, the median size of the known lensed quasars from \cite{2026Ducourant} is of $1.8\arcsec$ whereas the size of the BP/RP window is of $2.1\arcsec$ \citep{2022DeAngeli}. This consequently affects the BP/RP colours and redshift astrophysical parameters, amongst which the \linktoEGparam{grav_lens_redshift}{zscore_qsoc} quality indicator is strongly correlated with \fieldName{Pqso}. The extended profile of the lensing galaxy can further cause spurious proper motions and absorption of light from the background quasar and, to a lesser extent, the magnification of the lensed images can also prevent an optimal identification of the QSOs. Finally, we should note that 11.2\% of the lensed images have at least one component within $300$ mas with a number of transits lower or equal to ten, which usually corresponds to the split of a single source into multiple components by the clustering algorithm (see Section \ref{clustering}). These are however cases where the lensing nature of the systems can hardly be estimated from \gaia-only data, owing to its instrumental limitation. We accordingly chose not to set a hard cut on \fieldName{Pqso} in order to reject contaminants, but instead use it as an input attribute for the lens identification as some other techniques, like time delays, may still provide some useful insights on their lensing nature.

In Table \ref{tbl:quasar_identification} we provide the 7 286 992 QSO scores associated with all components in the \linktoEGtable{grav_lens_component} table. We complemented the QSO score with a probability for the component to be magnified, \fieldName{Pmag}. The latter is computed by constructing the empirical cumulative distribution functions (CDF) of the \linktoEGparam{grav_lens_component}{g_flux} over bins of Milliquas redshift with a bin size $0.1$ and a constant step of $0.01$. The empirical CDF is then evaluated at \linktoEGparam{grav_lens_redshift}{redshift_qsoc} and \linktoEGparam{grav_lens_component}{g_flux}, such that \fieldName{Pmag} of the sources have a $G$ flux that is lower than \linktoEGparam{grav_lens_component}{g_flux} at \linktoEGparam{grav_lens_redshift}{redshift_qsoc}.

\begin{table}
    \centering
    \caption{Results of the quasar identification. \linktoEGparam{grav_lens_component}{source_id} is the GravLens source identifier and \fieldName{Pmag}, \fieldName{Pqso} are the magnification and QSO scores, respectively.}
    \label{tbl:quasar_identification}
{\small
\setlength{\tabcolsep}{4pt}
\begin{tabular}{rrrrr}
\hline \hline
  \multicolumn{1}{c}{\fieldName{source_id}} &
  \multicolumn{1}{c}{\fieldName{ra}} &
  \multicolumn{1}{c}{\fieldName{dec}} &
  \multicolumn{1}{c}{\fieldName{Pmag}} &
  \multicolumn{1}{c}{\fieldName{Pqso}} \\
\hline
5231098368388801 & 44.069258 & 4.521642 & 0.250 & 0.038 \\
25955586881908417 & 38.148089 & 11.482238 & 0.008 & 0.103 \\
35959562146705089 & 44.614599 & 18.588571 & 0.703 & 0.260 \\
79590451279589057 & 35.550714 & 16.786108 & 0.327 & 0.794 \\
82744469103341249 & 37.823802 & 18.012763 & 0.379 & 0.030 \\
\multicolumn{1}{c}{\vdots} & \multicolumn{1}{c}{\vdots} & \multicolumn{1}{c}{\vdots} & \multicolumn{1}{c}{\vdots} & \multicolumn{1}{c}{\vdots} \\
6872078004382729281 & 298.892642 & -16.120316 & 0.316 & 0.607 \\
6884268938339943489 & 317.308404 & -15.063310 & 0.173 & 0.039 \\
6887847543745948481 & 313.002528 & -13.543031 & 0.260 & 0.769 \\
6915795235243164737 & 314.449324 & -2.922907 & 0.740 & 0.149 \\
6916752085237236801 & 313.110706 & -2.229608 & 0.120 & 0.767 \\
\hline\end{tabular}
}
\end{table}

\subsection{Lens identification}
%%%%%%%%%%%%%%%%%%%%%%%%%%%%%%%%%
\label{ssec:lens_identification}

\begin{figure}
    \centering
    \includegraphics[width=\linewidth]{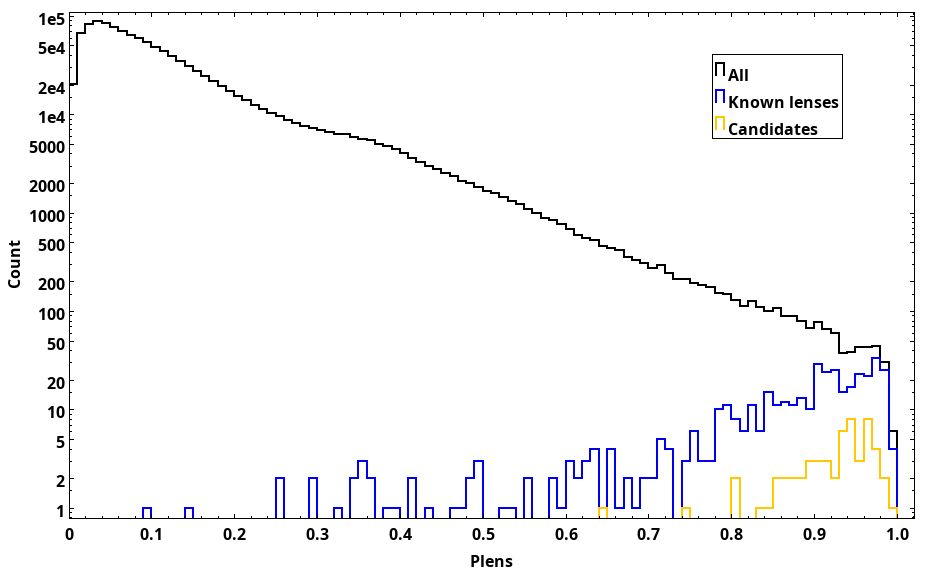}
    \includegraphics[width=\linewidth]{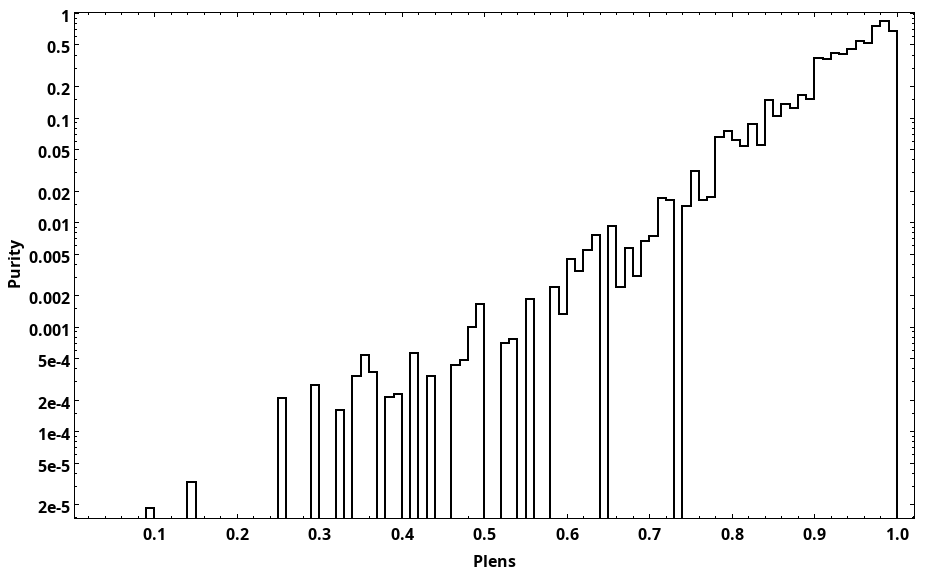}
    \caption{(Top) Distribution of \fieldName{Plens} for all pairs of components extracted from the ADQL query provided in Section \ref{ssec:adql_lens_identification} (black curve); for pairs of components identified as gravitational lenses in \cite{2026Ducourant} (blue curve) and for lens candidates reported in Table \ref{tbl:candidates} (orange curve). (Bottom) Lower limit on the purity, computed by assuming that all gravitational lenses in our sample are already known, or equivalently by dividing the number of known lenses (blue curve) by the total number of pairs (black curve) in the top plot. A bin size of $0.01$ was used in both plots.}
    \label{fig:Plens}
\end{figure}

As discussed in the previous sections, many parameters are available to try to identify strongly lensed quasars from \gaia data: magnitudes and colours (Section \ref{environment}); redshifts (\linktoEGtable{grav_lens_redshift} table); comparison of spectra (Section \ref{spectra}); time delays (Section \ref{timeseries}); and probability of magnification and QSO score (Section \ref{ssec:qso_identification}). Selecting efficient cuts over these many parameters is a complicated task that also requires taking the complex interdependency between all parameters into account. Instead, we decided to synthesise all the information from these parameters into a single lensing score, \fieldName{Plens}, through the use of PU learning. 

The input attributes that we used are described in Section \ref{ssec:adql_lens_identification}.
We discarded multiplets composed of more than 6 components, as these regions of higher density are less prone to be associated to gravitational lenses and because they quickly outnumber the multiplets composed of 2--6 components if we consider all the combinations of pairs of components. Components having $\fieldName{closest_dist} < 300$ mas and fewer than 11 transits are also discarded, as these are usually associated with erroneous splits of a single source, artificially increasing the number of false positive cases. After this filtering, 1 183 944 pairs of components are retained in 621 581 unique systems.

\begin{comment}
 Amongst the non-obvious fields we used, two are based on the normalised standard deviation of the epoch flux, $\frac{\sigma_i}{\bar{f}_i}$, as described in Table \ref{tbl:time_delays}. For well-behaved components of a lens, we expect that $\frac{\sigma_1}{\bar{f}_1} \approx \frac{\sigma_2}{\bar{f}_2}$ as both time series are replicates of one another, but one is magnified and shifted in time, such that for lenses, we expect that
 \begin{equation}
 \fieldName{dlogvar} = \left| \log_{10} \frac{\sigma_1}{\bar{f}_1} - \log_{10} \frac{\sigma_2}{\bar{f}_2} \right| \approx 0.
 \end{equation}
 Similarly, we expect that the time series of quasars have significant variance, or equivalently, for a pair of lensed quasars, that
 \begin{equation}
 \fieldName{minvar} = \operatorname{min}\left( \frac{\sigma_1}{\bar{f}_1}, \frac{\sigma_2}{\bar{f}_2} \right) \gg 0.
 \end{equation}
 Finally, if the time series of lensed components have a sufficiently high S/N, we expect that their time delay can be identified without much ambiguity, meaning that the number of optima in the $\chi^2$ curve and cross-correlation function, \fieldName{chi2_nopt} and \fieldName{corr_nopt} fields from Table \ref{tbl:time_delays}, respectively, are low.
\end{comment}

\begin{table*}
    \caption{Result of the lens identification. \fieldName{source_id_1} and \fieldName{source_id_2} are the GravLens source identifier, with $\fieldName{source_id_1} < \fieldName{source_id_2}$; \fieldName{ra}, \fieldName{dec} are the coordinates of the first component; \fieldName{minSnr} is the minimal S/N of the BP/RP spectra (\linktoEGparam{grav_lens_xp_mean_spectrum}{bp_snr} and \linktoEGparam{grav_lens_xp_mean_spectrum}{rp_snr}) taken over the two components, and provided here for convenience; and \fieldName{Plens} is the lensing score.}
    \label{tbl:lens_identification}
    \centering
    {\small
    \setlength{\tabcolsep}{4pt}
    \begin{tabular}{rrrrrr}
         \hline \hline
         \multicolumn{1}{c}{\fieldName{source_id_1}} &
         \multicolumn{1}{c}{\fieldName{source_id_2}} &
         \multicolumn{1}{c}{\fieldName{ra}} &
         \multicolumn{1}{c}{\fieldName{dec}} &
         \multicolumn{1}{c}{\fieldName{minSnr}} &
         \multicolumn{1}{c}{\fieldName{Plens}} \\
         \hline
            1475457506834977345 & 1475457506834977347 & 202.530615 & 38.012156 & 1.420 & 0.997218 \\
            1183277886779443905 & 1183277886779443907 & 228.910782 & 15.193312 & 4.241 & 0.996175 \\
            6619041414888454465 & 6619041414888454467 & 333.410144 & -26.874194 & 1.130 & 0.992734 \\
            5465181511466638401 & 5465181511466638403 & 152.247356 & -29.188891 & 0.391 & 0.992536 \\
            5376611108207616577 & 5376611108207616579 & 169.245300 & -44.490839 & 1.988 & 0.991980 \\
            \multicolumn{1}{c}{\vdots} & \multicolumn{1}{c}{\vdots} & \multicolumn{1}{c}{\vdots} & \multicolumn{1}{c}{\vdots} & \vdots & \vdots \\
            5593301721645009089 & 5593301721645009093 & 111.778066 & -31.166023 & 2.447 & 0.002039 \\
            5231305630078469953 & 5231305630078469955 & 159.533617 & -70.919124 & 2.222 & 0.001929 \\
            5778037958785769153 & 5778037958785769155 & 253.963340 & -75.968104 & 2.917 & 0.001926 \\
            1868591771997243585 & 1868591771997243587 & 318.392933 & 36.750669 & 3.005 & 0.001894 \\
         \hline
    \end{tabular}
    }
\end{table*}

The PU learning is build upon the set of known lenses of \cite{2026Ducourant}. It uses $N=100$ iterations with $K=1000$ bootstrap resamplings (see Appendix \ref{sec:pu_learning}) and produces the lensing scores, $\fieldName{Plens}$, reported in Table \ref{tbl:lens_identification}. The distribution of \fieldName{Plens} is plotted in Figure \ref{fig:Plens}, where we see that $98.31\%$ of all pairs have $\fieldName{Plens} < 0.5$ whereas $93.84\%$ of the known lenses from \cite{2026Ducourant} have $\fieldName{Plens} > 0.5$. Assuming that all lenses from Table \ref{tbl:lens_identification} are already discovered, we can set a lower limit on the fraction of lenses that are identified in ranges of \fieldName{Plens} compared to the total number of pairs in that range, that is, the purity of the subset. From Figure \ref{fig:Plens} (Bottom), we see that a cut of the form $\fieldName{Plens} > 0.9$ yields a subset where more than $35\%$ of the pairs are known lenses. This ratio further increases to more than $50\%$ for $\fieldName{Plens} > 0.95$, although it quickly drops to $1\%$ for $\fieldName{Plens} \lesssim 0.7$. 

% \subsection{Selection of the lens candidates}
%%%%%%%%%%%%%%%%%%%%%%%%%%%%%%%%%%%%%%%%%%%%%
% \label{sec:lens_candidates}

\begin{table*}
    \caption{List of \red{63} gravitational lens candidates (see Section \ref{ssec:lens_identification}). \fieldName{ra} and \fieldName{dec} coordinates are those of the component with \fieldName{source_id_1}. Mean time delays are obtained from 80 Monte Carlo simulations using the $\chi^2$ and correlation methods (see Section \ref{ssec:lens_candidates_time_delays}). The reported time delay, $\Delta t$, correspond to the authors' recommended choice, if any. Finding charts of all these candidates are provided in Figure \ref{fig:candidates} of the Appendix while the time series associated to $\Delta t$ are plotted in Figure \ref{fig:delay_cand}. \red{[This list is still subject to some minor modifications]}}
    \label{tbl:candidates}
    \centering
{\tiny
\setlength{\tabcolsep}{4pt}

\begin{tabular}{rlllrrrr}
\hline \hline
\multicolumn{1}{c}{\#} &
\multicolumn{1}{c}{\linktoEGparam{grav_lens_combination}{name}} &
\multicolumn{1}{c}{\fieldName{source_id_1}} &
\multicolumn{1}{c}{\fieldName{source_id_2}} &
\multicolumn{1}{c}{\fieldName{ra}} &
\multicolumn{1}{c}{\fieldName{dec}} &
\multicolumn{1}{c}{\fieldName{Plens}} &
\multicolumn{1}{c}{$\Delta t$ (Days)} \\
\hline
  1 & DR4Gaia111658.873-442927.02 & 5376611108207616577 & 5376611108207616579 & 169.245300 & -44.490839 & 0.992 & -128$\pm$25\tablefootmark{a} \\
  2 & DR4Gaia080505.622+355049.48 & 906166841654637633 & 906166841654637635 & 121.273422 & 35.847073 & 0.986 &  \\
  3 & DR4Gaia232313.513-484718.54 & 6526248161127092801 & 6526248161127092803 & 350.806309 & -48.788483 & 0.984 & 79$\pm$16\tablefootmark{a} \\
  4 & DR4Gaia223335.198-051628.65 & 2624569027556830145 & 2624569027556830147 & 338.396664 & -5.274621 & 0.980 & 486$\pm$80\tablefootmark{a} \\
  5 & DR4Gaia194143.191-285236.96 & 6752707115039926721 & 6752707115039926723 & 295.429966 & -28.876936 & 0.980 & 143$\pm$44\tablefootmark{a} \\
  6 & DR4Gaia024442.335+404907.65 & 336682971665440193 & 336682971665440195 & 41.175991 & 40.818441 & 0.972 & 126\tablefootmark{b,c} \\
  7 & DR4Gaia190935.888-692400.03 & 6421230850621410625 & 6421230850621410627 & 287.399535 & -69.400006 & 0.971 & 250$\pm$31\tablefootmark{a} \\
  8 & DR4Gaia222050.302-161814.01 & 2598627665607607617 & 2598627665607607619 & 335.209592 & -16.303895 & 0.970 & -18$\pm$26\tablefootmark{a} \\
  9 & DR4Gaia111646.774-212247.48 & 3539315629025377857 & 3539315629025377859 & 169.195833 & -21.380120 & 0.966 & 457$\pm$31\tablefootmark{a} \\
  10 & DR4Gaia013020.607+072515.28 & 2566502031787343809 & 2566502031787343811 & 22.586014 & 7.421463 & 0.965 &  \\
  11 & DR4Gaia064249.922+533741.81 & 994220573234210369 & 994220573234210371 & 100.708005 & 53.628279 & 0.965 &  \\
  12 & DR4Gaia103626.118-854449.27 & 5190710591331427523 & 5190710591331427525 & 159.106007 & -85.747285 & 0.964 & 538$\pm$10\tablefootmark{b} \\
  13 & DR4Gaia131123.871+504425.30 & 1556530610888562369 & 1556530610888562371 & 197.849454 & 50.740356 & 0.964 &  \\
  14 & DR4Gaia140236.434-802052.90 & 5784961304331657537 & 5784961304331657541 & 210.651811 & -80.348026 & 0.963 & -54$\pm$21\tablefootmark{b} \\
  15 & DR4Gaia100229.447+444942.84 & 809836081028573121 & 809836081028573123 & 150.622975 & 44.828507 & 0.960 & 39$\pm$23\tablefootmark{b} \\
  16 & DR4Gaia180627.208+212822.32 & 4576280477009705409 & 4576280477009705411 & 271.613364 & 21.472861 & 0.953 & 18$\pm$13\tablefootmark{b} \\
  17 & DR4Gaia235327.233-453906.30 & 6531065568244549825 & 6531065568244549827 & 358.363472 & -45.651743 & 0.951 &  \\
  18 & DR4Gaia123429.403-124539.41 & 3528482454489042625 & 3528482454489042627 & 188.622513 & -12.760950 & 0.950 &  \\
  19 & DR4Gaia125454.869+084652.10 & 3733978355927712705 & 3733978355927712707 & 193.729562 & 8.781644 & 0.950 & 22$\pm$7\tablefootmark{a} \\
  20 & DR4Gaia102546.242-221020.59 & 5475468954572984769 & 5475468954572984771 & 156.442675 & -22.172389 & 0.949 & 59$\pm$15\tablefootmark{a} \\
  21 & DR4Gaia044657.199-085124.29 & 3185137748030354497 & 3185137748030354499 & 71.738326 & -8.856747 & 0.947 &  \\
  22 & DR4Gaia184013.362-705533.20 & 6419647107203845953 & 6419647107203845955 & 280.055686 & -70.925888 & 0.947 &  \\
  23 & DR4Gaia112235.029+232634.68 & 3992810303707454529 & 3992810303707454531 & 170.645997 & 23.443158 & 0.946 &  \\
  24 & DR4Gaia102129.241+324319.29 & 749039238407324865 & 749039238407324867 & 155.372489 & 32.722308 & 0.943 &  \\
  25 & DR4Gaia225816.560-482949.68 & 6515371757745259969 & 6515371757745259971 & 344.568994 & -48.497138 & 0.942 &  \\
  26 & DR4Gaia002702.719+023213.23 & 2547695057193424577 & 2547695057193424579 & 6.761332 & 2.537013 & 0.942 &  \\
  27 & DR4Gaia132800.174-074811.12 & 3630414844605628353 & 3630414844605628355 & 202.000729 & -7.803098 & 0.940 & 45$\pm$74\tablefootmark{b} \\
  28 & DR4Gaia063425.420+470204.84 & 967218972838939073 & 967218972838939075 & 98.605913 & 47.034674 & 0.939 &  \\
  29 & DR4Gaia044652.373-310216.62 & 4877987734675448001 & 4877987734675448003 & 71.718222 & -31.037947 & 0.937 & 599$\pm$17\tablefootmark{a} \\
  30 & DR4Gaia013115.385+251104.62 & 295028690906362561 & 295028690906362563 & 22.814103 & 25.184617 & 0.936 &  \\
  31 & DR4Gaia224204.373+055828.68 & 2706332736583329473 & 2706332736583329475 & 340.518226 & 5.974637 & 0.933 &  \\
  32 & DR4Gaia121504.295-200556.84 & 3517965690194096833 & 3517965690194096835 & 183.767893 & -20.099125 & 0.933 &  \\
  33 & DR4Gaia120450.543+442835.82 & 1539393725738984129 & 1539393725738984131 & 181.210597 & 44.476613 & 0.928 &  \\
  34 & DR4Gaia215150.000+264324.71 & 1799814188648495425 & 1799814188648495427 & 327.957543 & 26.723584 & 0.924 &  \\
  35 & DR4Gaia155637.871+792537.98 & 1708764390961011905 & 1708764390961011907 & 239.157790 & 79.427221 & 0.918 & 50$\pm$8\tablefootmark{b} \\
  36 & DR4Gaia161213.975-875233.39 & 5765260018763869761 & 5765260018763869763 & 243.058154 & -87.875942 & 0.914 & 328$\pm$8\tablefootmark{a} \\
  37 & DR4Gaia003227.054-452317.90 & 4980009945443865665 & 4980009945443865667 & 8.112721 & -45.388303 & 0.913 &  \\
  38 & DR4Gaia142009.736-283751.52 & 6269198908243532481 & 6269198908243532483 & 215.040572 & -28.630977 & 0.905 &  \\
  39 & DR4Gaia180651.388+091802.68 & 4482325039448257857 & 4482325039448257859 & 271.714114 & 9.300741 & 0.903 &  \\
  40 & DR4Gaia012953.090-260553.41 & 5036850362977062593 & 5036850362977062595 & 22.471209 & -26.098168 & 0.900 &  \\
  41 & DR4Gaia063657.141-463821.69 & 5552375120011463105 & 5552375120011463107 & 99.238093 & -46.639358 & 0.898 & 50$\pm$25\tablefootmark{b} \\
  42 & DR4Gaia012237.704-134422.55 & 2455548531017809985 & 2455548531017809987 & 20.657098 & -13.739597 & 0.896 &  \\
  43 & DR4Gaia154437.994-171010.84 & 6260562102676802241 & 6260562102676802243 & 236.157410 & -17.169155 & 0.893 &  \\
  44 & DR4Gaia211541.261-185659.85 & 6833020362068109889 & 6833020362068109891 & 318.921927 & -18.949959 & 0.885 &  \\
  45 & DR4Gaia024913.516-373035.25 & 5048655716244788673 & 5048655716244788675 & 42.306319 & -37.509795 & 0.885 &  \\
  46 & DR4Gaia022252.915-130126.57 & 5147456903403965889 & 5147456903403965891 & 35.721282 & -13.024919 & 0.878 &  \\
  47 & DR4Gaia034704.535-215433.27 & 5087747928752251841 & 5087747928752251845 & 56.768892 & -21.909242 & 0.877 &  \\
  48 & DR4Gaia080800.816-041637.08 & 3068013921149506497 & 3068013921149506499 & 122.003401 & -4.276968 & 0.867 &  \\
  49 & DR4Gaia202250.254-831534.29 & 6346665270562787265 & 6346665270562787267 & 305.701482 & -83.259720 & 0.866 & 287$\pm$28\tablefootmark{a} \\
  50 & DR4Gaia023908.858-472017.84 & 4752937567125418817 & 4752937567125418819 & 39.786908 & -47.338289 & 0.853 &  \\
  51 & DR4Gaia081123.243-182742.79 & 5719878427947049793 & 5719878427947049795 & 122.846841 & -18.461889 & 0.850 &  \\
  52 & DR4Gaia085253.902-014850.25 & 5763982828632691777 & 5763982828632691779 & 133.223712 & -1.813783 & 0.847 &  \\
  53 & DR4Gaia200306.569-481402.76 & 6670623486783036993 & 6670623486783036995 & 300.777374 & -48.234099 & 0.838 &  \\
  54 & DR4Gaia014137.248-220450.87 & 5135603343422713409 & 5135603343422713411 & 25.405206 & -22.080792 & 0.806 &  \\
  55 & DR4Gaia033001.368-441337.41 & 4846916158845877953 & 4846916158845877955 & 52.507032 & -44.226556 & 0.806 &  \\
  56 & DR4Gaia142758.736-012136.24 & 3652633084090085057 & 3652633084090085059 & 216.994727 & -1.360068 & 0.745 & -324$\pm$27\tablefootmark{a} \\
  57 & DR4Gaia005521.305-371648.81 & 5001574044228370241 & 5001574044228370243 & 13.838774 & -37.280230 & 0.646 &  \\
  58 & DR4Gaia012402.108-633443.74 & 4712205265519507521 & 4712205265519507523 & 21.008784 & -63.578820 & & 112$\pm$34\tablefootmark{a} \\
  59 & DR4Gaia014635.197-651047.62 & 4698925329721004353 & 4698925329721004355 & 26.646652 & -65.179894 & & 79$\pm$33\tablefootmark{a} \\
  60 & DR4Gaia072841.304-524400.22 & 5492506814959449667 & 5492506814959449669 & 112.171713 & -52.733049 & & 31$\pm$10\tablefootmark{b} \\
  61 & DR4Gaia145016.504-355140.88 & 6202375092635805763 & 6202375092635805765 & 222.568757 & -35.861358 & & 19$\pm$64\tablefootmark{a} \\
  62 & DR4Gaia152919.757-034857.09 & 4402058736409076161 & 4402058736409076163 & 232.332316 & -3.815861 & & -17$\pm$16\tablefootmark{a} \\
  63 & DR4Gaia195817.133+525441.39 & 2089495787010228929 & 2089495787010228931 & 299.571394 & 52.911494 & & 142$\pm$16\tablefootmark{a} \\

\hline
\end{tabular}
\tablefoot{
\tablefoottext{a}{\fieldName{td_chi2_mc} in Table \ref{tbl:time_delays}}
\tablefoottext{b}{\fieldName{td_corr_mc} in Table \ref{tbl:time_delays}}
\tablefoottext{c}{Regarding DR4Gaia024442.335+404907.65, all time delays computed from Monte-Carlo simulations returned the same value of 126 days and thus a null uncertainty that we prefer not to report here.}
}
    }
\end{table*}

We initially selected pairs of components having $\fieldName{Plens} > 0.9$ and found 445 pairs, amongst which 217 are already known pairs according to \cite{2026Ducourant} and 36 are known candidate lenses from \citet[14 pairs]{2023A&A...672A.123H}, \citet[4 pairs]{2023MNRAS.520.3305L}, \citet[4 pairs]{2019MNRAS.483.4242L}, \citet[4 pairs]{2018MNRAS.479.5060L} and 10 pairs from other sources \citep{2017AJ....153..219S,  2018MNRAS.480.5017A, 2018MNRAS.479.4345A,
2020MNRAS.494.3491L, 2022A&A...659A.140C}. We visually inspected the 192 remaining pairs and isolated \red{40} promising candidates. We did a similar exercise for the 1011 pairs having $0.8 < \fieldName{Plens} \leq 0.9$ (103 known lenses, 34 known candidates) and isolated \red{15} additional candidates while \red{2} other candidates were serendipitously found at lower \fieldName{Plens} values of 0.646 and 0.745. Six candidates were manually selected based on the correspondence of their time series, although these don't have associated BP/RP mean spectra, and hence no $\fieldName{Plens}$. All \red{63} candidates are listed in Table \ref{tbl:candidates} and displayed in Figure \ref{fig:candidates} of the Appendix.

% \red{[Some "grade B" candidates, with $0.8 < \fieldName{Plens} < 0.9$ should still be added]}

\subsection{Time delay estimates of the lens candidates}
\label{ssec:lens_candidates_time_delays}
%%%%%%%%%%%%%%%%%%%%%%%%%%%%%%%%%%%%%%%%%%%%%%%%%%%%%%%%%
From the 168 786 couples analysed with Monte Carlo resampling in Section \ref{timeseries}, mean time delays were derived for \red{56} of the \red{63} candidates in Table \ref{tbl:time_delays}. We carefully visually inspected these and selected \red{27} with sufficient data and coherent agreement between the delays measured with the two methods. For two additional candidates (906166841654637568 and 5190710591331427456) the delays were discordant, but in both cases the $\chi^2$ method converged towards a secondary optimum (as illustrated in Figure \ref{fig:delay_notwork} for 906166841654637568).

We present the estimated time delays for these \red{27} candidates in Table~\ref{tbl:candidates} together with the corresponding shifted light curves in Figures~\ref{fig:delay_cand}. Although the delay measurements were performed using fluxes, the light curves are displayed in magnitudes 
%LD: (computed using the Gaia zero point of 25.687~mag) -> Removed (does not bring a lot of information)
to facilitate visual inspection. In each panel, the first component has been shifted in both time and magnitude; the applied magnitude offset ($\Delta$mag) is indicated in the legend. The preferred time-delay estimate, $\Delta t$, was selected on a case-by-case basis by linearly interpolating the light curve of the second component and comparing it with the time-shifted observations of the first component. 

Although these time-delay estimates are not yet highly precise, the similarity of the light curves and the consistency of the measured delays strongly support the interpretation of these source pairs as newly discovered gravitational lenses.

\section{Conclusions}\label{conclusion}
%%%%%%%%%%%%%%%%%%%%%%%%%%%%%%%%%%%%%%%%%%%%%%%%%%%%%%%%%%%% Conclusion

In this paper, we present the second generation of the GravLens catalogue, released as part of \gaia DR4. The catalogue is based on the transit-level analysis of \gaia observations around 4.6 million quasars and quasar candidates, using a dedicated clustering algorithm developed within DPAC to reconstruct individual components independently of the standard \gaia source cross-match.

The processing inherits the methodology introduced for the \gaia Focus Product Release while taking advantage of the substantially longer observational baseline available in DR4 and an updated clustering strategy optimised for completeness. As a result, the catalogue reaches significantly deeper into the close environments of quasars, recovering some
faint companions and blended sources that are absent from the \gaia DR4 source catalogue. Although this strategy inevitably increases the number of spurious detections around bright or extended objects, these are identified through dedicated quality indicators that allow users to construct samples adapted to their scientific objectives. For every reconstructed component, the catalogue provides internally calibrated BP/RP mean spectra together with quantitative indicators of spectral similarity between neighbouring sources. 

A major advance of this release is the introduction, for the first time, of a systematic exploitation of \gaia photometric time series to search for correlated variability and estimate time delays between nearby components. These temporal measurements constitute a new observable for the identification of gravitationally lensed quasars, complementing the geometric and spectral information used in previous searches and providing estimates of their time delays.

The combination of astrometric configuration, photometric properties, spectral similarity, and temporal behaviour substantially improves the identification of genuine lensed quasars over chance alignments and other contaminants. The resulting catalogue therefore provides not only a comprehensive inventory of sources surrounding quasars, but also a homogeneous set of diagnostics tailored to the discovery and validation of strong gravitational lenses. Based on these diagnostics, we identify \red{63} high-confidence strong lens candidates and provide time delay estimates for \red{27} of them.

The GravLens catalogue should be regarded as complementary to the main \gaia DR4 catalogue. While \gaia DR4 provides the highest-quality astrometric and photometric measurements for resolved sources, GravLens extends its capabilities by recovering unresolved or blended components and by providing dedicated measurements at the level of the individual \gaia detections. This combination considerably enhances the scientific exploitation of \gaia for strong-lensing studies.

The catalogue presented here also establishes an important bridge between \gaia and the next generation of large astronomical surveys. Euclid and Rubin/LSST are expected to discover many thousands of new gravitationally lensed quasars, but their confirmation and modelling will benefit greatly from the unique combination of \gaia astrometry and long-term temporal monitoring. In this context, the GravLens catalogue provides both a valuable resource for immediate follow-up observations and a legacy dataset that will continue to support studies of galaxy evolution, dark matter substructure, microlensing, and precision cosmology through time-delay measurements.

Finally, the methods developed for GravLens demonstrate that the scientific exploitation of \gaia transit-level observations extends well beyond the construction of the nominal \gaia catalogue. By combining \gaia's unique angular resolution, all-sky coverage, and long-term temporal monitoring within a dedicated transit-level analysis, GravLens illustrates how the scientific return of the mission can be significantly extended beyond the standard source catalogue. 

%***************************************************************************************************
\begin{acknowledgements}
%***************************************************************************************************

We acknowledge support from `Observatoire Aquitain des Sciences de l'Univers (OASU)', from `Service National d'Observation (SNO) Gaia', and from `Actions sur projet INSU-PNGRAM'. The authors wish to acknowledge support from the ESA PRODEX Programme `Gaia-DPAC QSOs' and from the Belgian Federal Science Policy Office. The authors acknowledge support from the FAPESP (Fundação de Amparo à Pesquisa do Estado de São Paulo) and  S-Plus collaboration. This research has made use of the VizieR catalogue access tool, CDS, Strasbourg, France. The original description of the VizieR service was published in A\&AS 143, 23. This research has made use of ``Aladin sky atlas'' developed at CDS, Strasbourg Observatory, France. 

This work presents results from the European Space Agency (ESA) space mission {\it Gaia}. {\it Gaia} data are being processed by the {\it Gaia} Data Processing and Analysis Consortium (DPAC). Funding for the DPAC is provided by national institutions, in particular the institutions participating in the {\it Gaia} Multilateral Agreement (MLA). The {\it Gaia} mission website is \url{https://www.cosmos.esa.int/gaia}. The {\it Gaia} archive website is \url{https://archives.esac.esa.int/gaia}. The detailed list of acknowledgements for the {\it Gaia} mission and data processing can be found in \citet{DR4-DPACP-297} and at \url{https://gea.esac.esa.int/archive/documentation/GDR4/Miscellaneous/sec_acknowl}. Instructions for how to acknowledge the use of {\it Gaia} data are given at \url{https://www.cosmos.esa.int/web/gaia-users/credits}.
 
 Some of the authors are members of the {\it Gaia} Data Processing and Analysis Consortium (DPAC). This research is based on observations made with the NASA/ESA Hubble Space Telescope obtained from the Space Telescope Science Institute, which is operated by the Association of Universities for Research in Astronomy, Inc., under NASA contract NAS 5–26555. The Pan-STARRS1 Surveys (PS1) and the PS1 public science archive have been made possible through contributions by the Institute for Astronomy, the University of Hawaii, the Pan-STARRS Project Office, the Max-Planck Society and its participating institutes, the Max Planck Institute for Astronomy, Heidelberg and the Max Planck Institute for Extraterrestrial Physics, Garching, The Johns Hopkins University, Durham University, the University of Edinburgh, the Queen's University Belfast, the Harvard-Smithsonian Center for Astrophysics, the Las Cumbres Observatory Global Telescope Network Incorporated, the National Central University of Taiwan, the Space Telescope Science Institute, the National Aeronautics and Space Administration under Grant No. NNX08AR22G issued through the Planetary Science Division of the NASA Science Mission Directorate, the National Science Foundation Grant No. AST–1238877, the University of Maryland, Eotvos Lorand University (ELTE), the Los Alamos National Laboratory, and the Gordon and Betty Moore Foundation. This work is based [in part] on observations made with the NASA/ESA/CSA James Webb Space Telescope. The data were obtained from the Mikulski Archive for Space Telescopes at the Space Telescope Science Institute, which is operated by the Association of Universities for Research in Astronomy, Inc., under NASA contract NAS 5-03127 for JWST. DESI construction and operations is managed by the Lawrence Berkeley National Laboratory. This research is supported by the U.S. Department of Energy, Office of Science, Office of High-Energy Physics, under Contract No. DE–AC02–05CH11231, and by the National Energy Research Scientific Computing Center, a DOE Office of Science User Facility under the same contract. Additional support for DESI is provided by the U.S. National Science Foundation, Division of Astronomical Sciences under Contract No. AST-0950945 to the NSF’s National Optical-Infrared Astronomy Research Laboratory; the Science and Technology Facilities Council of the United Kingdom; the Gordon and Betty Moore Foundation; the Heising-Simons Foundation; the French Alternative Energies and Atomic Energy Commission (CEA); the National Council of Science and Technology of Mexico (CONACYT); the Ministry of Science and Innovation of Spain, and by the DESI Member Institutions. The DESI collaboration is honored to be permitted to conduct astronomical research on Iolkam Du’ag (Kitt Peak), a mountain with particular significance to the Tohono O’odham Nation. This research is based [in part] on data collected at the Subaru Telescope, which is operated by the National Astronomical Observatory of Japan. We are honored and grateful for the opportunity of observing the Universe from Maunakea, which has the cultural, historical, and natural significance in Hawaii.
\end{acknowledgements}

%%%%%%%%%%%%%%%%%%%%%%%%%%%%%%%%%%%%%%%%%%%%%%%%
\bibliographystyle{aa}
\bibliography{cu4_bibliography, main.bib}

%***************************************************************************************************
%***************************************************************************************************
\appendix
%***************************************************************************************************
%***************************************************************************************************

\section{Transductive Positive-Unlabelled learning}
%***************************************************************************************************
\label{sec:pu_learning}

The goal of the transductive Positive-Unlabelled (PU) learning is to identify positive instances (here quasars and lensed quasars) from a typically small subset of positive instances, $\mathcal{P}$, and a typically large subset of unlabelled instances, $\mathcal{U}$. The method we developed is largely inspired by the pioneer work of \cite{2010arXiv1010.0772M}, though we complemented its objectives to enable the identification of misclassified positive instances, or positive instances that cannot be recognized as such, and to compute the final score based on an equal number of classifiers. To do so, the algorithm randomly splits the set of positive and unlabelled instances into two subsets of equal size and then performs a traditional inductive PU learning based on a bootstrap aggregation with $K$ resampling \citep{2010arXiv1010.0772M}. The first positive and unlabelled subsets are used to train a classifier that is later applied to the second subsets and conversely, which ensures that all predictions are independent of the subsets on which they are trained. The procedure is then repeated $N$ times to avoid overfitting a specific subset and to enhance its generalization capability. In the context of this work, we decided to use Extremely Randomized Trees \citep{Geurts2006} as a base classifier, benefiting from its ability to deal with missing attributes; its fast training and its performance that are close to more complex, state-of-the-art algorithms \citep{3600270.3600307}. The main steps of the PU learning algorithm are sketched in Algorithm \ref{alg:pu_learning}.

For the identification of quasars, we removed the duplicated entries (as one source can be matched to multiple quasars from our input list) prior to running the algorithm and then propagated the result of the unique entries to the duplicated ones.

For the processing of lensed quasars, we added a filtering step before training the $c_1$ and $c_2$ classifiers so as to reject pairs of components from the training set that are found within 30$\arcsec$ of one of the pairs contained in the prediction set. This ensures that the training and prediction sets are independent, as some components are shared between pairs.

\begin{algorithm}
\caption{Transductive Positive-Unlabelled learning}\label{alg:pu_learning}
\begin{algorithmic}
\Require $\mathcal{P}$, $\mathcal{U}$: sets of positive and unlabelled instances; $N$: number of iterations; $K$: Number of bootstrap resampling
\Ensure Scores $s : \vec{x} \rightarrow [0, 1]$ for each instance $\vec{x}$ to be positive
\State
\State Initialize $s(\vec{x}) \gets 0, \forall \vec{x} \in \mathcal{P} \cup \mathcal{U}$
\State $i \gets 0$
\While{$i < N$}
\State Randomly split $\mathcal{U}$ into $\mathcal{U}_1$, $\mathcal{U}_2$ and $\mathcal{P}$ into $\mathcal{P}_1$, $\mathcal{P}_2$
\State $j \gets 0$
\While{$j < K$}
\State Draw a bootstrap sample $\mathcal{U}_1'$ of size $\left|\mathcal{P}_1\right|$ from $\mathcal{U}_1$.
\State Train a classifier $c_1$ to discriminate $\mathcal{P}_1$ against $\mathcal{U}_1'$
\State $s(\vec{x}) \gets s(\vec{x}) + \frac{c_1(\vec{x})}{N K}, \forall \vec{x} \in \mathcal{U}_2 \cup \mathcal{P}_2$
\State
\State Draw a bootstrap sample $\mathcal{U}_2'$ of size $\left|\mathcal{P}_2\right|$ from $\mathcal{U}_2$.
\State Train a classifier $c_2$ to discriminate $\mathcal{P}_2$ against $\mathcal{U}_2'$
\State $s(\vec{x}) \gets s(\vec{x}) + \frac{c_2(\vec{x})}{N K}, \forall \vec{x} \in \mathcal{U}_1 \cup \mathcal{P}_1$
\State
\State $j \gets j + 1$
\EndWhile
\State $i \gets i + 1$
\EndWhile
\end{algorithmic}
\end{algorithm}

%***************************************************************************************************
\section{ADQL queries}
\label{ADQL}
%***************************************************************************************************
\subsection{Extraction of all multiplets composed of four components from the \linktoEGtable{grav_lens_component} table}
\label{ssec:adql_sources}
The following query is an example of the extraction of fields of multiplets composed of four components along with their mean astrometry and photometry. This query focusses on compact components having low flux dispersion.  
{\small
\begin{verbatim}
SELECT * 
FROM gaidr4.grav_lens_component
WHERE n_components = 4
AND flag = 0
AND ra_std < 50
AND dec_std < 50
AND g_mag_std < 0.1
AND n_obs > 3
\end{verbatim}
}

\subsection{Identification of quasars}
\label{ssec:adql_qso_identification}

The following query returns the basic input data needed for the identification of quasars by the PU learning algorithm in Section \ref{ssec:qso_identification}.

{\small
\begin{verbatim}
SELECT gravlens.source_id,
       gravlens.g_flux,
       gravlens.bp_flux,
       gravlens.rp_flux,
       photo.phot_g_mean_mag,
       photo.bp_rp, 
       (POWER(astro.pmra/astro.pmra_error,2) +
          POWER(astro.pmdec/astro.pmdec_error,2) -
          2*astro.pmra_pmdec_corr*astro.pmra /
          astro.pmra_error*astro.pmdec /
          astro.pmdec_error) /
          (1-POWER(astro.pmra_pmdec_corr,2)) 
          AS chi2pm,
       astro.parallax_over_error,
       z.redshift_qsoc,
       z.zscore_qsoc
FROM gaiadr4.grav_lens_component AS gravlens
LEFT JOIN gaiadr4.all_source_astrometry AS astro 
  ON astro.source_id = gravlens.matched_source_id
LEFT JOIN gaiadr4.all_source_photometry AS photo 
  ON photo.source_id = gravlens.matched_source_id
LEFT JOIN gaiadr4.grav_lens_redshift AS z
  ON z.source_id = gravlens.matched_source_id
\end{verbatim}
}
where
\begin{equation}
    \fieldName{chi2pm} = \begin{pmatrix} \mu_{\alpha^\star} & \mu_\delta \end{pmatrix} \begin{pmatrix}
        \sigma_{\mu_{\alpha^\star}}^2 & \sigma_{\mu_{\alpha^\star}} \sigma_{\mu_\delta} \rho \\
        \sigma_{\mu_{\alpha^\star}} \sigma_{\mu_\delta} \rho & \sigma_{\mu_\delta}^2
    \end{pmatrix}^{-1} \begin{pmatrix} \mu_{\alpha^\star} \\ \mu_\delta \end{pmatrix}
    \label{eq:chi2pm}
\end{equation}
is a $\chi^2$ value associated with the hypothesis that the object has a total proper motion that is compatible with zero given its tangential proper motions, $\mu_{\alpha^\star}$ and $\mu_\delta$; associated uncertainties $\sigma_{\mu_{\alpha^\star}}$ and $\sigma_{\mu_\delta}$, respectively; and noise correlation $\rho$.

The eight attributes used by the PU learning algorithm then consist of: \linktoparam{all--source_catalogues}{all_source_photometry}{phot_g_mean_mag}, \linktoparam{all--source_catalogues}{all_source_photometry}{bp_rp}, $\log_{10} \fieldName{chi2pm}$, $\log_{10} \big|\,\linktoparam{all--source_catalogues}{all_source_astrometry}{parallax_over_error}\,\big|$, \linktoEGparam{grav_lens_redshift}{redshift_qsoc}, \linktoEGparam{grav_lens_redshift}{zscore_qsoc} and the asinh $G$ magnitude and BP/RP color \citep{1999AJ....118.1406L} 
\begin{equation}
\fieldName{g_asinh} = -\frac{2.5}{\log(10)} \operatorname{sinh}^{-1}\frac{\linktoEGparam{grav_lens_component}{g_flux}}{2}
\label{eq:g_asinh}
\end{equation}
and 
\begin{equation}
\fieldName{bprp_asinh} = -\frac{2.5}{\log(10)} \left( \operatorname{sinh}^{-1} \frac{\linktoEGparam{grav_lens_component}{bp_flux}}{2} - \operatorname{sinh}^{-1} \frac{\linktoEGparam{grav_lens_component}{rp_flux}}{2} \right),
\label{eq:bprp_asinh}
\end{equation}
respectively. Equations \ref{eq:g_asinh} and \ref{eq:bprp_asinh} are computed outside the ADQL query because no $\operatorname{sinh}^{-1}$ implementation is available in ADQL and that we voluntarily do not use the equivalence $\operatorname{sinh}^{-1} x = \log\left(x + \sqrt{x^2 + 1}\right)$ due to its numerical round-off errors.

\subsection{Lens identification}
\label{ssec:adql_lens_identification}
The following query returns basic input data needed for the identification of lenses by the PU learning algorithm in Section \ref{ssec:lens_identification}.

{\small
% This ADQL query was checked to provide exactly the same number of pairs and exactly the same value of the parameters as the one we use in our PU learning. It ran in 2 min in the geapre environment.
\begin{verbatim}
-- Get the distance to the closest component
-- in multiplets composed of 2-6 components.
WITH distances AS (
  SELECT c1.source_id,
         3.6e6*MIN(DISTANCE(POINT(c1.ra, c1.dec), 
                            POINT(c2.ra, c2.dec))) 
           AS closest_dist
  FROM gaiadr4.grav_lens_component AS c1
  INNER JOIN gaiadr4.grav_lens_component AS c2
    ON c1.lens_source_id=c2.lens_source_id 
       AND c1.source_id<>c2.source_id
  WHERE 2<=c1.n_components AND c1.n_components<=6
  GROUP BY c1.source_id
),
-- Get the set of valid components, meaning those
-- that are part of multiplets composed of 2-6 
-- components, while either
--   a) having no other component within 300 mas
--       or 
--   b) having more than 10 transits
valid_components AS (
  SELECT c.source_id,
         c.lens_source_id,
         c.component_id,
         c.ra,
         c.dec,
         c.bp_flux,
         c.rp_flux,
         d.closest_dist,
         a.ipd_frac_multi_peak,
         a.astrometric_excess_noise,
         p.bp_rp,
         z.redshift_qsoc,
         z.redshift_qsoc_logprob
  FROM gaiadr4.grav_lens_component AS c
  INNER JOIN distances AS d
    ON c.source_id = d.source_id
  LEFT JOIN gaiadr4.all_source_astrometry AS a
    ON c.matched_source_id = a.source_id
  LEFT JOIN gaiadr4.all_source_photometry AS p
    ON c.matched_source_id = p.source_id
  LEFT JOIN gaiadr4.grav_lens_redshift AS z
    ON c.matched_source_id = z.source_id
  WHERE c.n_obs > 10 OR d.closest_dist > 300
),
-- Get the pairs of components on which the 
-- PU model is trained
lens_training_set AS (
  SELECT LEAST(c1.source_id,c2.source_id) 
           AS source_id_1,
         GREATEST(c1.source_id,c2.source_id) 
           AS source_id_2,
         c1.ra,
         c1.dec,
         c1.bp_flux AS bp_flux_1,
         c1.rp_flux AS rp_flux_1,
         c2.bp_flux AS bp_flux_2,
         c2.rp_flux AS rp_flux_2,
         ABS(c1.bp_rp-c2.bp_rp) AS dcolor,
         IF_THEN_ELSE(
           c1.redshift_qsoc_logprob 
           > c2.redshift_qsoc_logprob, 
           c1.redshift_qsoc, 
           c2.redshift_qsoc) AS z,
         LEAST(c1.redshift_qsoc_logprob,
               c2.redshift_qsoc_logprob) 
           AS min_redshift_qsoc_logprob,
         GREATEST(c1.redshift_qsoc_logprob,
                  c2.redshift_qsoc_logprob) 
           AS max_redshift_qsoc_logprob,
         ABS(c1.redshift_qsoc-c2.redshift_qsoc) AS dz,
         c.chi2r, c.gof, c.wasserstein_distance,
         LEAST(c1.closest_dist,c2.closest_dist) 
           AS closest_dist,
         3.6e6*DISTANCE(POINT(c1.ra,c1.dec),
                        POINT(c2.ra,c2.dec)) AS sep,
         LEAST(c1.ipd_frac_multi_peak,
               c2.ipd_frac_multi_peak) AS min_fmpeak,
         GREATEST(c1.ipd_frac_multi_peak,
                  c2.ipd_frac_multi_peak) AS max_fmpeak,
         LEAST(c1.astrometric_excess_noise,
               c2.astrometric_excess_noise) 
           AS min_aen,
         GREATEST(c1.astrometric_excess_noise,
                  c2.astrometric_excess_noise) 
           AS max_aen
  FROM ( SELECT lens_source_id, components,
           chi2r, gof, wasserstein_distance
    FROM gaiadr4.grav_lens_combination 
    WHERE n_components=2 ) AS c
  INNER JOIN valid_components AS c1
    ON c.lens_source_id=c1.lens_source_id 
       AND c1.component_id
           = ARRAY_ELEMENT(c.components,1)
  INNER JOIN valid_components AS c2
    ON c.lens_source_id=c2.lens_source_id 
       AND c2.component_id
           = ARRAY_ELEMENT(c.components,2)
)
SELECT * FROM lens_training_set
\end{verbatim}
}

Each pair is uniquely identified by the combination of \fieldName{source_id_1} and \fieldName{source_id_2} with $\fieldName{source_id_1} < \fieldName{source_id_2}$. We complement the upper query with the minimal S/N of the BP/RP spectra (\linktoEGparam{grav_lens_xp_mean_spectrum}{bp_snr} and \linktoEGparam{grav_lens_xp_mean_spectrum}{rp_snr}) taken over the two components, \fieldName{minSnr} (provided in Table \ref{tbl:lens_identification} for convenience); with the \fieldName{dlogvar}, \fieldName{minvar}, \fieldName{chi2_min}, \fieldName{chi2_nopt}, \fieldName{corr_max} and \fieldName{corr_nopt} fields from Table \ref{tbl:time_delays}; and with the magnification probability (\fieldName{Pmag_1} and \fieldName{Pmag_2}) and QSO scores (\fieldName{Pqso_1} and \fieldName{Pqso_2}) from Table \ref{tbl:quasar_identification} that are respectively associated with \fieldName{source_id_1} and \fieldName{source_id_2} in order to yield $\fieldName{Pqso} = \sqrt{\fieldName{Pqso_1} \times \fieldName{Pqso_2}}$ and $\fieldName{Pmag} = \operatorname{max}(\fieldName{Pmag_1}, \fieldName{Pmag_2})$.

The 24 fields used for the identification of lensed quasars are then given by 
\fieldName{z}, \fieldName{dz}, $\operatorname{sinh}^{-1}(\fieldName{min_redshift_qsoc_logprob})$, $\operatorname{sinh}^{-1}(\fieldName{max_redshift_qsoc_logprob})$, 
\fieldName{sep}, \fieldName{closest_dist}, 
\fieldName{Pqso}, \fieldName{Pmag}, 
\fieldName{dlogvar}, \fieldName{minvar}, \fieldName{chi2_min}, \fieldName{chi2_nopt}, \fieldName{corr_max}, \fieldName{corr_nopt}, 
$\operatorname{sinh}^{-1}(\fieldName{minSnr})$, \fieldName{min_fmpeak}/100, \fieldName{max_fmpeak}/100, $\log \operatorname{max}(\fieldName{min_aen},10^{-3})$, $\log \operatorname{max}(\fieldName{max_aen},10^{-3})$, 
$\operatorname{sinh}^{-1}(\linktoEGparam{grav_lens_combination}{chi2r})$, $\operatorname{sinh}^{-1}(\linktoEGparam{grav_lens_combination}{gof})$, $\operatorname{sinh}^{-1}(\linktoEGparam{grav_lens_combination}{wasserstein_distance})$, 
\fieldName{dcolor} and $\fieldName{dcolor_asinh} = \left| \fieldName{bprp_asinh_1} - \fieldName{bprp_asinh_2} \right|$ where \fieldName{bprp_asinh_i} is computed from \fieldName{bp_flux_i} and \fieldName{rp_flux_i} using Equation \ref{eq:bprp_asinh}.

\onecolumn
\begin{landscape}
\section{Table of time delays}
%%%%%%%%%%%%%%%%%%%%%%%%%%%%%%%%%%%
% For rotated long tables in appendices, we use the method described in appendix A, combined with \{landscape\}.
{\small
\setlength{\tabcolsep}{5pt}
\begin{longtable}{rrrrrrrrrrrr}
        \caption{List of 2 604 456 time delays computed using the \fieldName{chi2} and \fieldName{corr} methods described in Section \ref{timeseries}. The \fieldName{source_id} field corresponds to the internal GravLens identifier. Time delays are reported in the \fieldName{td_chi2}, \fieldName{td_corr}, without uncertainties, while for the most promising cases, 80 Monte-Carlo resampling are performed in order to derive the mean values, \fieldName{td_chi2_mc} and \fieldName{td_corr_mc}, along with their standard deviations. The minimum and maximum of the \fieldName{chi2} and \fieldName{corr} methods are respectively reported in the \fieldName{chi2_min} and \fieldName{corr_max} fields, while the total number of optima are given in the \fieldName{chi2_nopt} and \fieldName{corr_nopt} fields. Finally, the absolute difference of the logarithmic variance is given by $\fieldName{dlogvar} = \left| \log_{10} \frac{\sigma_1}{\bar{f}_1} - \log_{10} \frac{\sigma_2}{\bar{f}_2} \right|$ where $\bar{f}_i$ and $\sigma_i$ are the mean and standard deviation of the epoch flux, and the minimal variance by $\fieldName{minvar} = \operatorname{min}(\frac{\sigma_1}{\bar{f}_1},\frac{\sigma_2}{\bar{f}_2})$.}
    \label{tbl:time_delays} \\
    \hline \hline
                                                  % Control_general32_SuperComplet38
                                                  % --------------------------------
    \multicolumn{1}{c}{\fieldName{source_id_1}} & % SourceIdComponent1
    \multicolumn{1}{c}{\fieldName{source_id_2}} & % SourceIdComponent1
    \multicolumn{1}{c}{\fieldName{dlogvar}} &     % varflux
    \multicolumn{1}{c}{\fieldName{minvar}} &      % min(SigFlux1/Flux1,SigFlux2/Flux2) 
    \multicolumn{1}{c}{\fieldName{td_chi2}} &     % rt_eqm_her
    \multicolumn{1}{c}{\fieldName{chi2_min}} &    % eqm_her_min
    \multicolumn{1}{c}{\fieldName{chi2_nopt}} &   % N_opt_eqm_t0
    \multicolumn{1}{c}{\fieldName{td_corr}} &     % rt_cor_her
    \multicolumn{1}{c}{\fieldName{corr_max}} &    % cor_her_max
    \multicolumn{1}{c}{\fieldName{corr_nopt}} &   % N_opt_cor_t0
    \multicolumn{1}{c}{\fieldName{td_chi2_mc}} &  % rt_eqm_her_2 \pm Sig_rt_eqm_her_2
    \multicolumn{1}{c}{\fieldName{td_corr_mc}} \\ % rt_cor_her_2 \pm Sig_rt_cor_her_2
    \hline
    % Command: java -jar ~/Bureau/Travail/topcat-full.jar -stilts tpipe in=time_delays.fits out=- ofmt=csv | awk -F, 'function td(v,err){if(length(v)==0)return "";if(length(err)==0)return sprintf("%.1f",v); else return sprintf("%.1f $\\pm$ %.2f",v,err);} (FNR>1){printf("%s & %s & %.5f & %.5f & %.0f & %.3f & %d & %.0f & %.3f & %d & %s & %s \\\\\n", $1, $2, $3, $4, $5, $6, $7, $8, $9, $10, td($11,$12), td($13,$14));}'
292746448364987073 & 292746448364987075 & 1.30811 & 0.00947 & -548 & 0.768 & 13 & -534 & 0.195 & 11 &  &  \\
1048449487444848321 & 1048449487444848323 & 1.91839 & 0.00273 & -94 & 0.850 & 19 & -612 & 0.273 & 19 &  &  \\
1072960964586726081 & 1072960964586726083 & 0.06034 & 0.10064 & 605 & 0.776 & 12 & -659 & 0.325 & 10 & 779.8 $\pm$ 93.00 & -699.5 $\pm$ 105.87 \\
1341613402334520001 & 1341613402334520003 & 0.01011 & 0.04667 & 398 & 1.250 & 11 & 379 & 0.298 & 9 &  &  \\
1346164349681361601 & 1346164349681361603 & 1.00344 & 0.01840 & -449 & 0.971 & 17 & 103 & 0.125 & 15 &  &  \\
1356416234753450689 & 1356416234753450691 & 0.36358 & 0.02424 & 235 & 0.765 & 16 & -641 & 0.248 & 14 &  &  \\
1376878146147004097 & 1376878146147004099 & 1.02144 & 0.00144 & -650 & 0.858 & 17 & 637 & 0.241 & 17 &  &  \\
1904867336361815745 & 1904867336361815747 & 0.30302 & 0.03015 & -96 & 0.835 & 14 & -95 & 0.228 & 12 &  &  \\
1959818629714974401 & 1959818629714974403 & 0.19776 & 0.02804 & -193 & 0.774 & 23 & 644 & 0.179 & 19 &  &  \\
1962970379794716481 & 1962970379794716483 & 0.38837 & 0.02958 & -358 & 0.958 & 25 & -1 & 0.130 & 25 &  &  \\
2053005847939433281 & 2053005847939433283 & 0.98344 & 0.00755 & -565 & 0.914 & 23 & 118 & 0.136 & 23 &  &  \\
2112129096426657601 & 2112129096426657603 & 0.97503 & 0.01359 & -666 & 0.830 & 23 & -667 & 0.214 & 24 &  &  \\
2129809513980453569 & 2129809513980453571 & 0.20690 & 0.05444 & -476 & 0.955 & 23 & -481 & 0.250 & 19 &  &  \\
2278359066810868417 & 2278359066810868419 & 0.65708 & 0.01890 & -673 & 0.684 & 29 & -674 & 0.242 & 29 &  &  \\
2434848983379436225 & 2434848983379436227 & 1.15842 & 0.00879 & -204 & 0.982 & 7 & -201 & 0.212 & 7 &  &  \\
2904278708285550273 & 2904278708285550275 & 1.31745 & 0.00396 & -437 & 0.974 & 21 & -567 & 0.215 & 15 &  &  \\
2938303026890741569 & 2938303026890741571 & 0.10539 & 0.00914 & -573 & 0.946 & 23 & 533 & 0.168 & 23 &  &  \\
2938303026890741571 & 2938303026890741573 & 0.77933 & 0.00914 & -535 & 0.846 & 11 & -535 & 0.289 & 9 &  &  \\
2938303026890741569 & 2938303026890741573 & 0.67395 & 0.01165 & -261 & 0.887 & 23 & -262 & 0.239 & 21 &  &  \\
3109192869290361665 & 3109192869290361667 & 0.10631 & 0.01780 & 262 & 0.712 & 15 & 262 & 0.192 & 11 &  &  \\
\multicolumn{1}{c}{$\vdots$} & \multicolumn{1}{c}{$\vdots$} & $\vdots$ &  $\vdots$ & $\vdots$ & $\vdots$ & $\vdots$ & $\vdots$ & $\vdots$ & $\vdots$ & & \\
4046697815310010817 & 4046697815310010825 & 0.65411 & 0.01314 & -212 & 0.704 & 13 & -213 & 0.349 & 11 & -223.9 $\pm$ 32.05 & -228.5 $\pm$ 32.37 \\
4046697815310010819 & 4046697815310010821 & 0.18347 & 0.02234 & 382 & 0.973 & 22 & -809 & 0.416 & 20 & 385.6 $\pm$ 22.09 & -796.0 $\pm$ 58.36 \\
4046697815310010819 & 4046697815310010823 & 0.15534 & 0.02234 & -415 & 0.749 & 13 & -448 & 0.372 & 9 & -452.9 $\pm$ 109.16 & -226.0 $\pm$ 11.20 \\
4046697815310010819 & 4046697815310010825 & 0.42376 & 0.02234 & -310 & 0.812 & 10 & -313 & 0.403 & 8 & -15.0 $\pm$ 7.07 & 101.0 $\pm$ 57.64 \\
4046697815310010821 & 4046697815310010823 & 0.02813 & 0.03194 & -20 & 0.795 & 10 & 772 & 0.414 & 8 & -616.7 $\pm$ 89.31 & -17.5 $\pm$ 29.79 \\
4046697815310010821 & 4046697815310010825 & 0.24029 & 0.03408 & -3 & 0.881 & 12 & -3 & 0.264 & 11 & -566.5 $\pm$ 148.90 & -2.9 $\pm$ 7.74 \\
4046697815310010823 & 4046697815310010825 & 0.26842 & 0.03194 & 166 & 0.806 & 16 & -698 & 0.431 & 14 & 184.1 $\pm$ 14.05 & -624.2 $\pm$ 127.04 \\
4138416975017165505 & 4138416975017165509 & 0.33816 & 0.05830 & -323 & 0.785 & 25 & -323 & 0.380 & 25 & 499.5 $\pm$ 7.37 & -462.5 $\pm$ 143.16 \\
4367566502599363137 & 4367566502599363143 & 1.30449 & 0.00335 & -393 & 1.064 & 22 & 702 & 0.344 & 19 & 199.2 $\pm$ 468.88 & 94.5 $\pm$ 546.14 \\
4367566502599363139 & 4367566502599363143 & 0.55378 & 0.06756 & -10 & 0.969 & 13 & -12 & 0.275 & 13 & -12.2 $\pm$ 9.69 & -14.0 $\pm$ 10.34 \\
4367566502599363141 & 4367566502599363143 & 0.72646 & 0.06756 & -32 & 0.950 & 11 & -39 & 0.312 & 13 & -34.1 $\pm$ 27.64 & -39.1 $\pm$ 31.52 \\
4774194214970557633 & 4774194214970557635 & 0.01342 & 0.19734 & 177 & 0.956 & 31 & 181 & 0.235 & 30 & 195.5 $\pm$ 26.38 & 197.8 $\pm$ 26.05 \\
1539367032515810881 & 1539367032515810883 & 0.00797 & 0.19004 & 219 & 0.923 & 13 & 191 & 0.465 & 11 & 228.0 $\pm$ 69.55 & 189.0 $\pm$ 46.06 \\
4970971199653471041 & 4970971199653471043 & 0.49683 & 0.13720 & 475 & 0.785 & 11 & 484 & 0.954 & 11 & 478.4 $\pm$ 11.21 & 485.9 $\pm$ 13.52 \\
4175590952050670275 & 4175590952050670277 & 0.24440 & 0.03396 & 678 & 0.578 & 11 & 666 & 0.204 & 11 & 687.2 $\pm$ 26.68 & 443.7 $\pm$ 36.51 \\
6727598809253337153 & 6727598809253337155 & 0.10844 & 0.00912 & 675 & 0.867 & 11 & 676 & 0.495 & 11 & -617.1 $\pm$ 217.50 & 697.2 $\pm$ 34.70 \\
6727598809253337153 & 6727598809253337157 & 0.57201 & 0.00912 & 444 & 0.858 & 13 & -534 & 0.254 & 14 & 446.0 $\pm$ 29.22 & -126.6 $\pm$ 398.50 \\
6727598809253337155 & 6727598809253337157 & 0.46357 & 0.01171 & 772 & 0.570 & 12 & -708 & 0.527 & 10 & 745.8 $\pm$ 60.11 & -642.0 $\pm$ 106.59 \\
3641418894415691713 & 3641418894415691715 & 0.59588 & 0.03754 & -209 & 0.833 & 19 & 528 & 0.125 & 19 & 197.2 $\pm$ 15.64 & 195.2 $\pm$ 16.30 \\
\hline
\end{longtable}
}
\end{landscape}

\section{Finding charts}
%%%%%%%%%%%%%%%%%%%%%%%%%%

\begin{figure*}[h!]
\centering
% [1] DR4Gaia111658.873-442927.02 (pairId=5376611108207616577_5376611108207616579, Plens=0.992)
\includegraphics[width=0.175\textwidth]{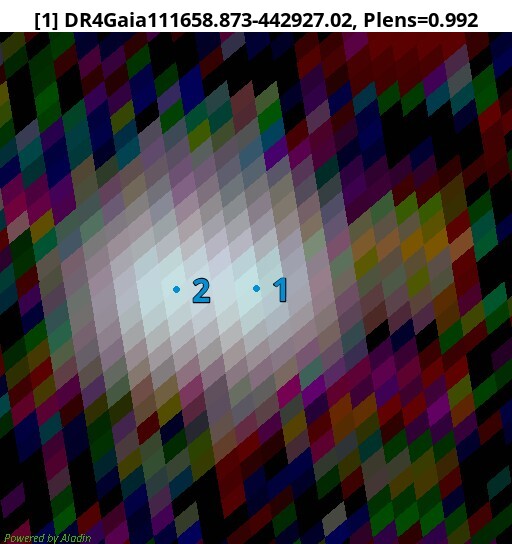}
% [2] DR4Gaia080505.622+355049.48 (pairId=906166841654637633_906166841654637635, Plens=0.986)
\includegraphics[width=0.175\textwidth]{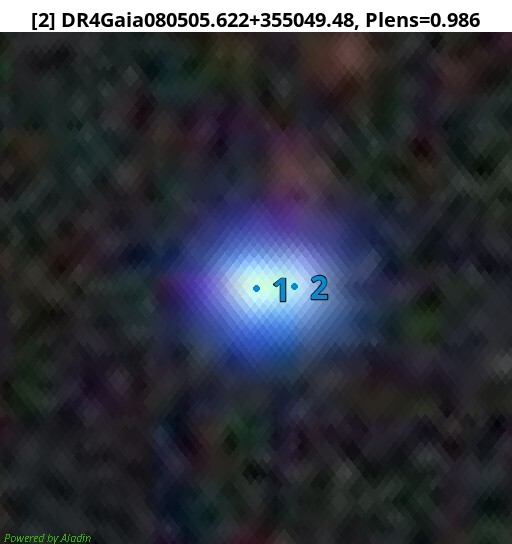}
% [3] DR4Gaia232313.513-484718.54 (pairId=6526248161127092801_6526248161127092803, Plens=0.984)
\includegraphics[width=0.175\textwidth]{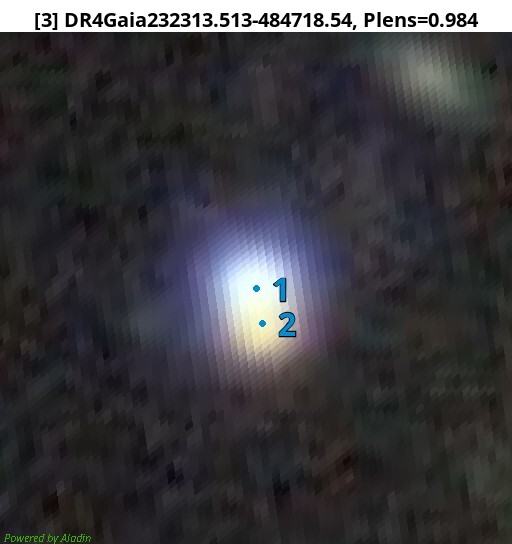}
% [4] DR4Gaia223335.198-051628.65 (pairId=2624569027556830145_2624569027556830147, Plens=0.980)
\includegraphics[width=0.175\textwidth]{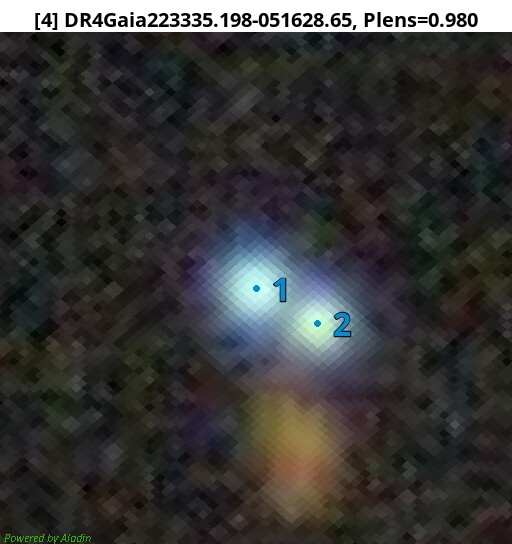}
% [5] DR4Gaia194143.191-285236.96 (pairId=6752707115039926721_6752707115039926723, Plens=0.980)
\includegraphics[width=0.175\textwidth]{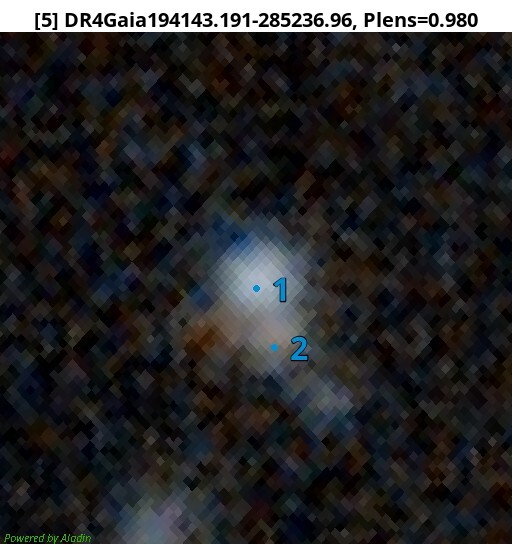}\\
% [6] DR4Gaia024442.335+404907.65 (pairId=336682971665440193_336682971665440195, Plens=0.972)
\includegraphics[width=0.175\textwidth]{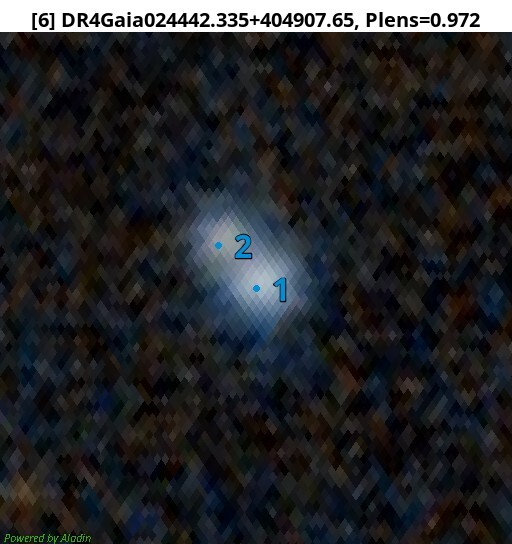}
% [7] DR4Gaia190935.888-692400.03 (pairId=6421230850621410625_6421230850621410627, Plens=0.971)
\includegraphics[width=0.175\textwidth]{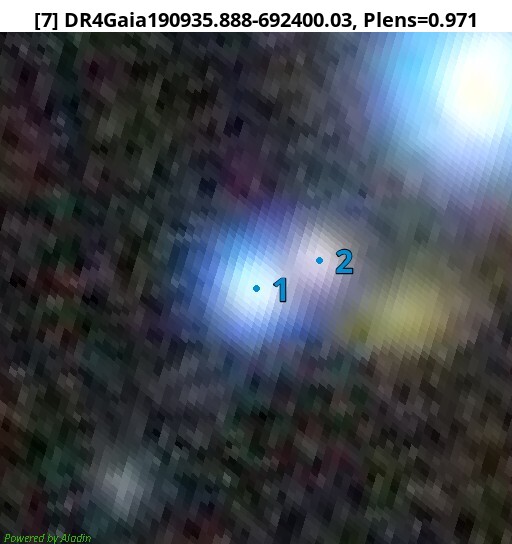}
% [8] DR4Gaia222050.302-161814.01 (pairId=2598627665607607617_2598627665607607619, Plens=0.970)
\includegraphics[width=0.175\textwidth]{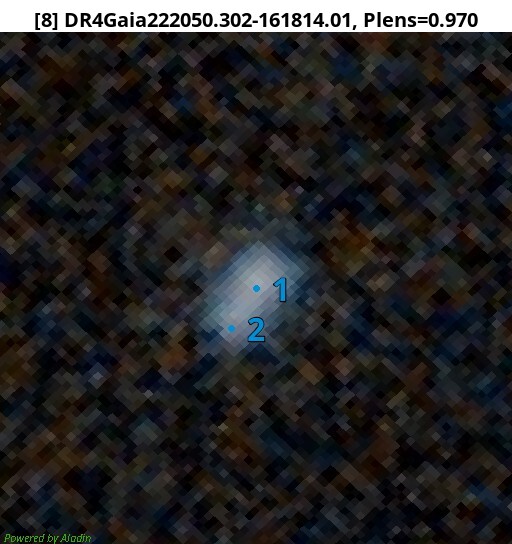}
% [9] DR4Gaia111646.774-212247.48 (pairId=3539315629025377857_3539315629025377859, Plens=0.966)
\includegraphics[width=0.175\textwidth]{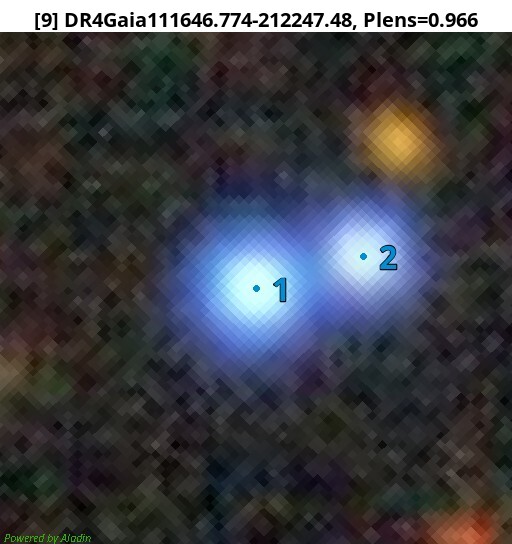}
% [10] DR4Gaia013020.607+072515.28 (pairId=2566502031787343809_2566502031787343811, Plens=0.965)
\includegraphics[width=0.175\textwidth]{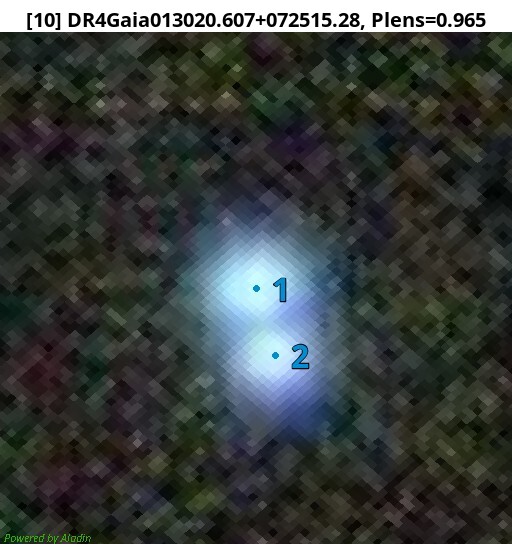}\\
% [11] DR4Gaia064249.922+533741.81 (pairId=994220573234210369_994220573234210371, Plens=0.965)
\includegraphics[width=0.175\textwidth]{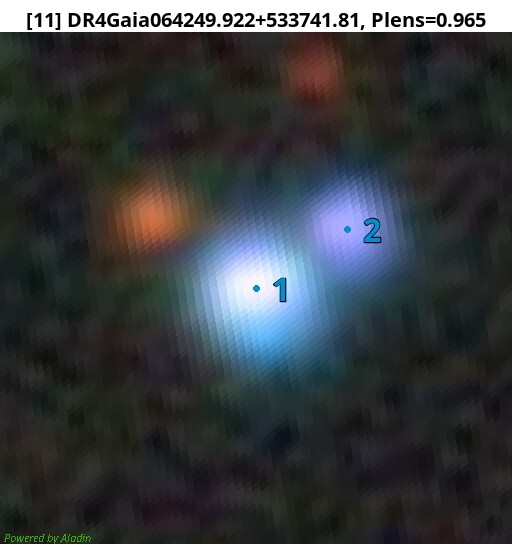}
% [12] DR4Gaia103626.118-854449.27 (pairId=5190710591331427523_5190710591331427525, Plens=0.964)
\includegraphics[width=0.175\textwidth]{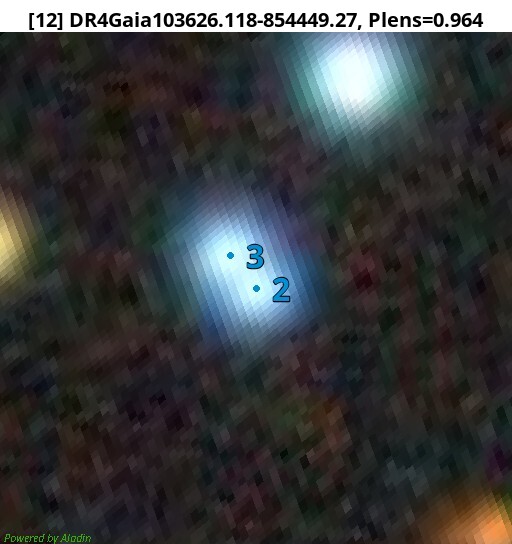}
% [13] DR4Gaia131123.871+504425.30 (pairId=1556530610888562369_1556530610888562371, Plens=0.964)
\includegraphics[width=0.175\textwidth]{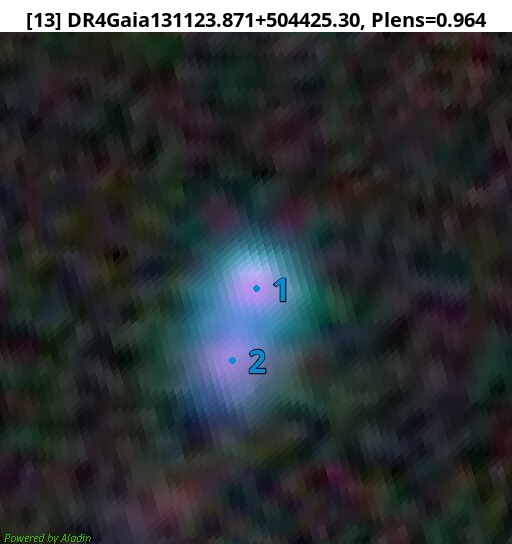}
% [14] DR4Gaia140236.434-802052.90 (pairId=5784961304331657537_5784961304331657541, Plens=0.963)
\includegraphics[width=0.175\textwidth]{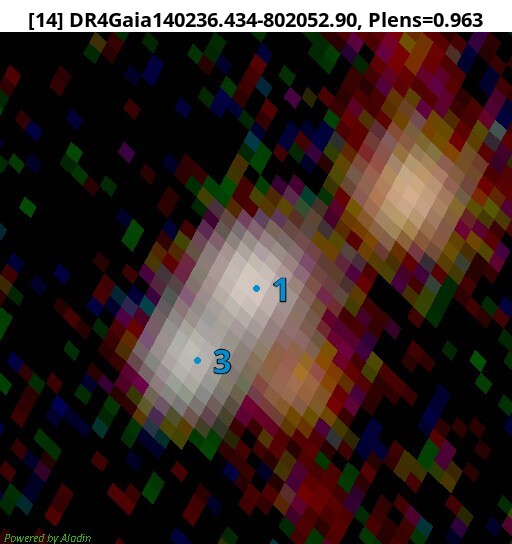}
% [15] DR4Gaia100229.447+444942.84 (pairId=809836081028573121_809836081028573123, Plens=0.960)
\includegraphics[width=0.175\textwidth]{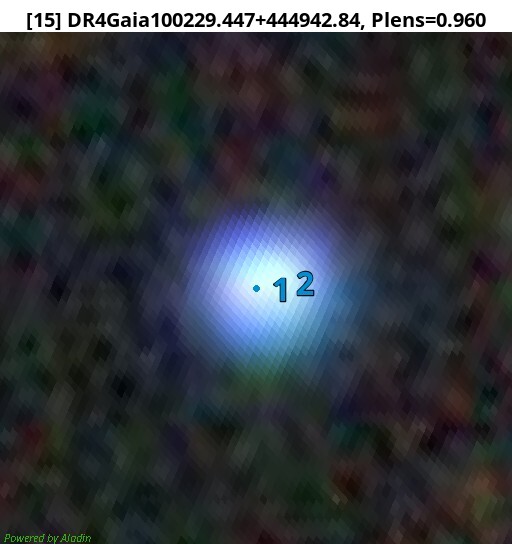}\\
% [16] DR4Gaia180627.208+212822.32 (pairId=4576280477009705409_4576280477009705411, Plens=0.953)
\includegraphics[width=0.175\textwidth]{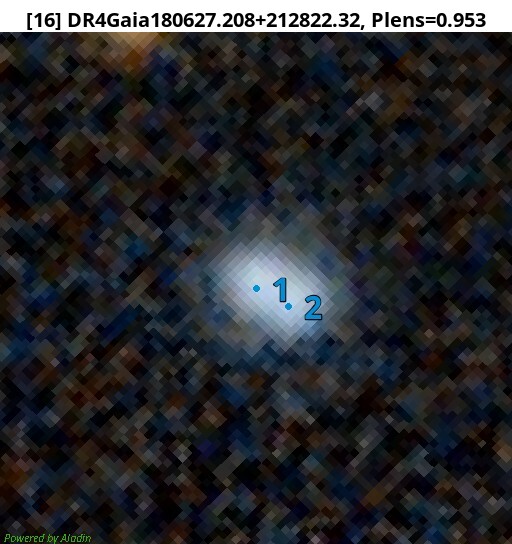}
% [17] DR4Gaia235327.233-453906.30 (pairId=6531065568244549825_6531065568244549827, Plens=0.951)
\includegraphics[width=0.175\textwidth]{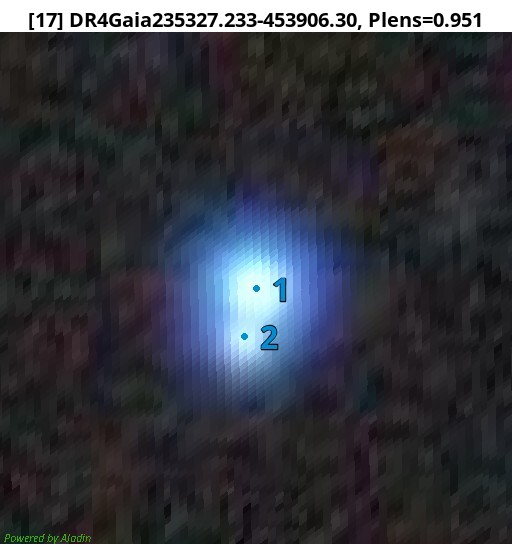}
% [18] DR4Gaia123429.403-124539.41 (pairId=3528482454489042625_3528482454489042627, Plens=0.950)
\includegraphics[width=0.175\textwidth]{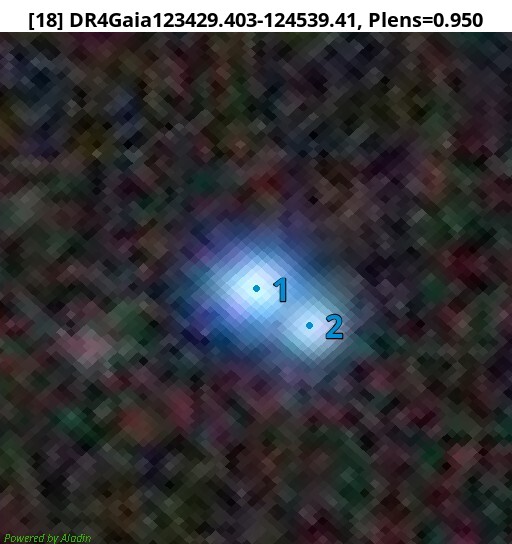}
% [19] DR4Gaia125454.869+084652.10 (pairId=3733978355927712705_3733978355927712707, Plens=0.950)
\includegraphics[width=0.175\textwidth]{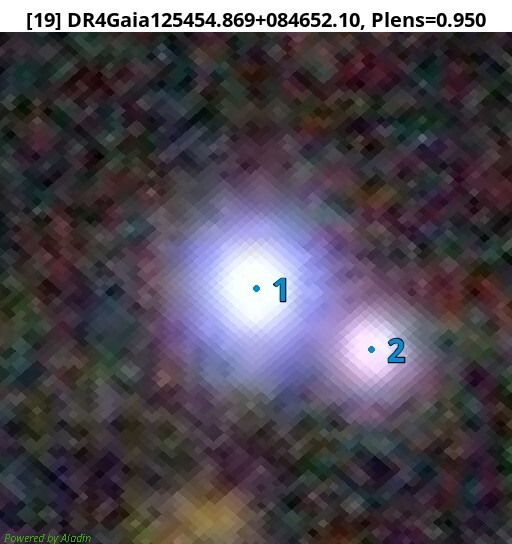}
% [20] DR4Gaia102546.242-221020.59 (pairId=5475468954572984769_5475468954572984771, Plens=0.949)
\includegraphics[width=0.175\textwidth]{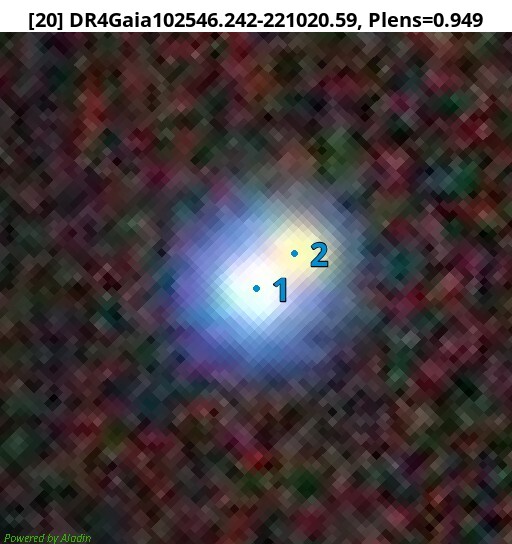}\\
% [21] DR4Gaia044657.199-085124.29 (pairId=3185137748030354497_3185137748030354499, Plens=0.947)
\includegraphics[width=0.175\textwidth]{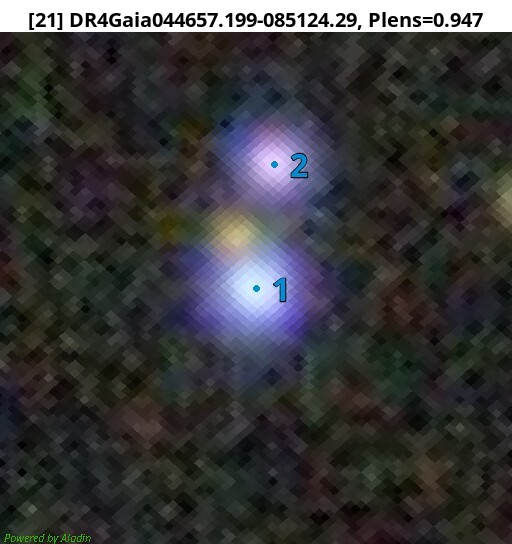}
% [22] DR4Gaia184013.362-705533.20 (pairId=6419647107203845953_6419647107203845955, Plens=0.947)
\includegraphics[width=0.175\textwidth]{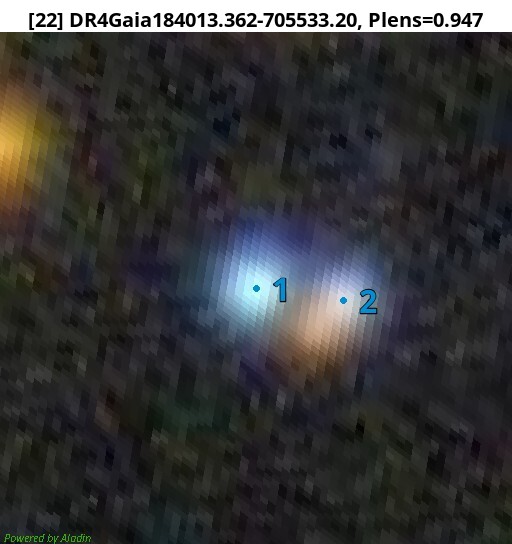}
% [23] DR4Gaia112235.029+232634.68 (pairId=3992810303707454529_3992810303707454531, Plens=0.946)
\includegraphics[width=0.175\textwidth]{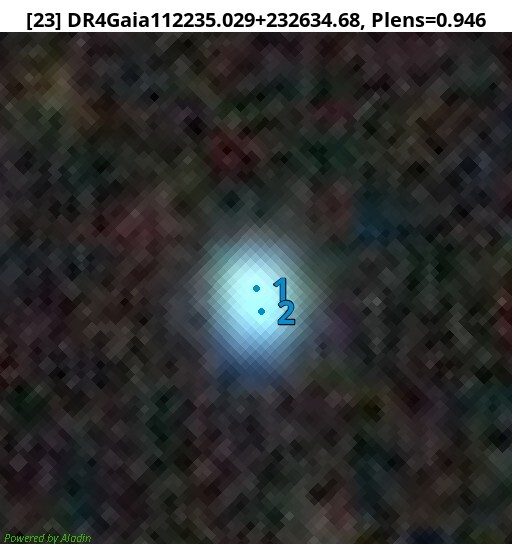}
% [24] DR4Gaia102129.241+324319.29 (pairId=749039238407324865_749039238407324867, Plens=0.943)
\includegraphics[width=0.175\textwidth]{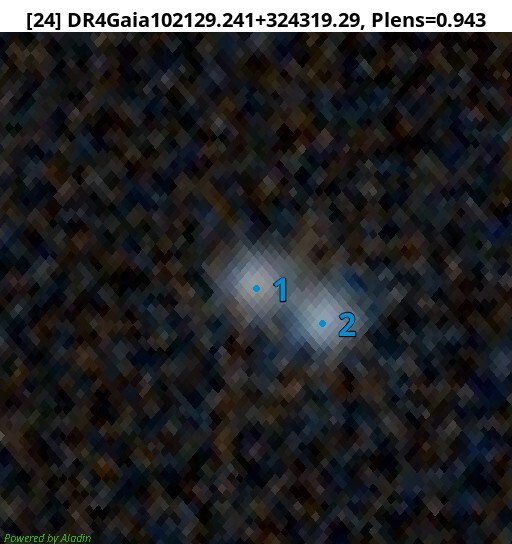}
% [25] DR4Gaia225816.560-482949.68 (pairId=6515371757745259969_6515371757745259971, Plens=0.942)
\includegraphics[width=0.175\textwidth]{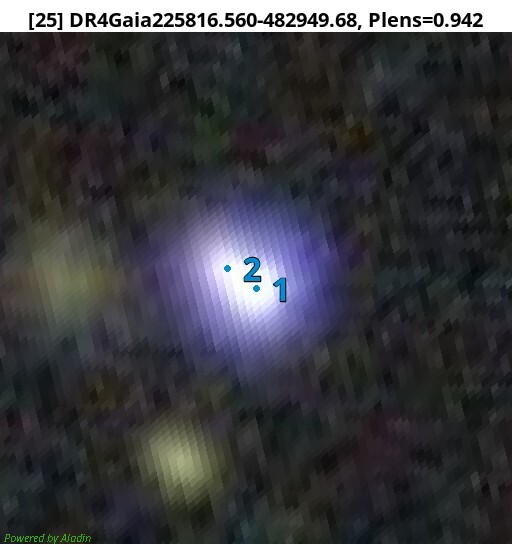}\\
% [26] DR4Gaia002702.719+023213.23 (pairId=2547695057193424577_2547695057193424579, Plens=0.942)
\includegraphics[width=0.175\textwidth]{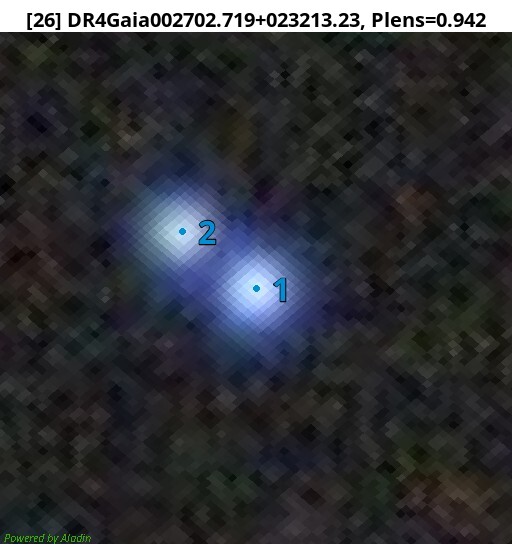}
% [27] DR4Gaia132800.174-074811.12 (pairId=3630414844605628353_3630414844605628355, Plens=0.940)
\includegraphics[width=0.175\textwidth]{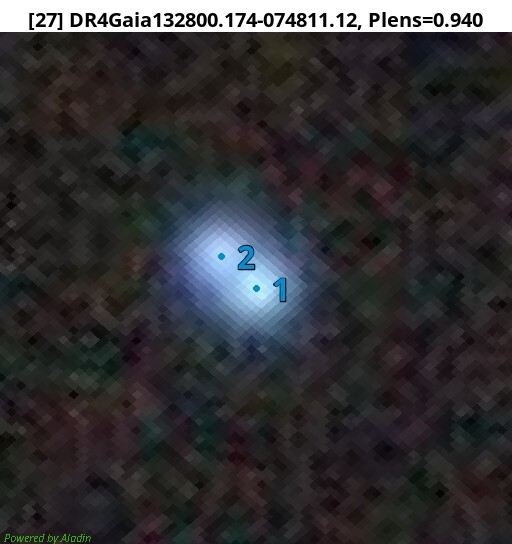}
% [28] DR4Gaia063425.420+470204.84 (pairId=967218972838939073_967218972838939075, Plens=0.939)
\includegraphics[width=0.175\textwidth]{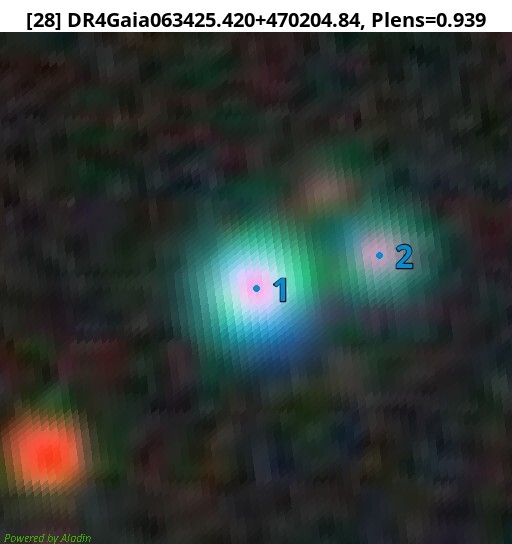}
% [29] DR4Gaia044652.373-310216.62 (pairId=4877987734675448001_4877987734675448003, Plens=0.937)
\includegraphics[width=0.175\textwidth]{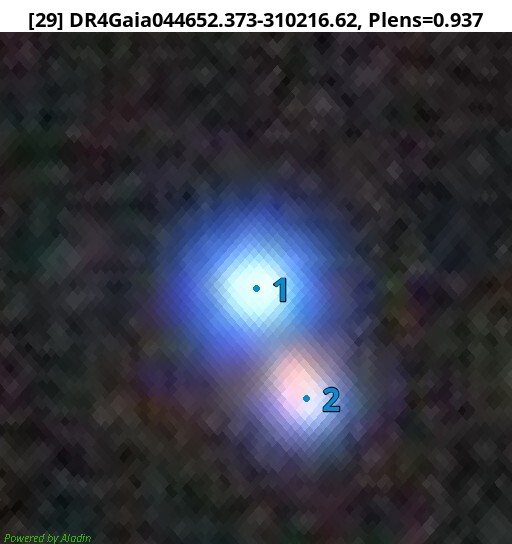}
% [30] DR4Gaia013115.385+251104.62 (pairId=295028690906362561_295028690906362563, Plens=0.936)
\includegraphics[width=0.175\textwidth]{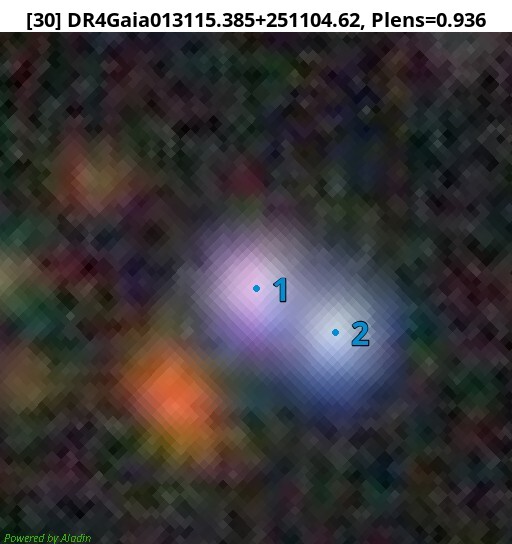}
\caption{Finding charts of the \red{63} candidates provided in Table \ref{tbl:candidates}. Images of candidates 1, 14 and 60 come from the KMTNet Synoptic Survey of Southern Sky \citep[KS4]{2026JKAS...59..179C}; images of candidates 5, 6, 8, 16, 24, 39, 44, 47, 48, 51, 62, and 63 comes from the Pan-STARRS1 survey \citep{panstarrs}; images of other candidates comes from the Dark Energy Survey image \citep{2019AJ....157..168D}. Blue dots correspond to the GravLens components, labelled according to their \linktoEGparam{grav_lens_component}{component_id}. Cutout size is $15 \arcsec \times 15 \arcsec$ where north is up.}
\label{fig:candidates}
\end{figure*}
\clearpage
\addtocounter{figure}{-1}
\begin{figure*}
\centering
% [31] DR4Gaia224204.373+055828.68 (pairId=2706332736583329473_2706332736583329475, Plens=0.933)
\includegraphics[width=0.175\textwidth]{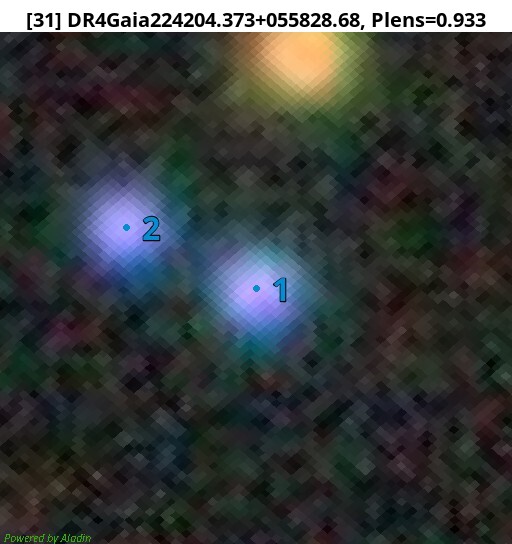}
% [32] DR4Gaia121504.295-200556.84 (pairId=3517965690194096833_3517965690194096835, Plens=0.933)
\includegraphics[width=0.175\textwidth]{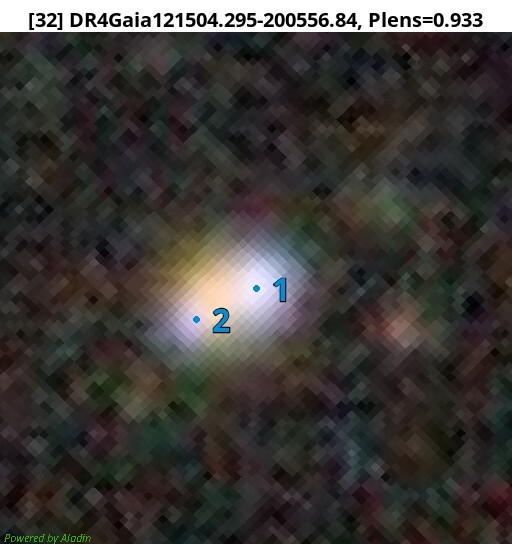}
% [33] DR4Gaia120450.543+442835.82 (pairId=1539393725738984129_1539393725738984131, Plens=0.928)
\includegraphics[width=0.175\textwidth]{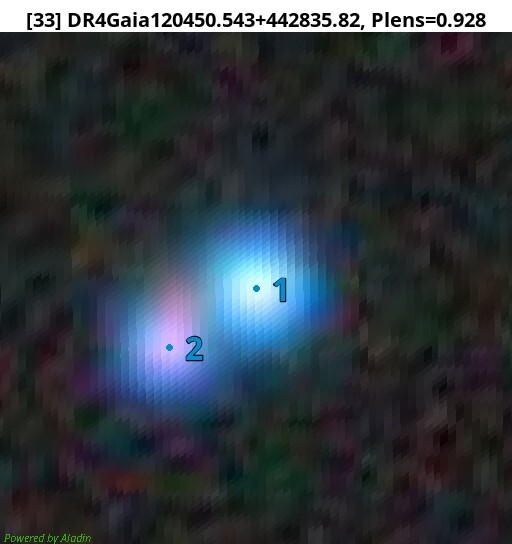}
% [34] DR4Gaia215150.000+264324.71 (pairId=1799814188648495425_1799814188648495427, Plens=0.924)
\includegraphics[width=0.175\textwidth]{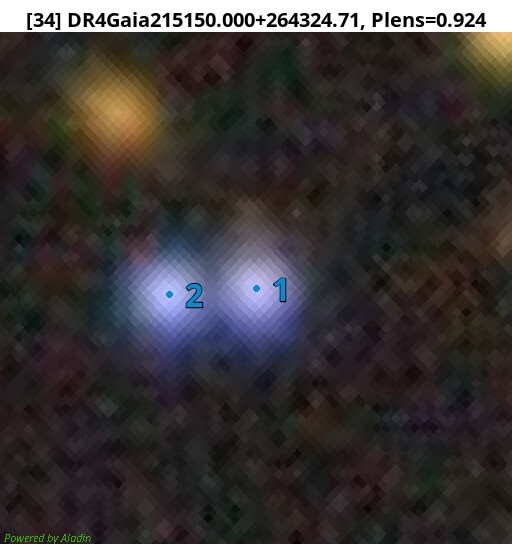}
% [35] DR4Gaia155637.871+792537.98 (pairId=1708764390961011905_1708764390961011907, Plens=0.918)
\includegraphics[width=0.175\textwidth]{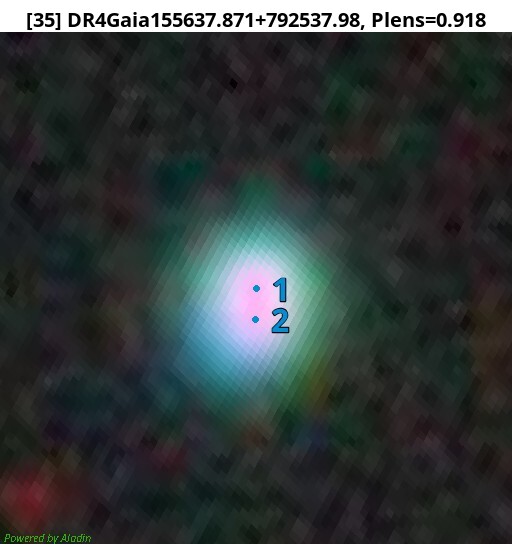}\\
% [36] DR4Gaia161213.975-875233.39 (pairId=5765260018763869761_5765260018763869763, Plens=0.914)
\includegraphics[width=0.175\textwidth]{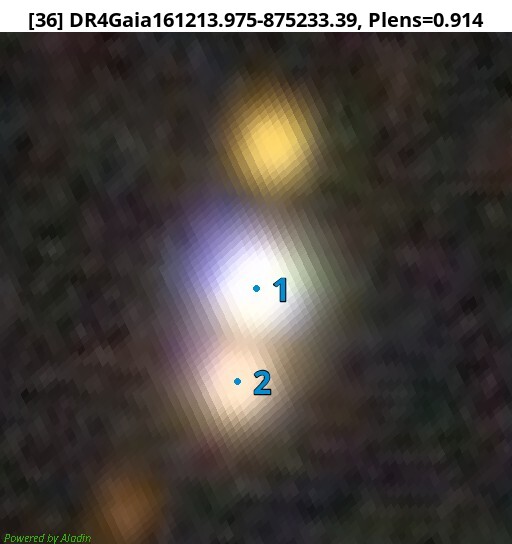}
% [37] DR4Gaia003227.054-452317.90 (pairId=4980009945443865665_4980009945443865667, Plens=0.913)
\includegraphics[width=0.175\textwidth]{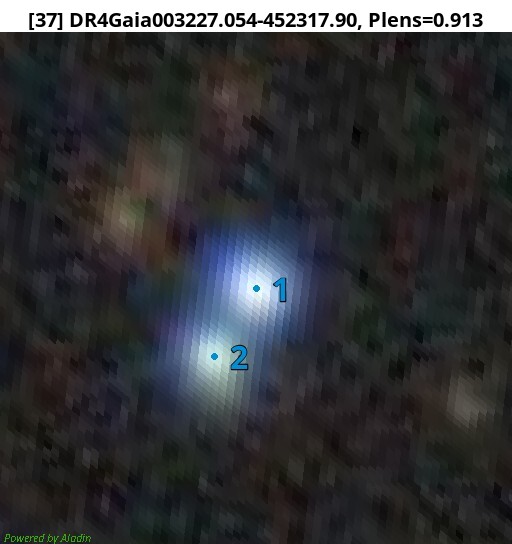}
% [38] DR4Gaia142009.736-283751.52 (pairId=6269198908243532481_6269198908243532483, Plens=0.905)
\includegraphics[width=0.175\textwidth]{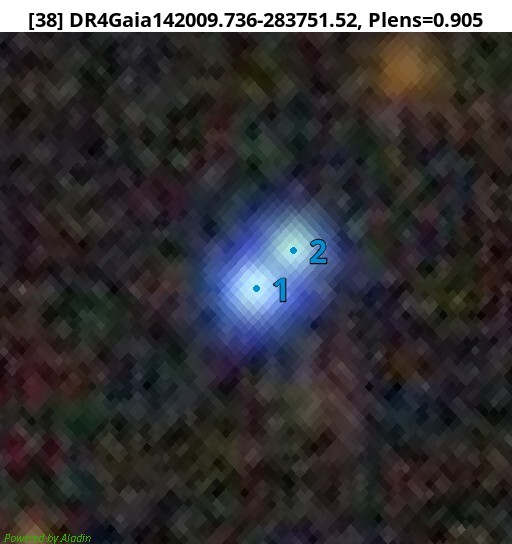}
% [39] DR4Gaia180651.388+091802.68 (pairId=4482325039448257857_4482325039448257859, Plens=0.903)
\includegraphics[width=0.175\textwidth]{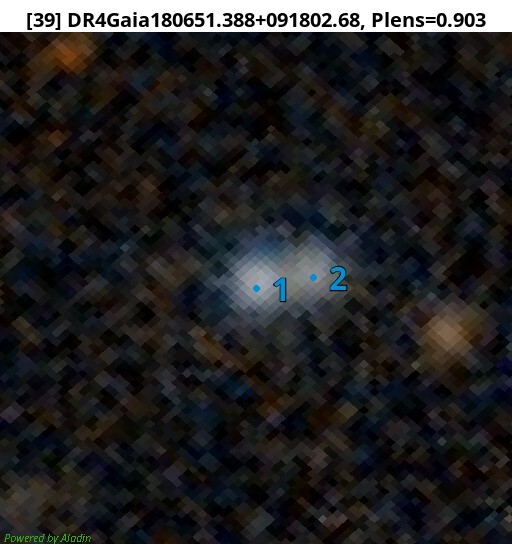}
% [40] DR4Gaia012953.090-260553.41 (pairId=5036850362977062593_5036850362977062595, Plens=0.900)
\includegraphics[width=0.175\textwidth]{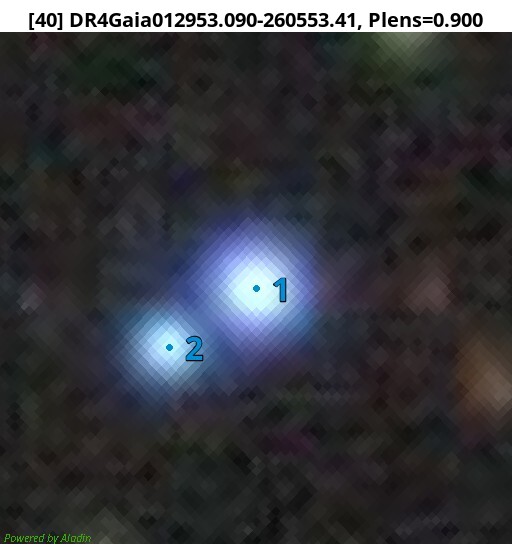}\\
% [41] DR4Gaia063657.141-463821.69 (pairId=5552375120011463105_5552375120011463107, Plens=0.898)
\includegraphics[width=0.175\textwidth]{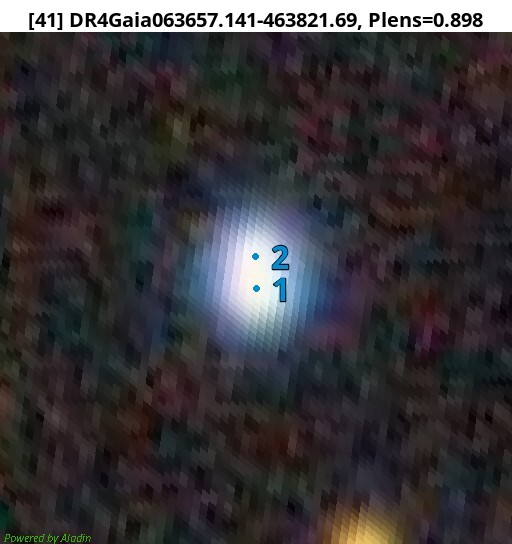}
% [42] DR4Gaia012237.704-134422.55 (pairId=2455548531017809985_2455548531017809987, Plens=0.896)
\includegraphics[width=0.175\textwidth]{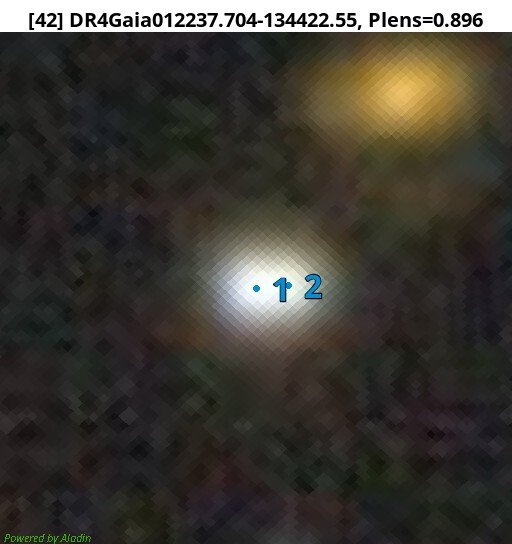}
% [43] DR4Gaia154437.994-171010.84 (pairId=6260562102676802241_6260562102676802243, Plens=0.893)
\includegraphics[width=0.175\textwidth]{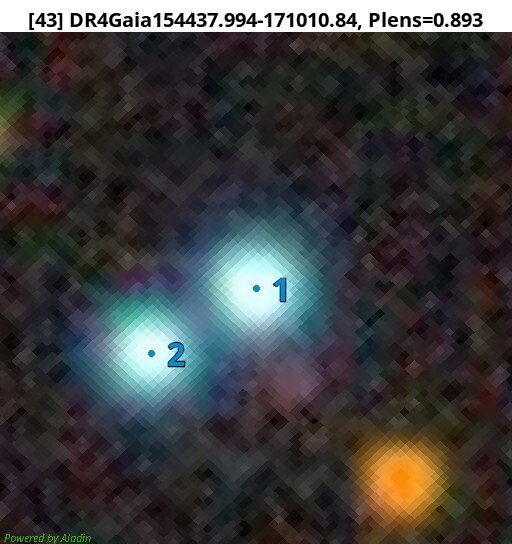}
% [44] DR4Gaia211541.261-185659.85 (pairId=6833020362068109889_6833020362068109891, Plens=0.885)
\includegraphics[width=0.175\textwidth]{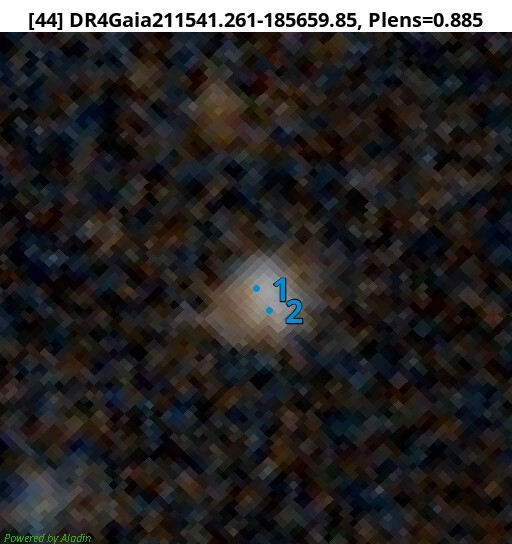}
% [45] DR4Gaia024913.516-373035.25 (pairId=5048655716244788673_5048655716244788675, Plens=0.885)
\includegraphics[width=0.175\textwidth]{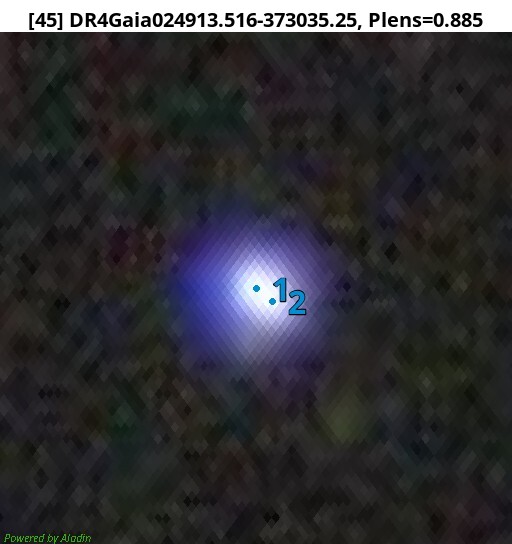}\\
% [46] DR4Gaia022252.915-130126.57 (pairId=5147456903403965889_5147456903403965891, Plens=0.878)
\includegraphics[width=0.175\textwidth]{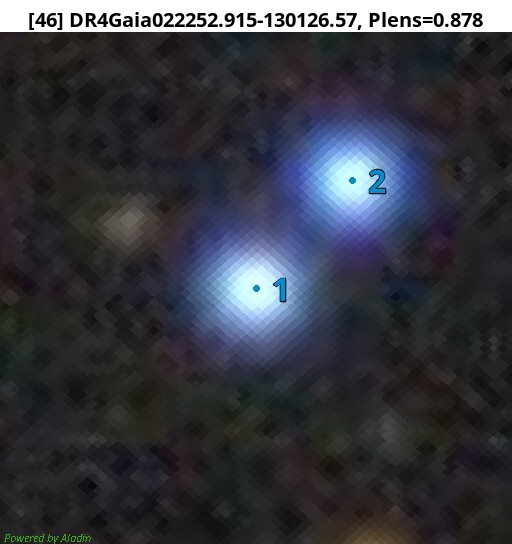}
% [47] DR4Gaia034704.535-215433.27 (pairId=5087747928752251841_5087747928752251845, Plens=0.877)
\includegraphics[width=0.175\textwidth]{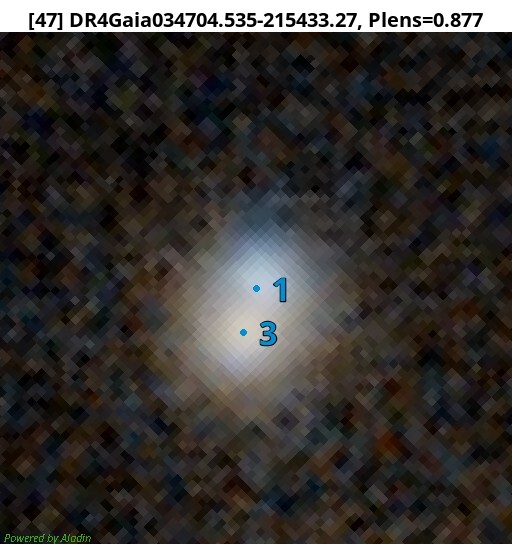}
% [48] DR4Gaia080800.816-041637.08 (pairId=3068013921149506497_3068013921149506499, Plens=0.867)
\includegraphics[width=0.175\textwidth]{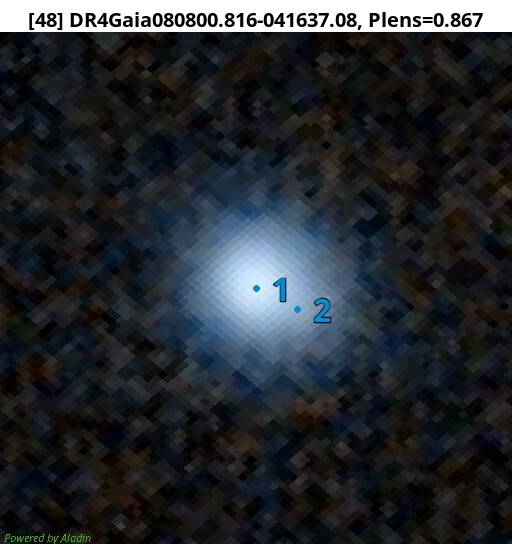}
% [49] DR4Gaia202250.254-831534.29 (pairId=6346665270562787265_6346665270562787267, Plens=0.866)
\includegraphics[width=0.175\textwidth]{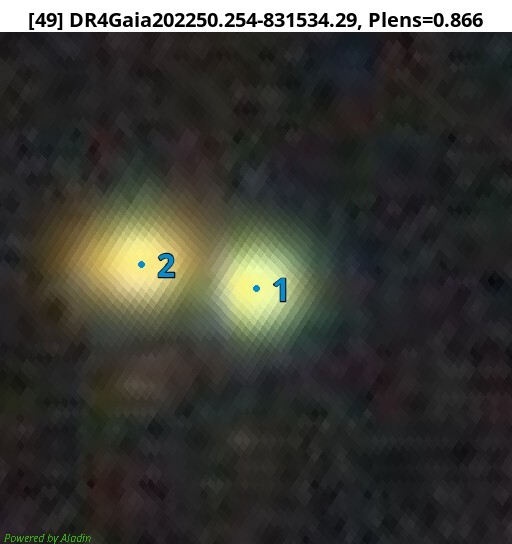}
% [50] DR4Gaia023908.858-472017.84 (pairId=4752937567125418817_4752937567125418819, Plens=0.853)
\includegraphics[width=0.175\textwidth]{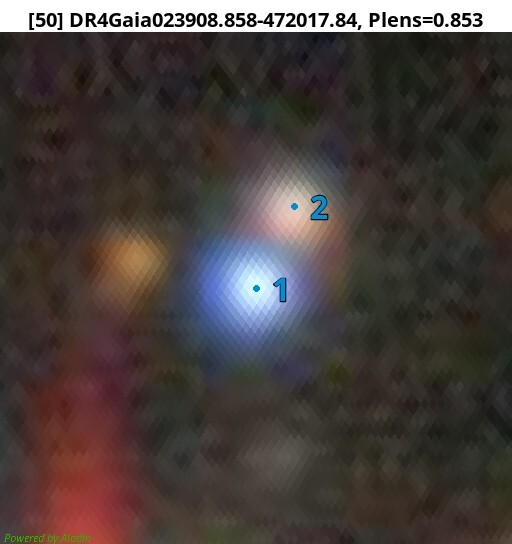}\\
% [51] DR4Gaia081123.243-182742.79 (pairId=5719878427947049793_5719878427947049795, Plens=0.850)
\includegraphics[width=0.175\textwidth]{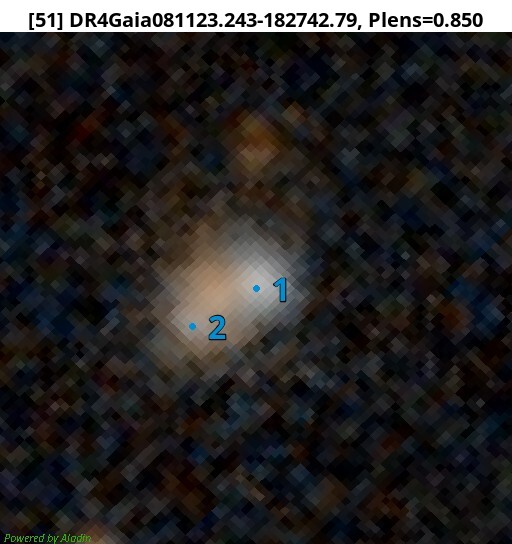}
% [52] DR4Gaia085253.902-014850.25 (pairId=5763982828632691777_5763982828632691779, Plens=0.847)
\includegraphics[width=0.175\textwidth]{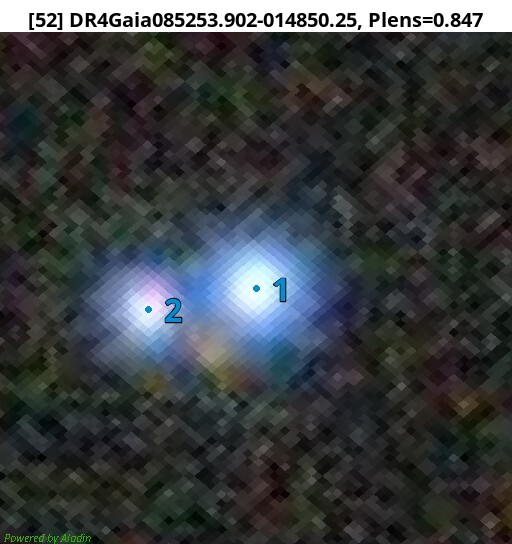}
% [53] DR4Gaia200306.569-481402.76 (pairId=6670623486783036993_6670623486783036995, Plens=0.838)
\includegraphics[width=0.175\textwidth]{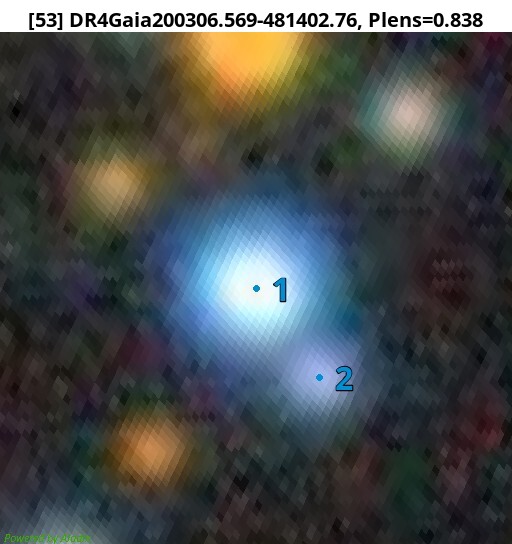}
% [54] DR4Gaia014137.248-220450.87 (pairId=5135603343422713409_5135603343422713411, Plens=0.806)
\includegraphics[width=0.175\textwidth]{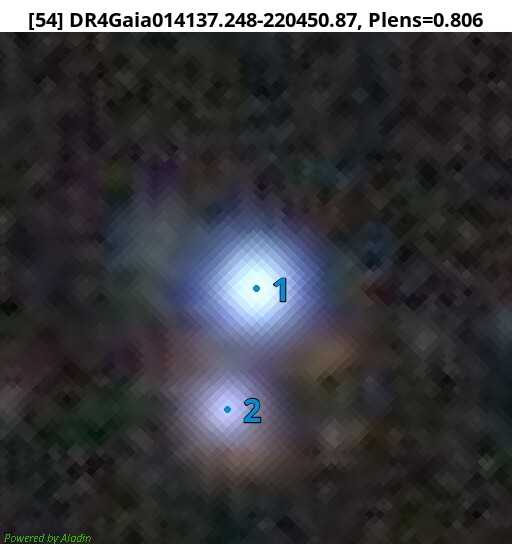}
% [55] DR4Gaia033001.368-441337.41 (pairId=4846916158845877953_4846916158845877955, Plens=0.806)
\includegraphics[width=0.175\textwidth]{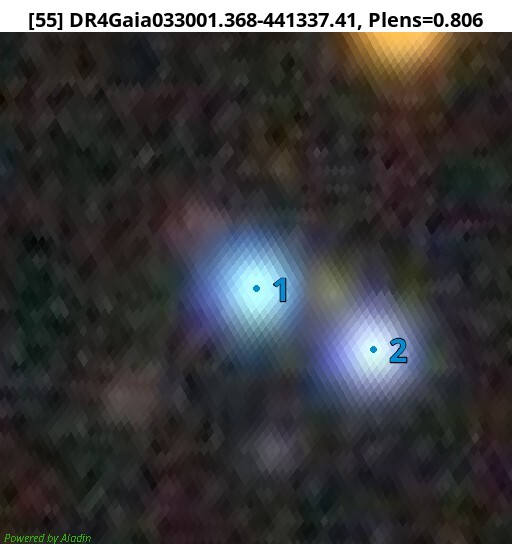}\\
% [56] DR4Gaia142758.736-012136.24 (pairId=3652633084090085057_3652633084090085059, Plens=0.745)
\includegraphics[width=0.175\textwidth]{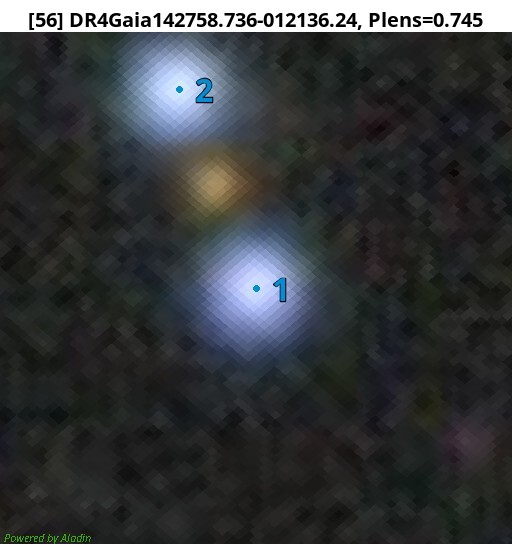}
% [57] DR4Gaia005521.305-371648.81 (pairId=5001574044228370241_5001574044228370243, Plens=0.646)
\includegraphics[width=0.175\textwidth]{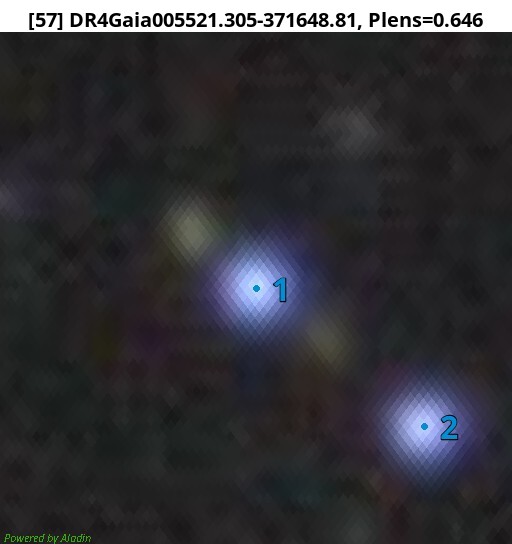}
% [58] DR4Gaia012402.108-633443.74 (pairId=4712205265519507521_4712205265519507523, Plens=-1.000)
\includegraphics[width=0.175\textwidth]{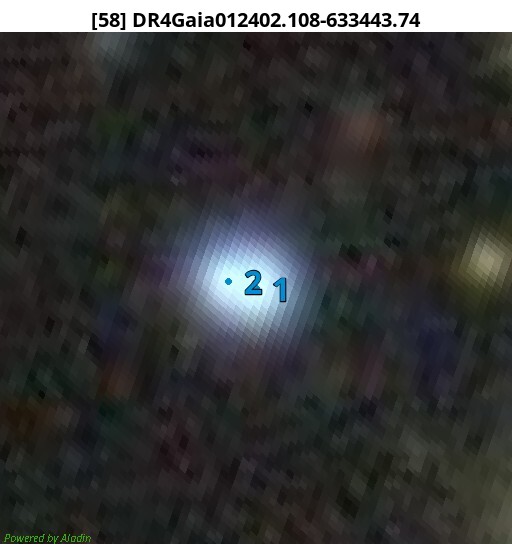}
% [59] DR4Gaia014635.197-651047.62 (pairId=4698925329721004353_4698925329721004355, Plens=-1.000)
\includegraphics[width=0.175\textwidth]{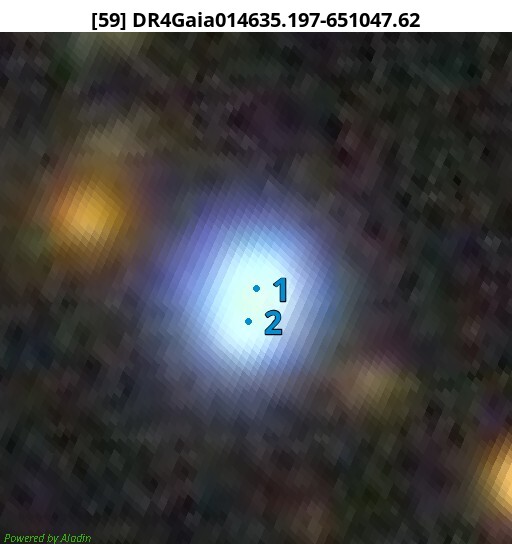}
% [60] DR4Gaia072841.304-524400.22 (pairId=5492506814959449667_5492506814959449669, Plens=-1.000)
\includegraphics[width=0.175\textwidth]{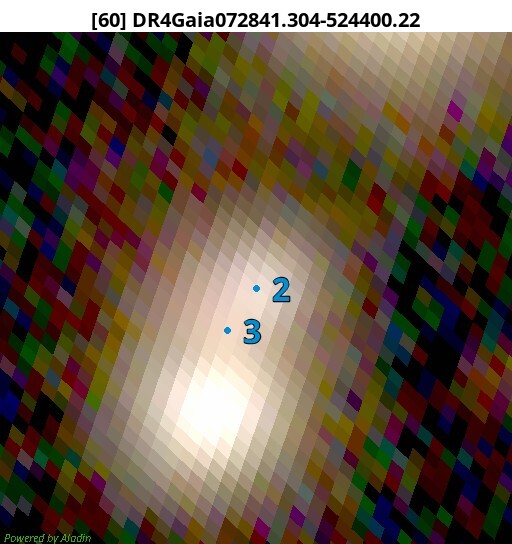}\\
% [61] DR4Gaia145016.504-355140.88 (pairId=6202375092635805763_6202375092635805765, Plens=-1.000)
\includegraphics[width=0.175\textwidth]{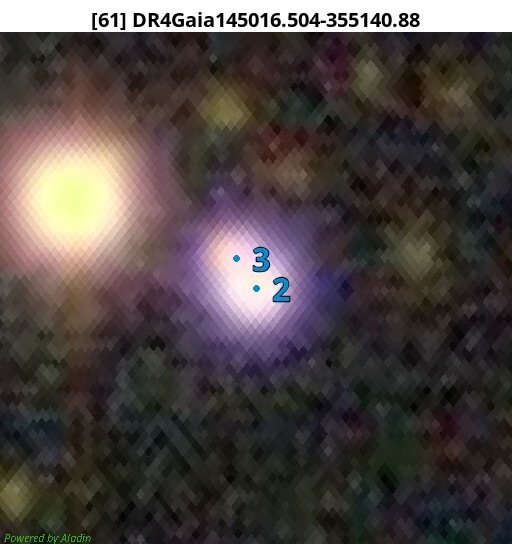}
% [62] DR4Gaia152919.757-034857.09 (pairId=4402058736409076161_4402058736409076163, Plens=-1.000)
\includegraphics[width=0.175\textwidth]{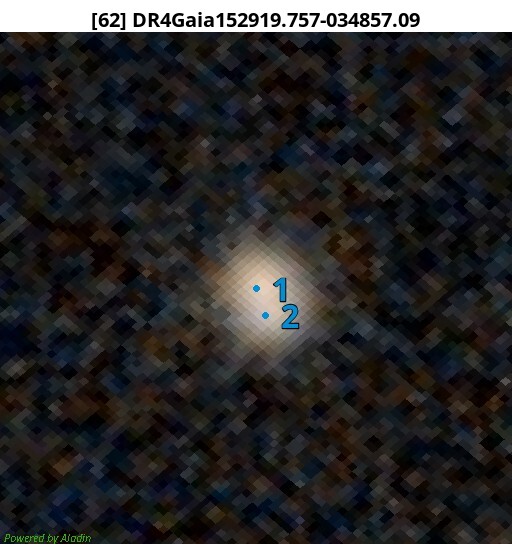}
% [63] DR4Gaia195817.133+525441.39 (pairId=2089495787010228929_2089495787010228931, Plens=-1.000)
\includegraphics[width=0.175\textwidth]{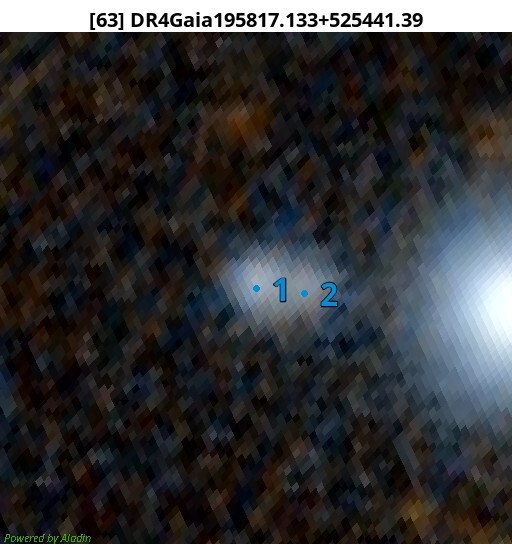}
\caption{Figure \ref{fig:candidates} (continued).}
\end{figure*}

%%%%%%%%%%%%%%%%%%%%%%%%%%%%%%%%%%%

\clearpage
\section{Time series of candidates}\label{series}

%%%%%%%%%%%%%%%%%%%%%%%%%%%%%%%%%%%
\begin{figure*}[h!]
\centering
% [1] DR4Gaia111658.873-442927.02 (pairId=5376611108207616577_5376611108207616579, Plens=0.992)
\includegraphics[width=0.45\textwidth]{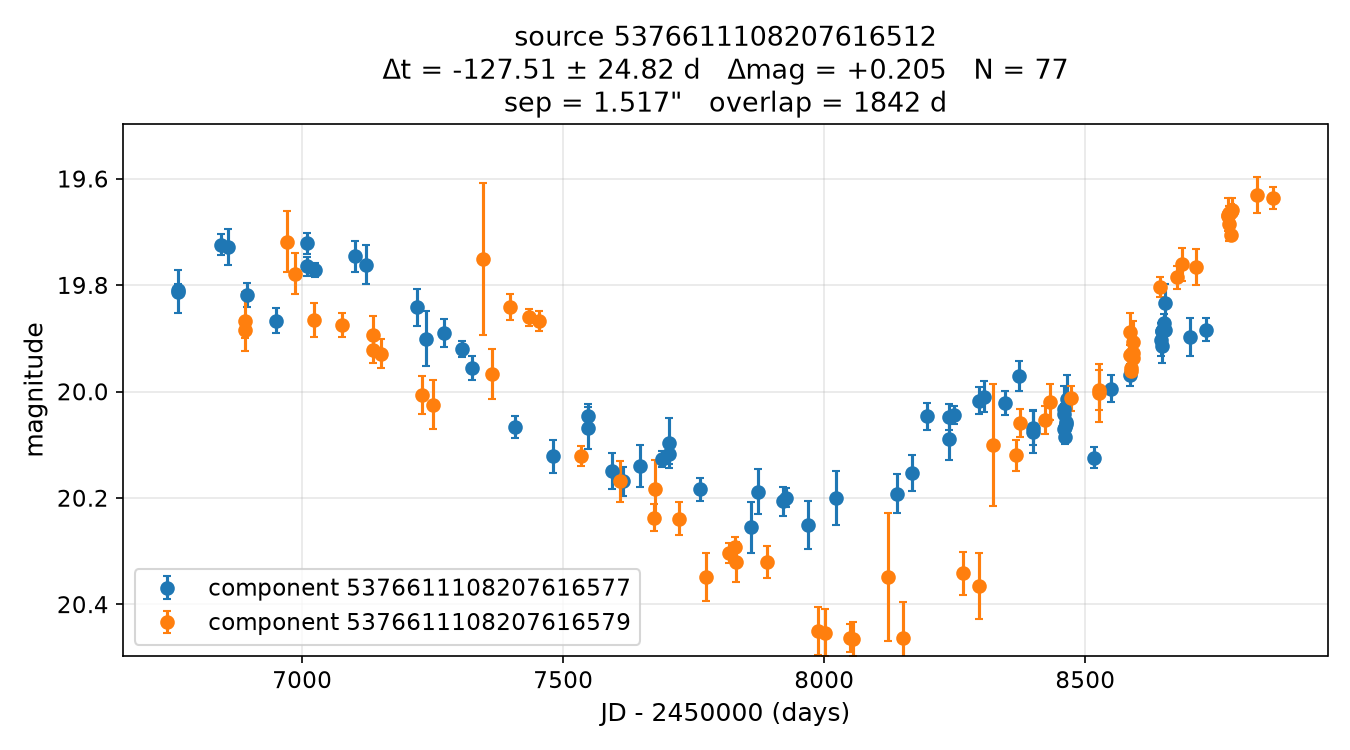}
% [3] DR4Gaia232313.513-484718.54 (pairId=6526248161127092801_6526248161127092803, Plens=0.984)
\includegraphics[width=0.45\textwidth]{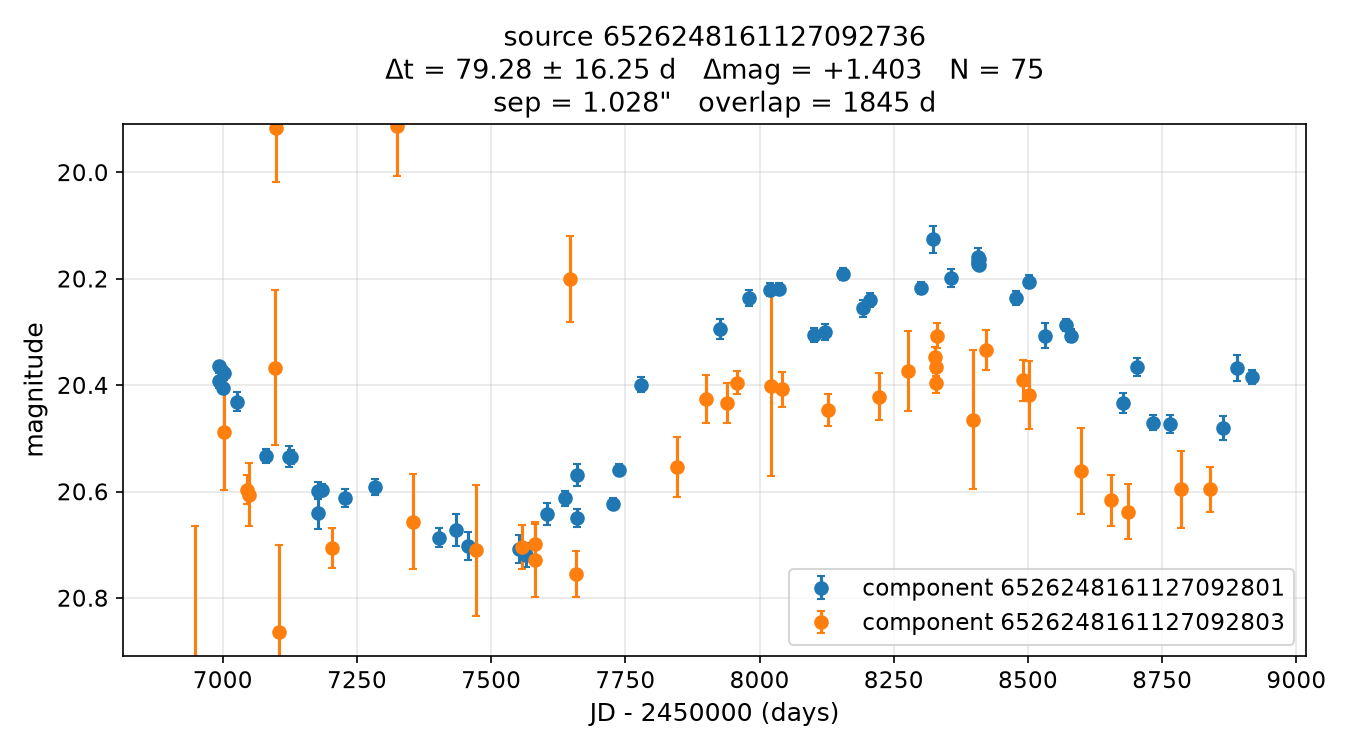}\\
% [4] DR4Gaia223335.198-051628.65 (pairId=2624569027556830145_2624569027556830147, Plens=0.980)
\includegraphics[width=0.45\textwidth]{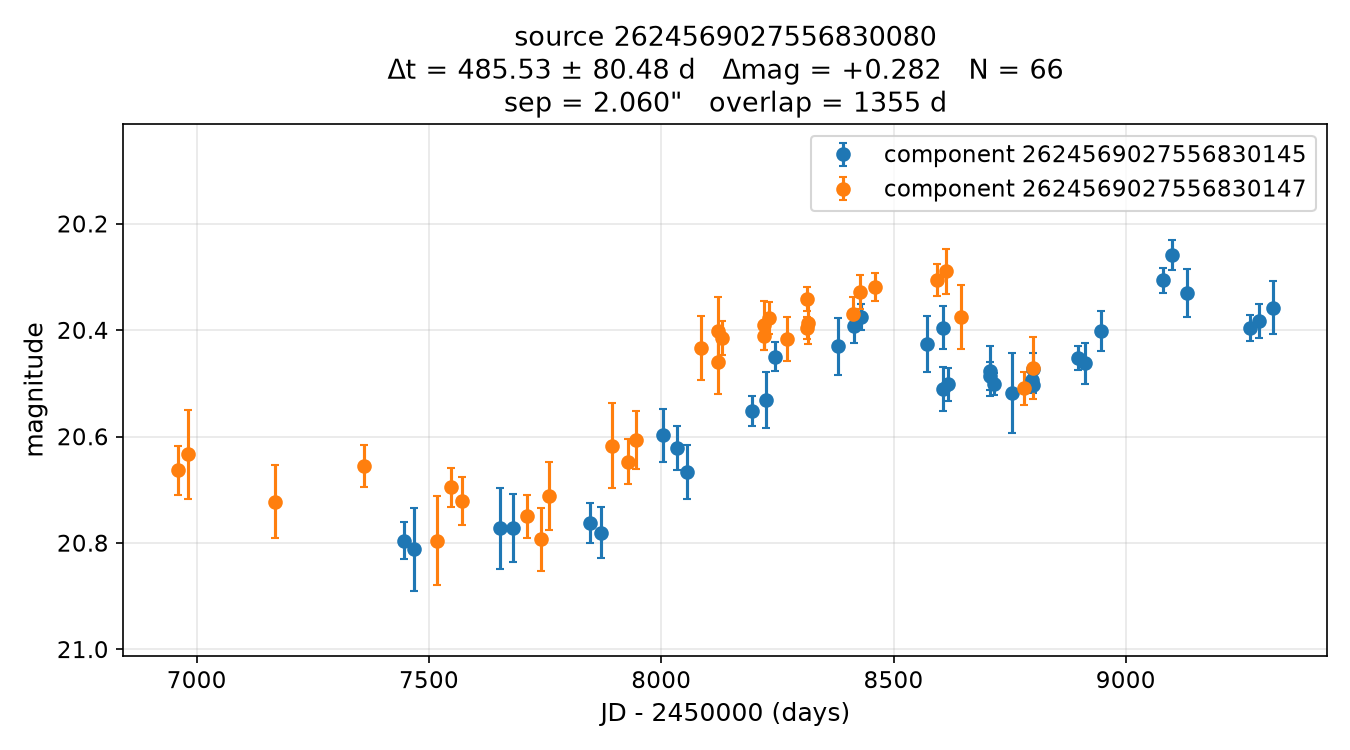}
% [5] DR4Gaia194143.191-285236.96 (pairId=6752707115039926721_6752707115039926723, Plens=0.980)
\includegraphics[width=0.45\textwidth]{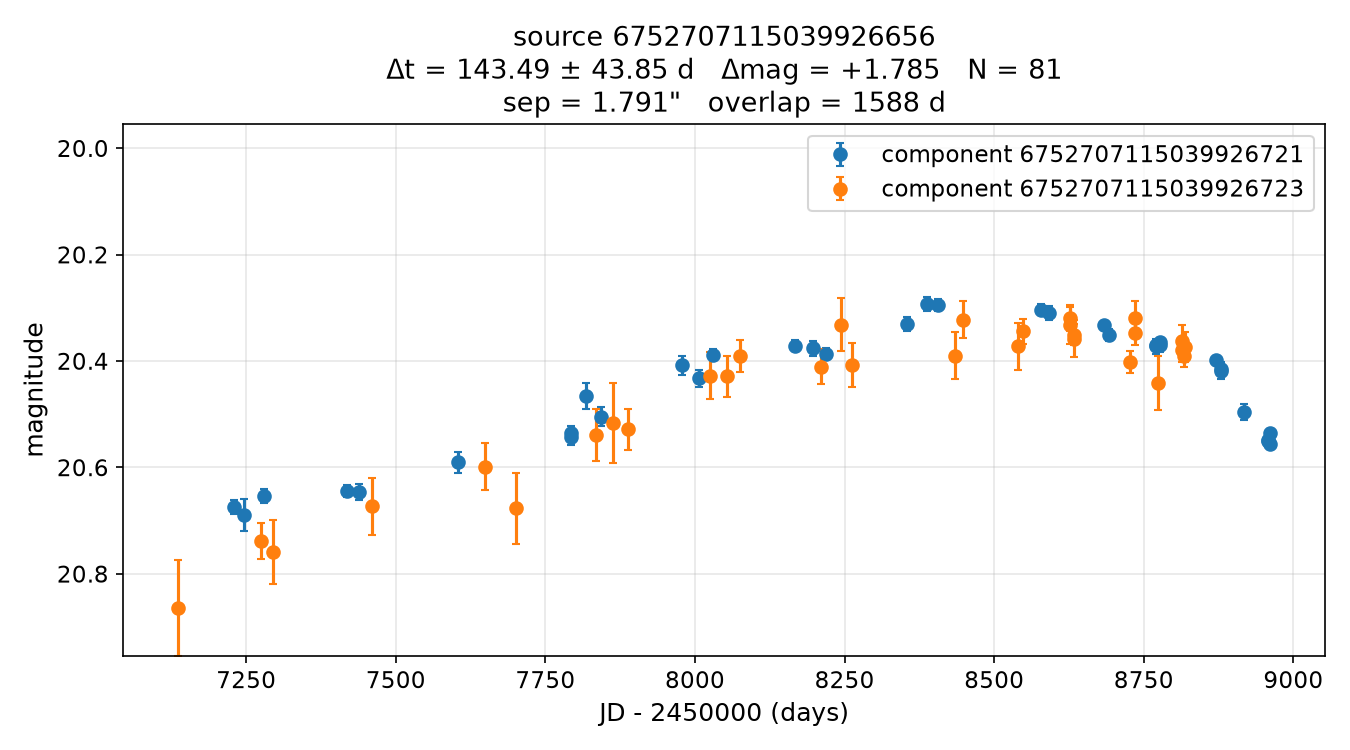}\\
% [6] DR4Gaia024442.335+404907.65 (pairId=336682971665440193_336682971665440195, Plens=0.972)
\includegraphics[width=0.45\textwidth]{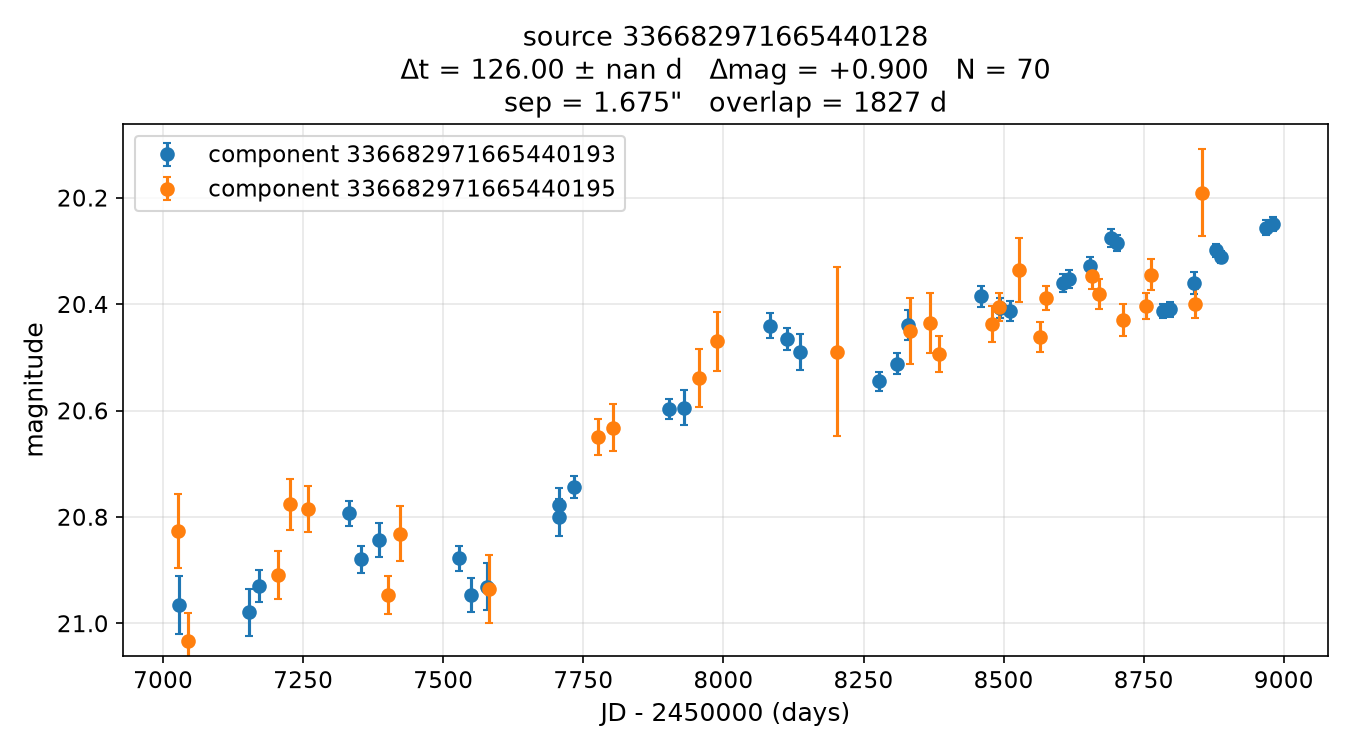}
% [7] DR4Gaia190935.888-692400.03 (pairId=6421230850621410625_6421230850621410627, Plens=0.971)
\includegraphics[width=0.45\textwidth]{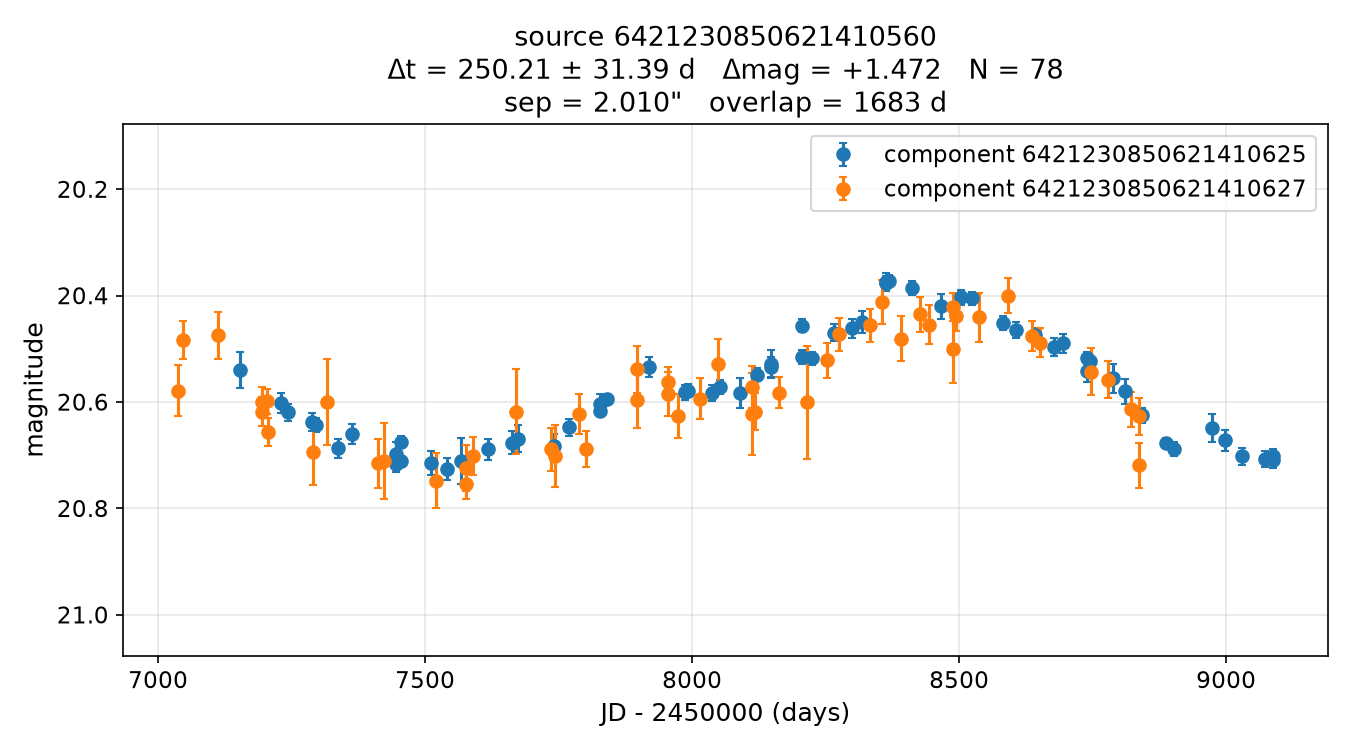}\\
% [8] DR4Gaia222050.302-161814.01 (pairId=2598627665607607617_2598627665607607619, Plens=0.970)
\includegraphics[width=0.45\textwidth]{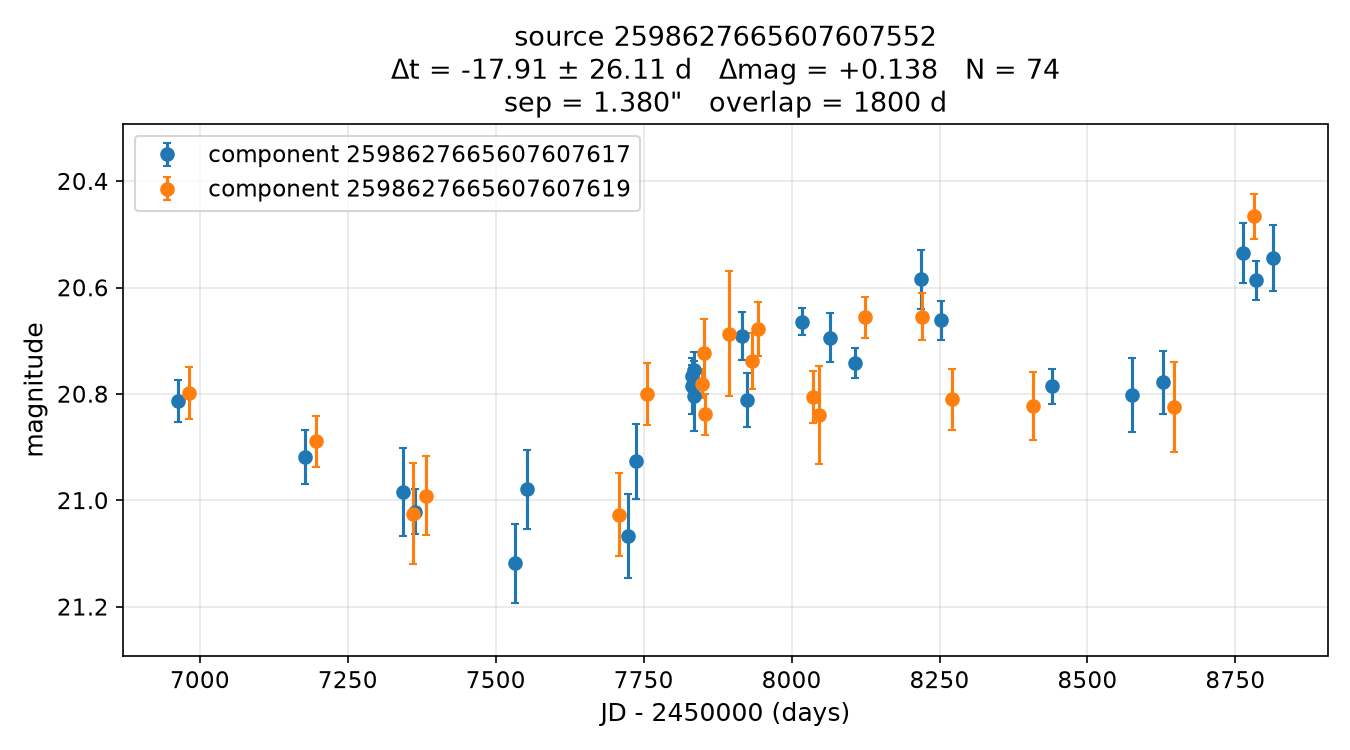}
% [9] DR4Gaia111646.774-212247.48 (pairId=3539315629025377857_3539315629025377859, Plens=0.966)
\includegraphics[width=0.45\textwidth]{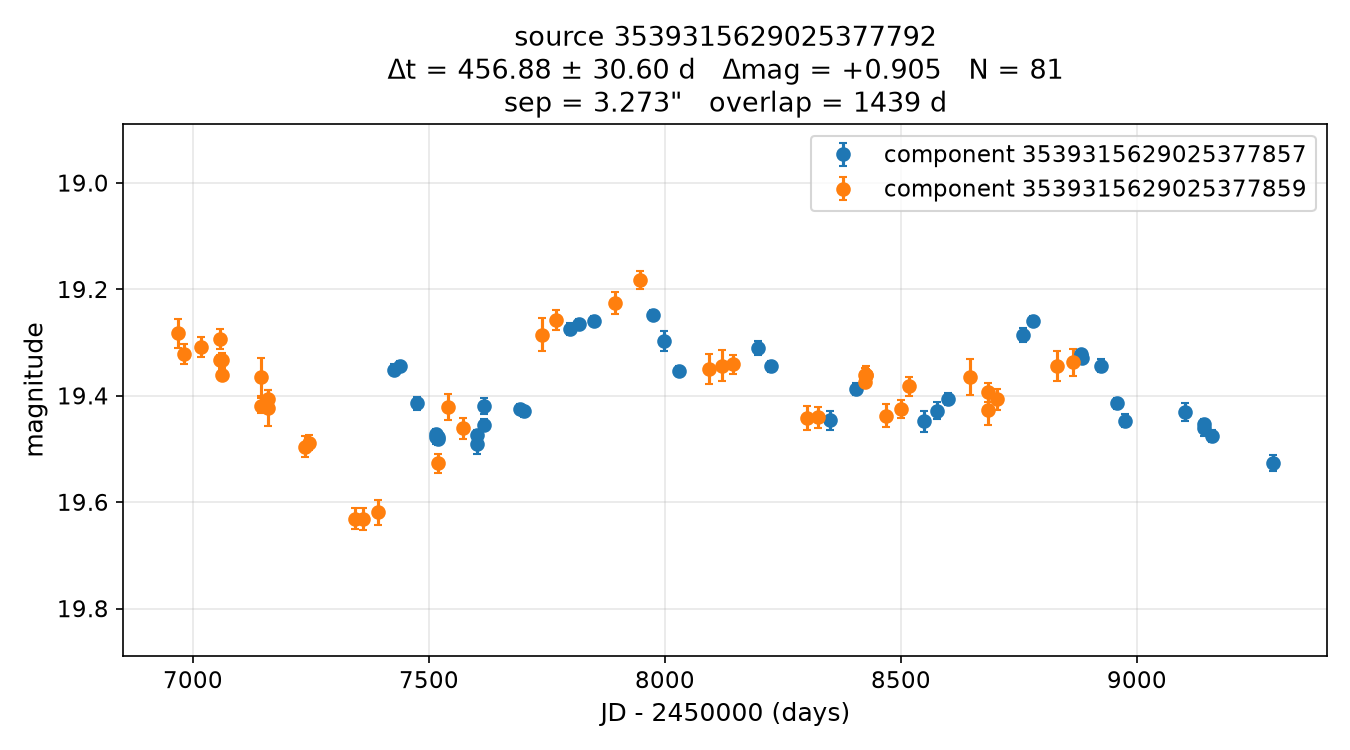}
\caption{Time series of \red{27} of the best candidates plotted in magnitude and shifted according to the recommended choice in Table \ref{tbl:candidates}. The source\_id of the target quasar is indicated at the top of the plots, and inside are mentioned the GravLens internal identifiers of the couples. In each panel, the first component (blue) has been shifted in both time and magnitude; the applied magnitude offset ($\Delta$mag) as well as the time shift ($\Delta$t) are indicated in the legend.}
\label{fig:delay_cand}
\end{figure*}
\clearpage
\addtocounter{figure}{-1}
\begin{figure*}
\centering
% [12] DR4Gaia103626.118-854449.27 (pairId=5190710591331427523_5190710591331427525, Plens=0.964)
\includegraphics[width=0.45\textwidth]{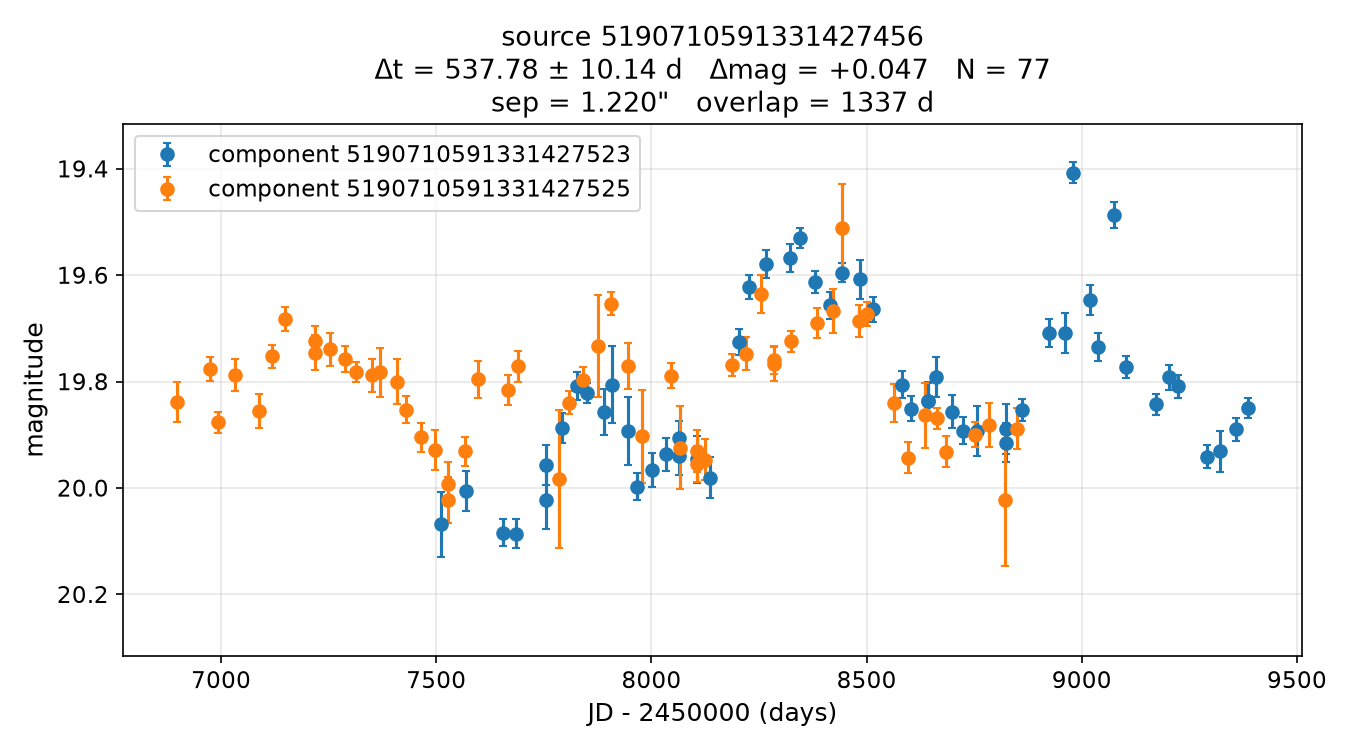}
% [14] DR4Gaia140236.434-802052.90 (pairId=5784961304331657537_5784961304331657541, Plens=0.963)
\includegraphics[width=0.45\textwidth]{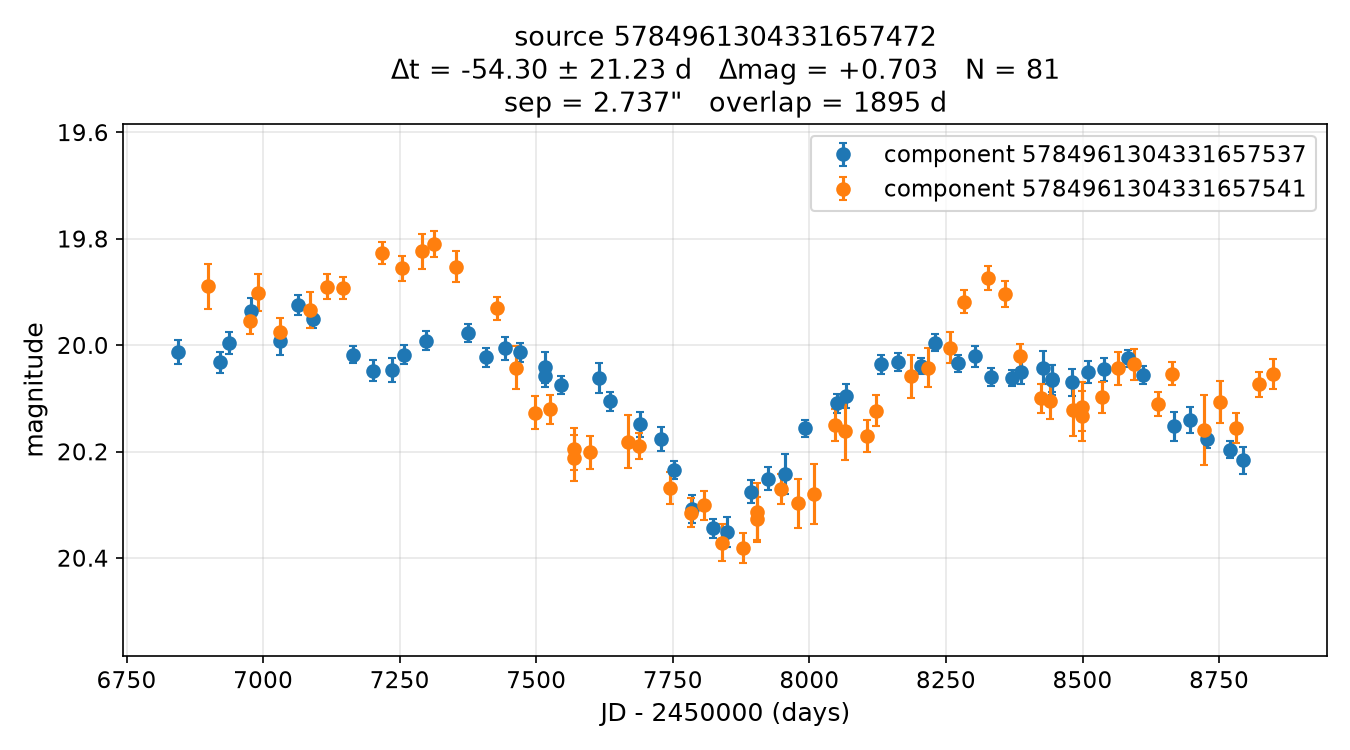}\\
% [15] DR4Gaia100229.447+444942.84 (pairId=809836081028573121_809836081028573123, Plens=0.960)
\includegraphics[width=0.45\textwidth]{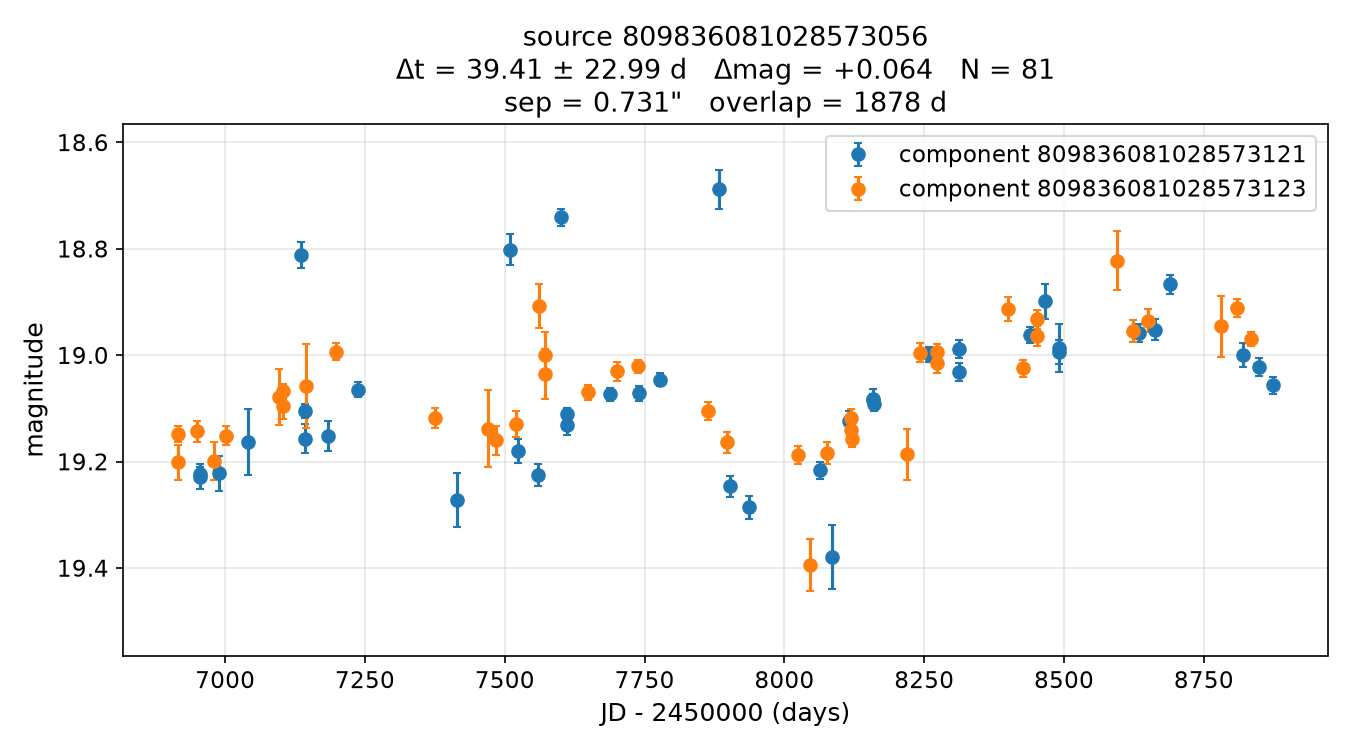}
% [16] DR4Gaia180627.208+212822.32 (pairId=4576280477009705409_4576280477009705411, Plens=0.953)
\includegraphics[width=0.45\textwidth]{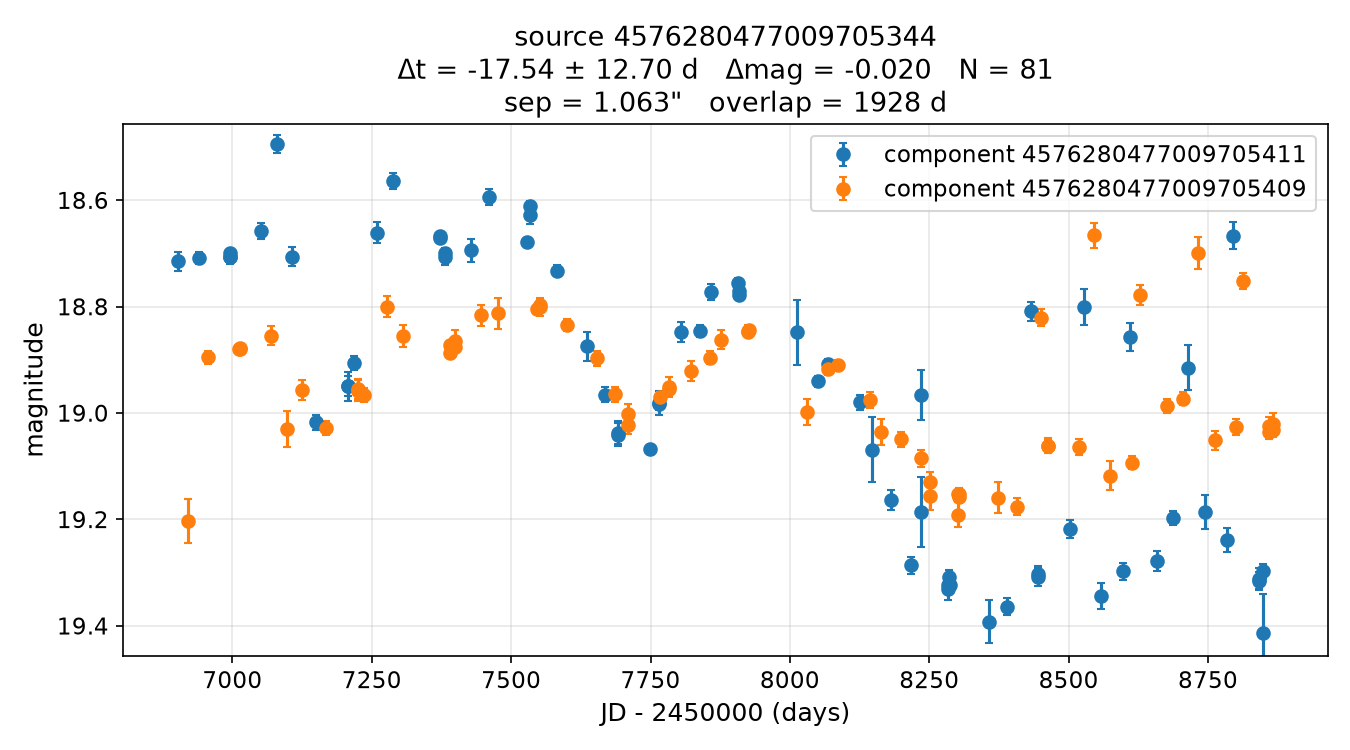}\\
% [19] DR4Gaia125454.869+084652.10 (pairId=3733978355927712705_3733978355927712707, Plens=0.950)
\includegraphics[width=0.45\textwidth]{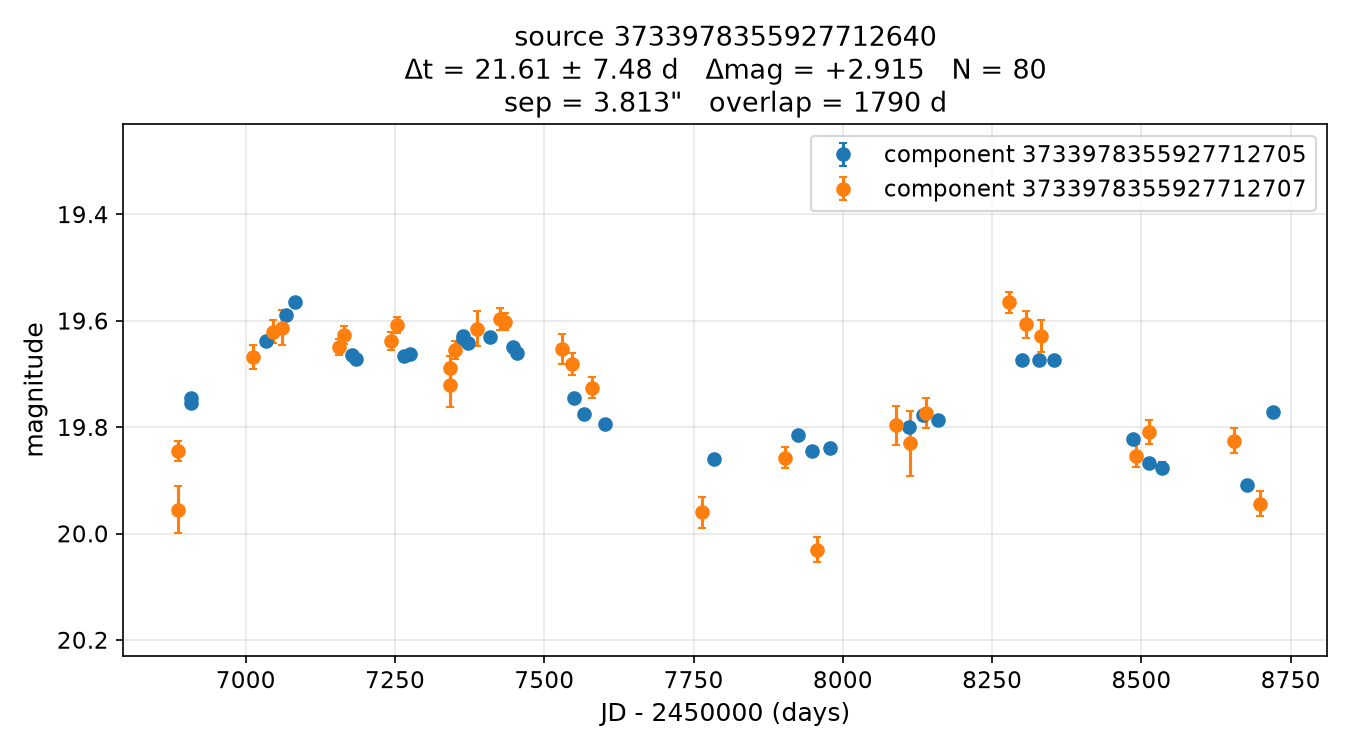}
% [20] DR4Gaia102546.242-221020.59 (pairId=5475468954572984769_5475468954572984771, Plens=0.949)
\includegraphics[width=0.45\textwidth]{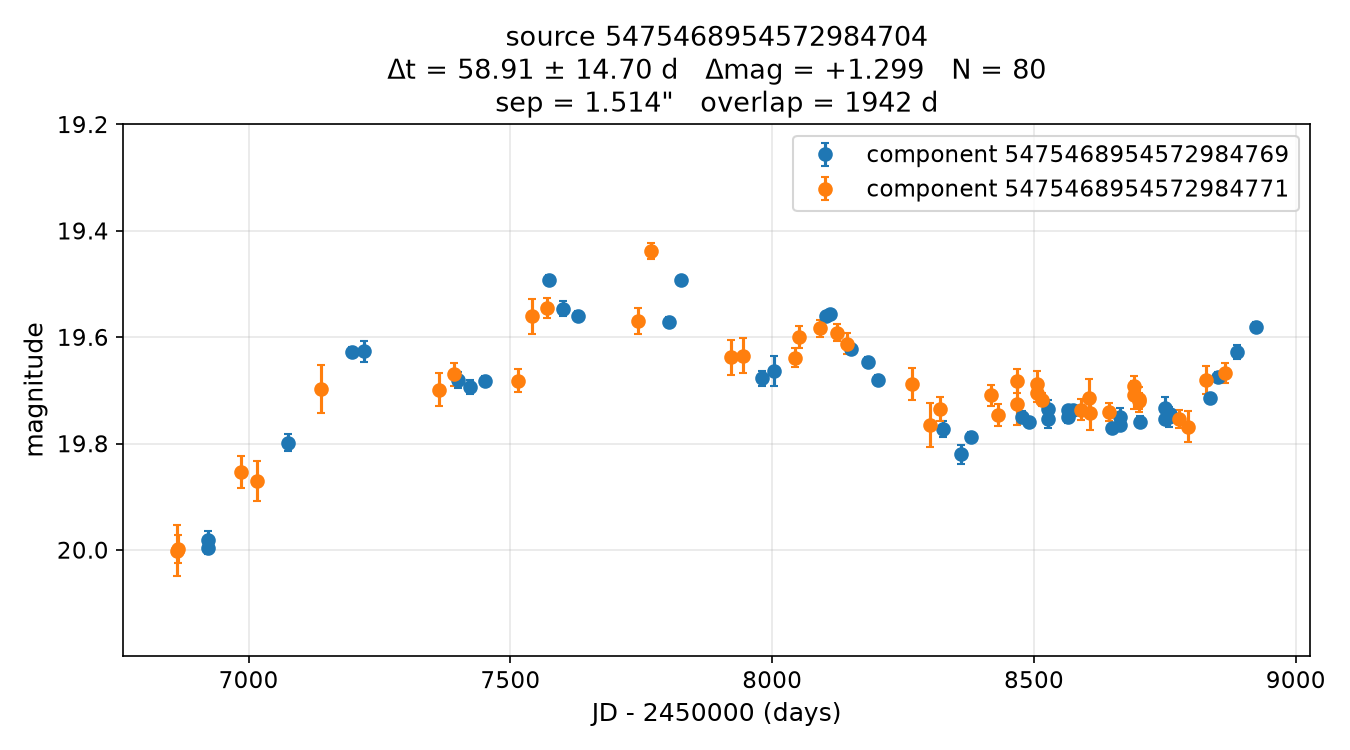}\\
% [27] DR4Gaia132800.174-074811.12 (pairId=3630414844605628353_3630414844605628355, Plens=0.940)
\includegraphics[width=0.45\textwidth]{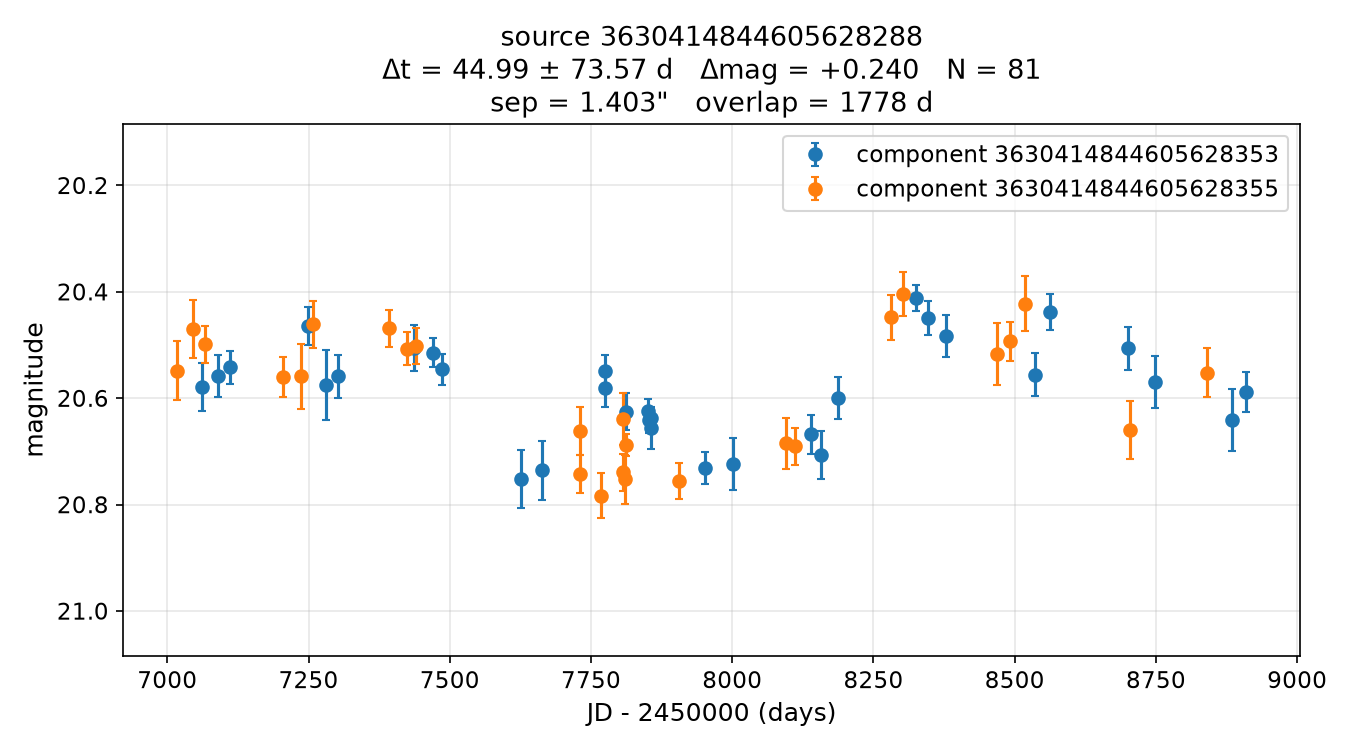}
% [29] DR4Gaia044652.373-310216.62 (pairId=4877987734675448001_4877987734675448003, Plens=0.937)
\includegraphics[width=0.45\textwidth]{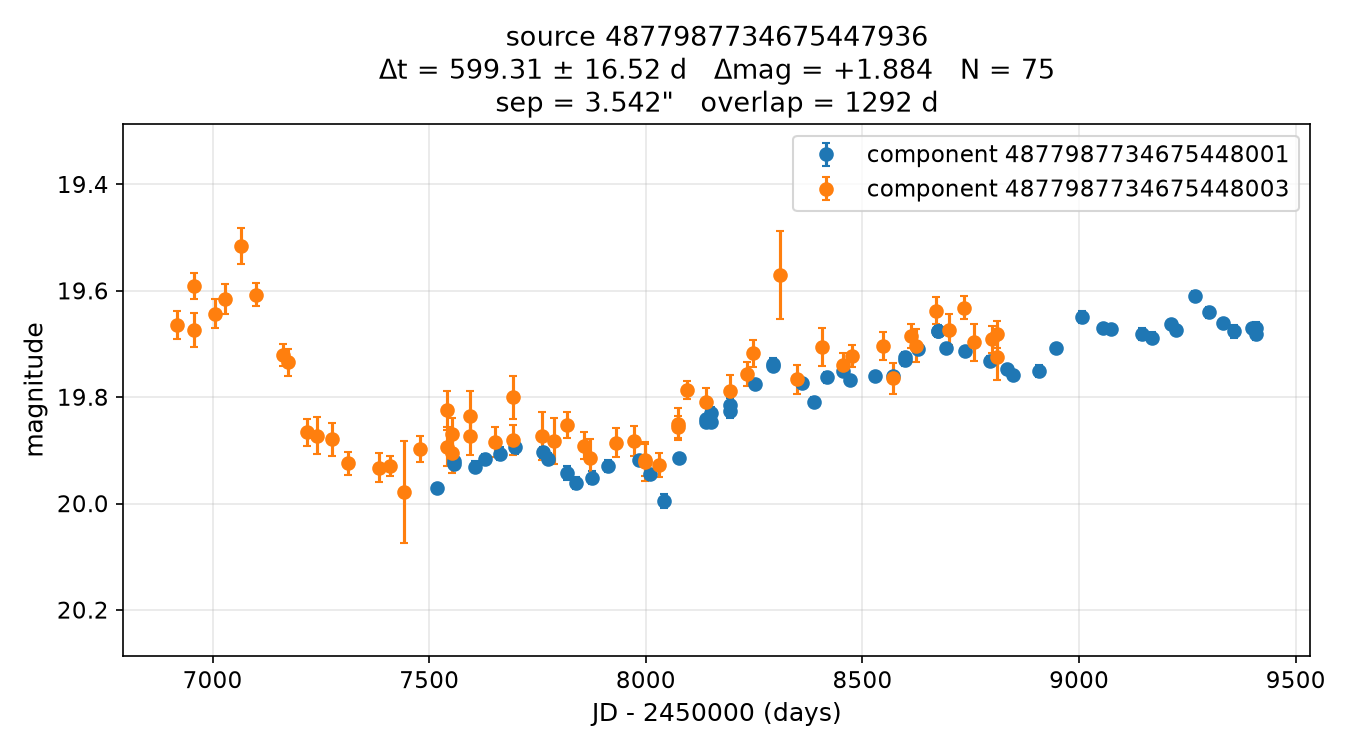}\\
% [35] DR4Gaia155637.871+792537.98 (pairId=1708764390961011905_1708764390961011907, Plens=0.918)
\includegraphics[width=0.45\textwidth]{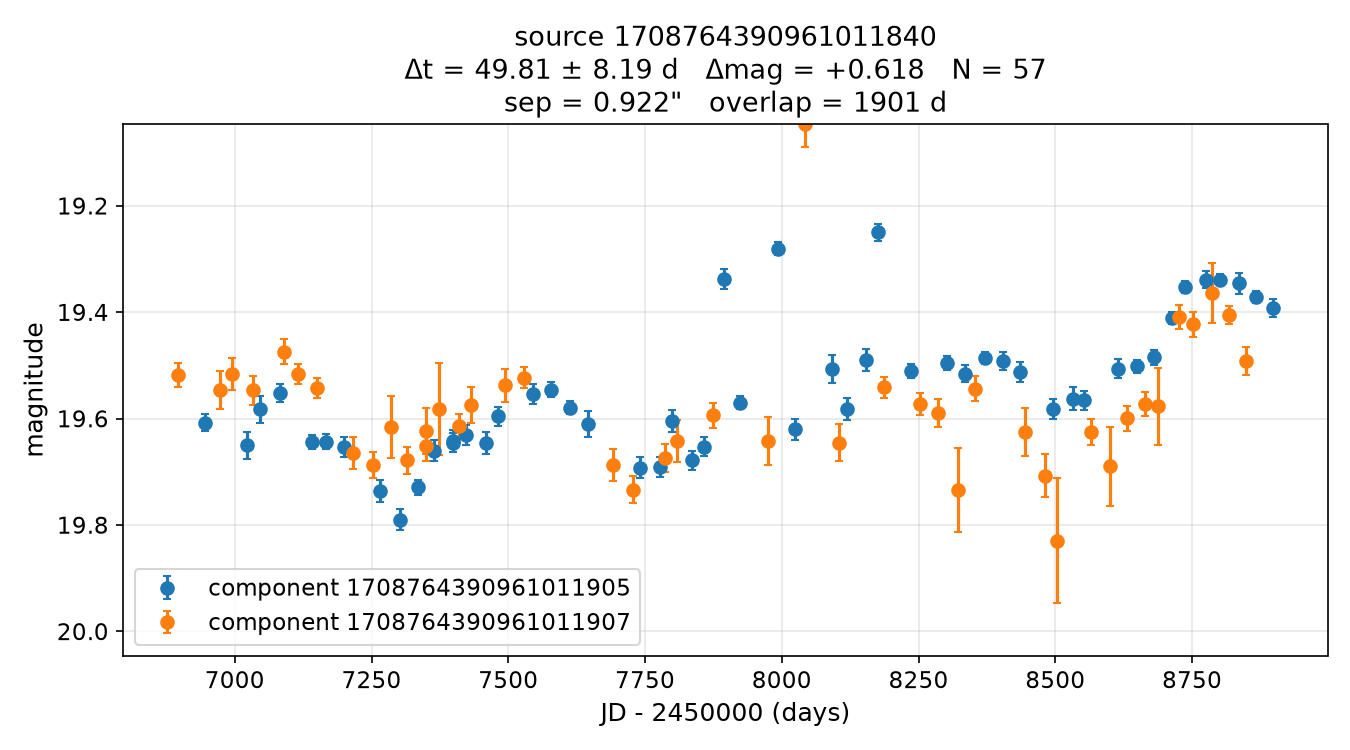}
% [36] DR4Gaia161213.975-875233.39 (pairId=5765260018763869761_5765260018763869763, Plens=0.914)
\includegraphics[width=0.45\textwidth]{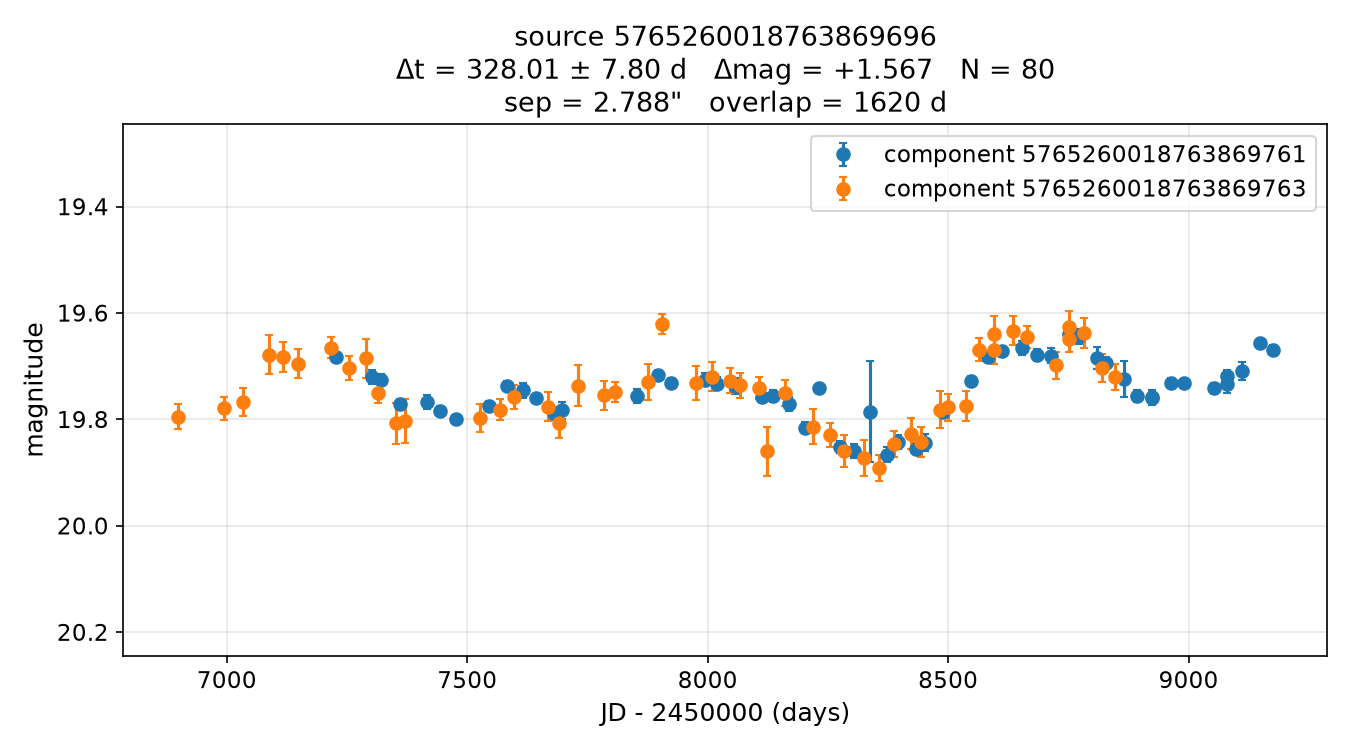}
\caption{Figure \ref{fig:delay_cand} (continued).}
\end{figure*}
\clearpage
\addtocounter{figure}{-1}
\begin{figure*}
\centering
% [41] DR4Gaia063657.141-463821.69 (pairId=5552375120011463105_5552375120011463107, Plens=0.898)
\includegraphics[width=0.45\textwidth]{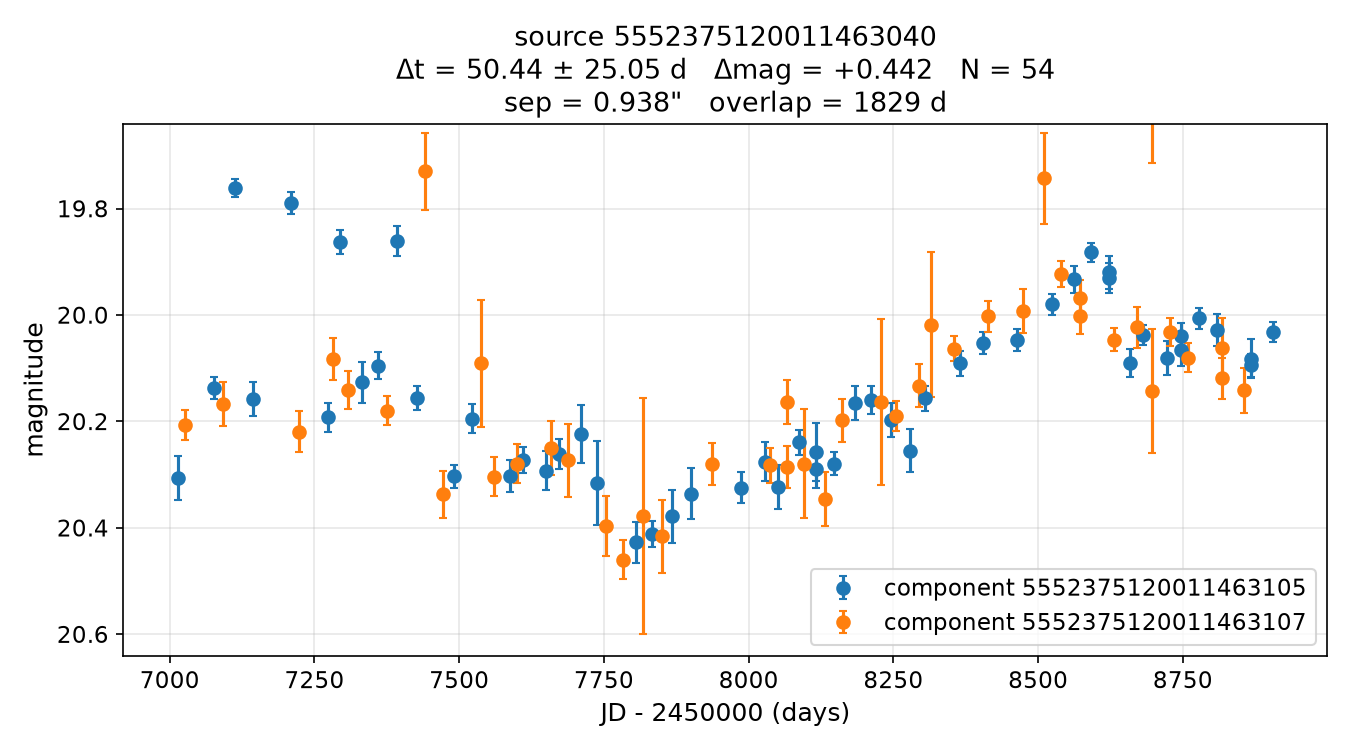}
% [49] DR4Gaia202250.254-831534.29 (pairId=6346665270562787265_6346665270562787267, Plens=0.866)
\includegraphics[width=0.45\textwidth]{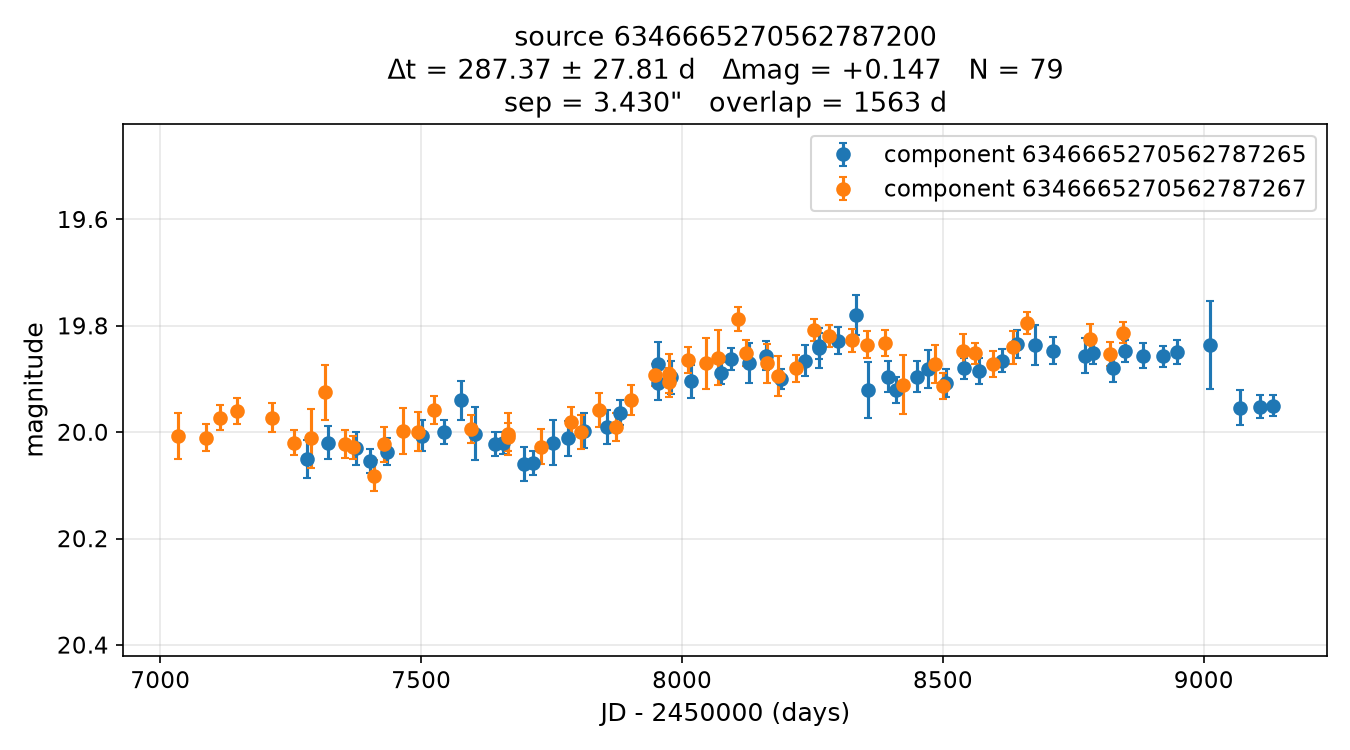}\\
% [56] DR4Gaia142758.736-012136.24 (pairId=3652633084090085057_3652633084090085059, Plens=0.745)
\includegraphics[width=0.45\textwidth]{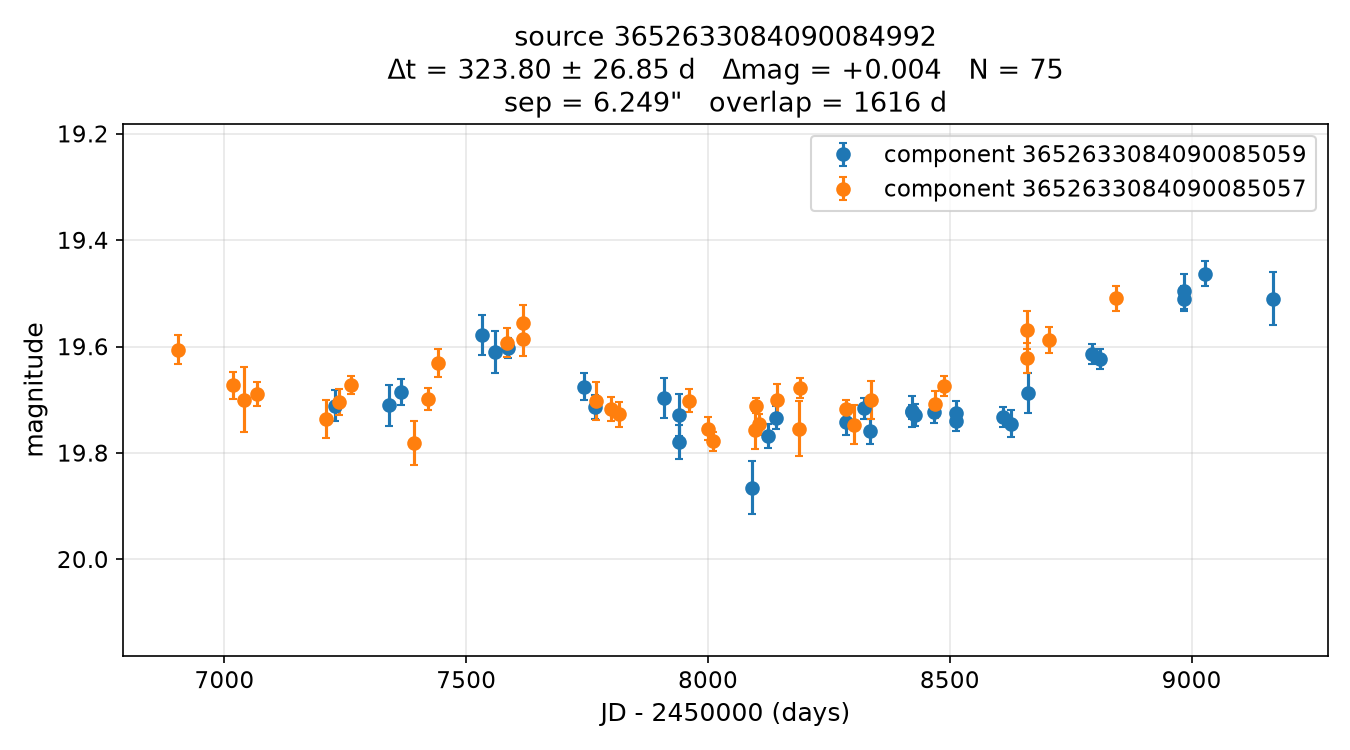}
% [58] DR4Gaia012402.108-633443.74 (pairId=4712205265519507521_4712205265519507523, Plens=-1.000)
\includegraphics[width=0.45\textwidth]{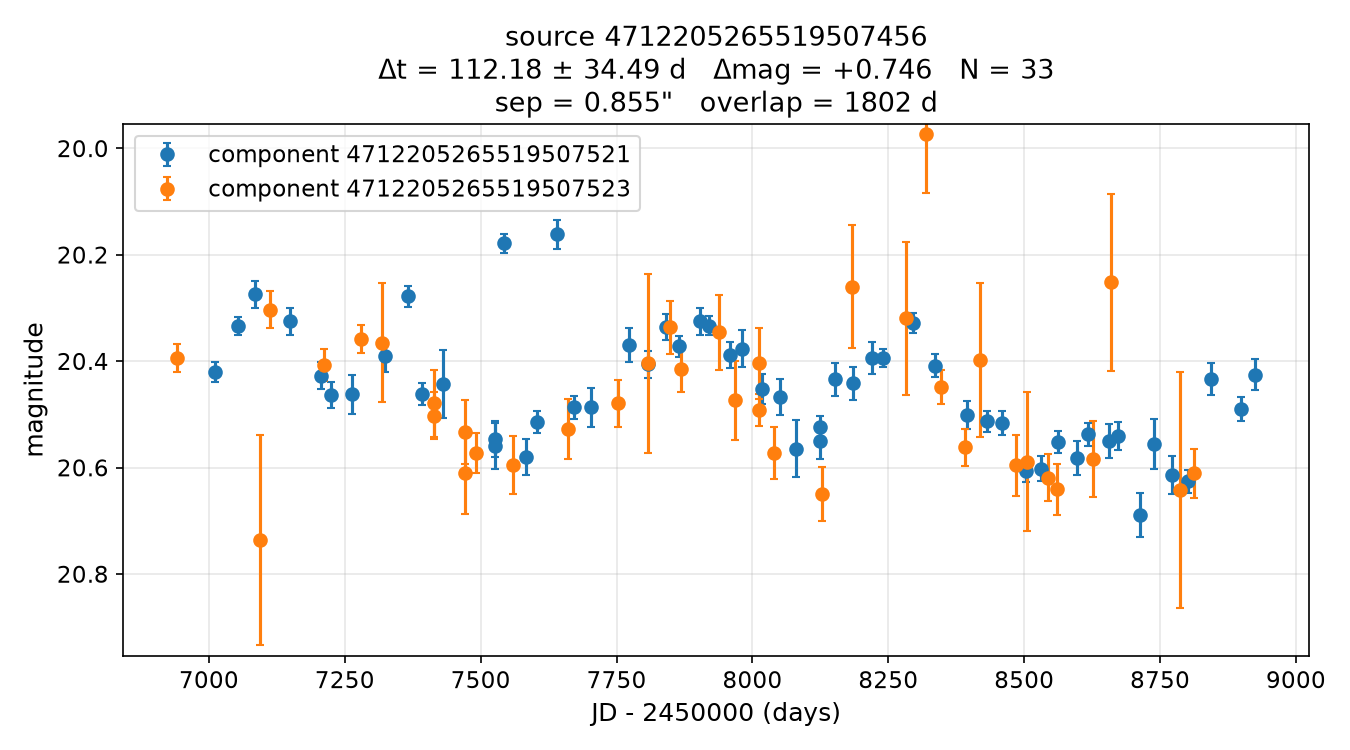}\\
% [59] DR4Gaia014635.197-651047.62 (pairId=4698925329721004353_4698925329721004355, Plens=-1.000)
\includegraphics[width=0.45\textwidth]{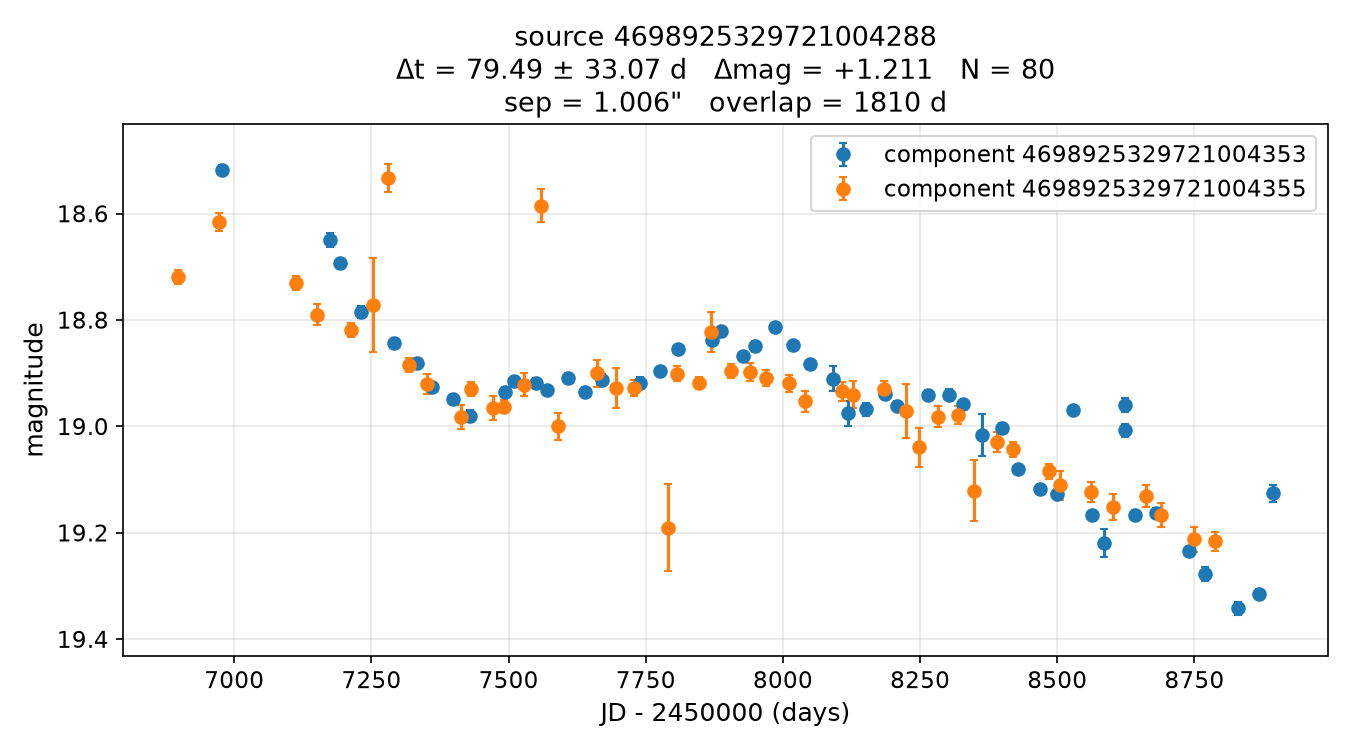}
% [60] DR4Gaia072841.304-524400.22 (pairId=5492506814959449667_5492506814959449669, Plens=-1.000)
\includegraphics[width=0.45\textwidth]{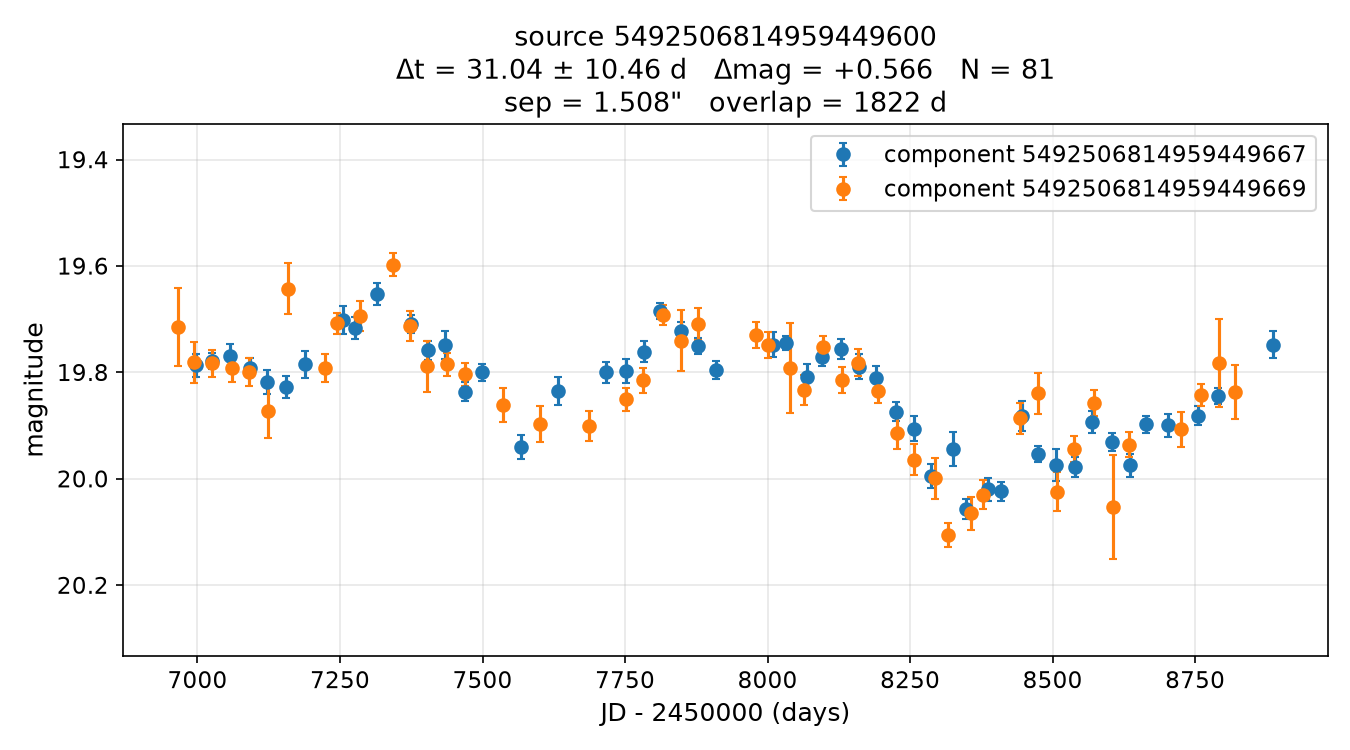}\\
% [61] DR4Gaia145016.504-355140.88 (pairId=6202375092635805763_6202375092635805765, Plens=-1.000)
\includegraphics[width=0.45\textwidth]{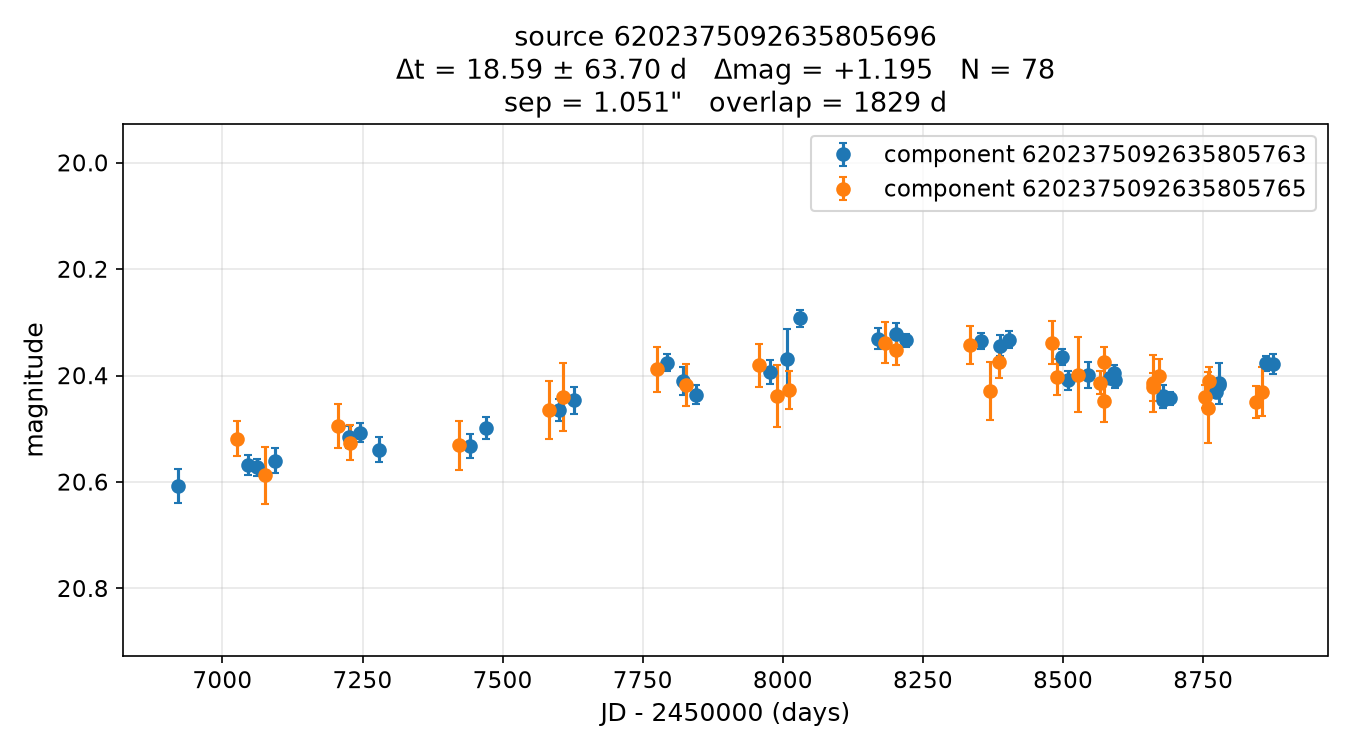}
% [62] DR4Gaia152919.757-034857.09 (pairId=4402058736409076161_4402058736409076163, Plens=-1.000)
\includegraphics[width=0.45\textwidth]{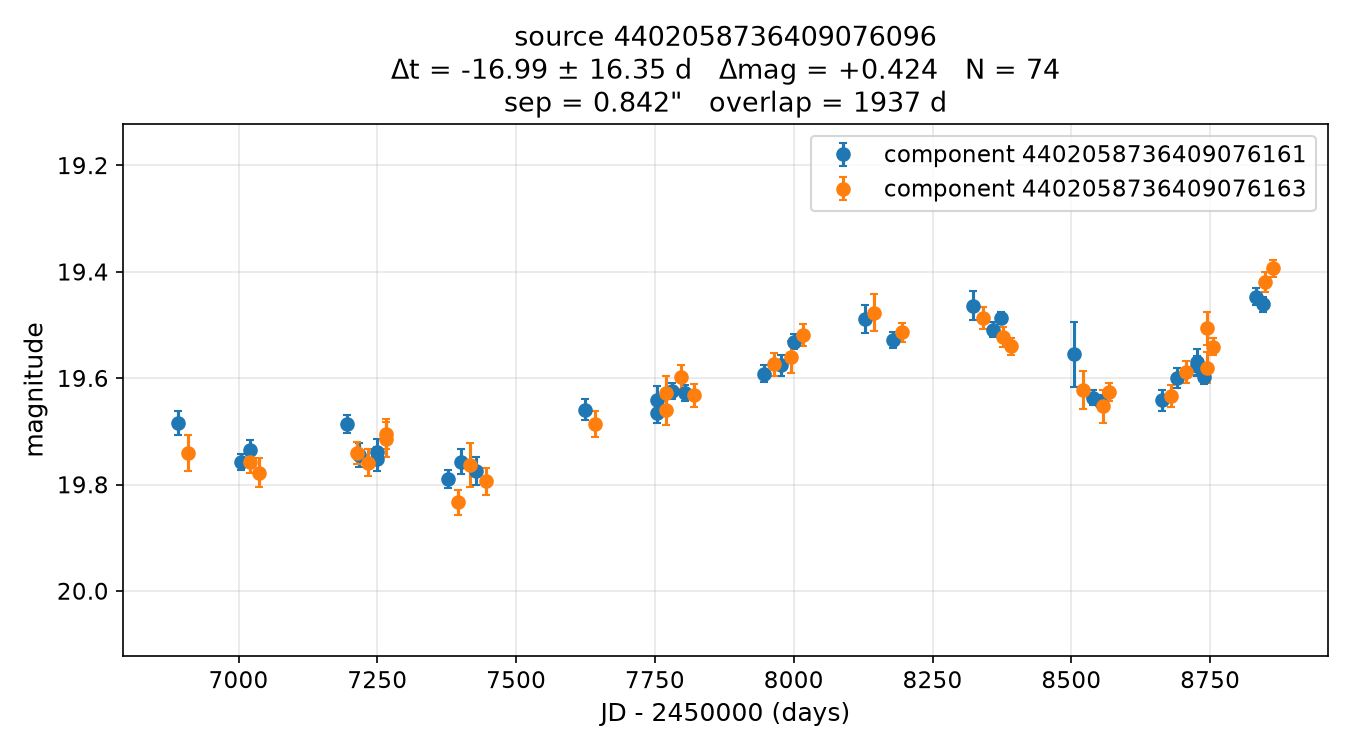}\\
% [63] DR4Gaia195817.133+525441.39 (pairId=2089495787010228929_2089495787010228931, Plens=-1.000)
\includegraphics[width=0.45\textwidth]{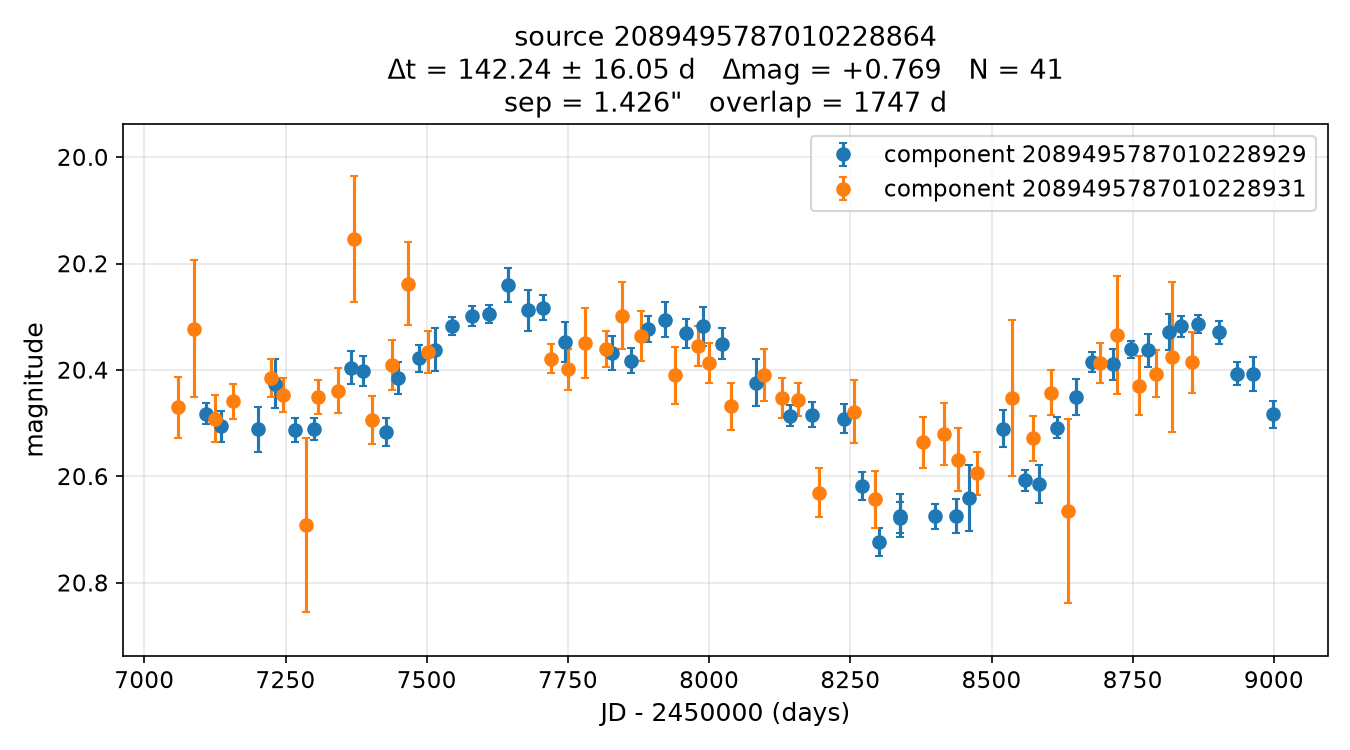}
\caption{Figure \ref{fig:delay_cand} (continued).}
\end{figure*}

\end{document}